\documentclass[11pt,a4paper]{article}
\usepackage{jheppub}
\usepackage[utf8]{inputenc}
\usepackage{bm}
\usepackage{tikz-feynman}
\usepackage{float}

\newcommand{\ms}[1]{\bm{#1}}

\allowdisplaybreaks

\def\eg{e.g. }

\def\be{\begin{equation}}
\def\ee{\end{equation}}
\def\beal{\begin{equation}\begin{aligned}}
\def\eeal{\end{aligned}\end{equation}}
\def\nn{\nonumber}
\def\bra#1{\langle #1|}
\def\ket#1{|#1 \rangle}
\def\braket#1{\langle #1 \rangle}

\def\nn{\nonumber}

\def\tr{\operatorname*{tr}}

\def\Res_#1{\operatorname*{Res}_{#1}}
\def\sgn{\operatorname*{sgn}}

\def\Fm{{F_{\;\!\!-}}}

\def\eg{{\it e.g.} }

\def\eqn#1{eq.~\eqref{#1}}
\def\eqns#1#2{eqs.~\eqref{#1} and~\eqref{#2}}

\def\fig#1{Figure~{\ref{#1}}}

\def\tab#1{table~{\ref{#1}}}

\def\sec#1{Section~{\ref{#1}}}

\def\app#1{Appendix~{\ref{#1}}}
\def\rcite#1{ref.~\cite{#1}}
\def\rcites#1{refs.~\cite{#1}}

\newcommand{\fdu}[2]{{}_{#1}{}^{#2}\,}

\newcommand{\ga}{\alpha}
\newcommand{\gb}{\beta}
\newcommand{\gd}{\gamma}

\newcommand{\gdd}{\dot{\gamma}}

\title{Kerr black-hole higher-spin Lagrangians}

\author[a]{Felipe Figueroa,}
\author[b]{Henrik Johansson,}
\author[c]{Alexander Ochirov}
\author[a]{and Evgeny Skvortsov}

\affiliation[a]{Service de Physique de l’Univers, Champs et Gravitation, \\
Universit\'{e} de Mons, 20 place du Parc, 7000 Mons, Belgium,}
\affiliation[b]{Department of Physics and Astronomy, Uppsala University,
Box 516, 75120 Uppsala, Sweden,}
\affiliation[c]{Center for Fundamental Physics, School of Physical Science and Technology, \\
ShanghaiTech University, 393 Middle Huaxia Road, Shanghai 201210, China}

\emailAdd{\{felipe.figueroavilardelvalle,evgeny.skvortsov\}@umons.ac.be}
\emailAdd{henrik.johansson@physics.uu.se}
\emailAdd{ochirov@shanghaitech.edu.cn}

\abstract{We construct effective Lagrangians for massive higher-spin fields describing the interactions of Kerr black holes, as well as their gauge-theory $\sqrt{\mathrm{Kerr}}$ counterparts, through quartic order in the fields. We employ the chiral-field formulation, in which a massive spin-$s$ field carries precisely $2s+1$ components, at the expense of manifest parity invariance. While the chiral minimal coupling reproduces the all-plus Compton-like amplitudes at arbitrary multiplicity, restoring parity requires a tower of non-minimal interactions. Similarly, ensuring that the classical limit is well behaved (non-divergent) imposes constraints on the opposite-helicity interactions, where we match interactions to the Compton amplitude given in arXiv:2312.14913. We determine the interactions through quadratic order in the Weyl curvature and the Yang--Mills field strength, respectively, and present compact generating functions valid for arbitrary integer and half-integer spin.
}

\begin{document}
\maketitle
\addtocontents{toc}{\protect\setcounter{tocdepth}{2}}

\section{Introduction}
\label{sec:intro}

The mass and intrinsic angular momentum of a Kerr black hole~\cite{Kerr:1963ud} determine an infinite tower of spin-induced multipole moments.
In a worldline effective action, these moments enter through couplings linear in the curvature~\cite{Goldberger:2004jt,Porto:2005ac,Levi:2015msa,Vines:2017hyw}.
The entire tower can also be recovered~\cite{Guevara:2018wpp,Chung:2018kqs,Guevara:2019fsj,Arkani-Hamed:2019ymq} from the minimal three-point amplitudes~\cite{Arkani-Hamed:2017jhn} for a massive spin-$s$ particle and a graviton by taking $s\to\infty$ and $\hbar\to0$ at fixed $\hbar s$.
This correspondence suggests that a quantum effective field theory (EFT) of massive higher-spin fields is a promising framework for describing Kerr black holes~\cite{Cangemi:2022bew,Cangemi:2023bpe}.

Extending this correspondence beyond three points, however,
requires additional input. This becomes apparent already at
the level of gravitational Compton scattering. Indeed, a
straightforward application of the on-shell recursion~\cite{Britto:2004ap,Britto:2005fq} to the minimal
three-point amplitudes yields an expression that, despite
having the correct residues on all physical poles, develops an
unphysical pole for opposite graviton helicities and
$s>2$~\cite{Arkani-Hamed:2017jhn,Guevara:2018wpp,Chung:2018kqs,Chiodaroli:2021eug}.
Its cancellation requires a nonzero boundary
contribution at infinity~\cite{Falkowski:2020aso,Chiodaroli:2021eug}.
Moreover, even after imposing locality, factorization alone does not rule out additional contact terms~\cite{Aoude:2022trd}.
These difficulties motivate a Lagrangian approach, in which
the freedom to introduce such contact terms can be systematically
parametrized by local interactions~\cite{Cangemi:2022bew,Cangemi:2023bpe}.

The tree-level Compton amplitudes with two (or more) gravitons of identical helicity are particularly simple, and they perfectly mimic the structure of the minimal three-point amplitudes~\cite{Arkani-Hamed:2017jhn}.
These same-helicity Kerr Compton amplitudes are~\cite{Johansson:2019dnu,Aoude:2020onz,Lazopoulos:2021mna}
\begin{equation}
 \mathcal M_{++}^{(s)}
 = \bigg(\frac{\langle\ms{2}\ms{1}\rangle}{m}\bigg)^{2s}\!\mathcal M_{++}^{(0)}\,,
 \qquad \quad
 \mathcal M_{--}^{(s)}
 = \bigg(\frac{[\ms{2}\ms{1}]}{m}\bigg)^{2s}\!\mathcal M_{--}^{(0)}\,,
\end{equation}
where the two spin-$s$ particles of mass $m$ are labeled by $\ms{1}$ and $\ms{2}$, and $\mathcal M_{\pm\pm}^{(0)}$ are the corresponding massive-scalar (or Schwarzschild) amplitudes.
Since general relativity (GR) is parity-invariant, we rightly expect that the above two expressions are related by interchanging angle and square brackets; that is, interchanging chiral and antichiral spinors. Given the infinite spin-$s$ family of amplitudes, we seek a sleek formulation that obtains them from a local Lagrangian framework, circumventing the usual difficulties with higher-spin theories associated to the potential propagation of unphysical degrees of freedom.

In the chiral-field formulation~\cite{Ochirov:2022nqz}, a symmetric chiral spinor $\Phi_{\alpha_1\ldots\alpha_{2s}}$ describes the $2s+1$ physical spin states without making use of auxiliary fields. The minimal coupling in this framework gives the above $\mathcal M_{++}^{(s)}$ directly~\cite{Ochirov:2022nqz}; but since parity is not manifest the $\mathcal M_{--}^{(s)}$ amplitude is not automatic. Introducing a tower of couplings linear in the anti-self-dual Weyl curvature spinor $C_{-\alpha\beta\gamma\delta}$ restores parity at three points~\cite{Cangemi:2023bpe}.
Consequently, the Compton amplitudes given by this action have the correct residues in every factorization channel; although resulting contact terms may violate parity. Indeed, starting at $s=3/2$, the $(--)$ amplitude differs from the parity conjugate of the $(++)$ amplitude by a local term. Surprisingly, the opposite-helicity $(-+)$ Compton amplitude comes out to be parity invariant without further work; however, it still suffers from a flaw in the classical $s\to\infty$ limit, where it diverges. Therefore, it too needs to be repaired by adding new local terms in order to describe realistic black holes with large spin quantum numbers. 

In this paper, we construct the needed quartic interactions. We first determine the contact terms through an on-shell calculation and then promote them into off-shell local operators. The parity-restoring operators are bilinear in $\Phi$ and quadratic in $C_-$. Since the linearized $C_-$ vanishes for a positive-helicity graviton, these operators affect only the $(--)$ Compton amplitude. The classical-limit-restoring operators are built out of both $C_-$ and $C_+$ curvatures, and affect only the $(-+)$ Compton amplitude. Similar curvature-squared operators have been constructed to all orders in spin in the classical worldline description~\cite{Ben-Shahar:2025tiz}; however, those appear less elegant than in the current quantum construction.

As a simpler working example, we also consider the gauge-theory analogue of Kerr, known as $\sqrt{\mathrm{Kerr}}$ theory~\cite{Monteiro:2014cda,Arkani-Hamed:2019ymq,Cangemi:2023ysz}, where we work out similar parity-restoring operators.  The operators are quadratic in the anti-self-dual field strength $F_-$ and first appear at $s=1$. For both theories, we propose generating functions for arbitrary spin and recover the known results for spin $3/2$ in gravity~\cite{Delplanque:2024enh} and spin $1$ in gauge theory~\cite{Chalmers:2001cy}.

Given the constructed gravity contact-term operators, we study the consequences of taking the classical limit of their matrix elements using coherent-spin states~\cite{Aoude:2021oqj}. While the classical limit of the two same-helicity amplitudes is well known~\cite{Aoude:2020onz}, and their relationship follows immediately from parity, we find that the contact-term contributions that originate from the interactions linear or quadratic in the Weyl curvature separately exhibit super-classical divergences (starting at quintic order in classical spin), which cancel out in their sum. The situation is different in the opposite-helicity sector, where the amplitude obtained from the interactions linear in the curvature already respects parity~\cite{Cangemi:2023ysz,Cangemi:2023bpe}, but still needs to be repaired due to a divergent classical limit. The finite-classical-limit requirement thus provides an independent and non-trivial constraint on the quartic interactions, and it is consistent with the Compton amplitude in~\rcite{Cangemi:2023bpe}, to which we match our operators.

Looking at the broader picture, we expect that our results should provide new perspectives on gravitational waves, classical Compton and binary scattering of black holes, inspired by some central results in the field~\cite{Kosower:2018adc,Damour:2019lcq,Bern:2019nnu,Bern:2019crd,Mogull:2020sak,Kalin:2020mvi,Kalin:2019rwq,Cristofoli:2021vyo,Brandhuber:2021eyq}. There is now an extensive literature devoted to understanding binary dynamics of Kerr black holes (both scattering and bound)~\cite{Guevara:2019fsj,Chung:2019duq,Siemonsen:2019dsu,Maybee:2019jus,Chung:2020rrz,Bern:2020buy,Liu:2021zxr,Kosmopoulos:2021zoq,Chen:2021kxt,Jakobsen:2021zvh,Bern:2022kto,FebresCordero:2022jts,Aoude:2022thd,Aoude:2022trd,Menezes:2022tcs,Jakobsen:2022fcj}; see more recent work~\cite{Jakobsen:2023ndj,Bautista:2023szu,Aoude:2023vdk,Alessio:2023kgf,Chen:2024mmm,Bohnenblust:2024hkw,Akhtar:2024mbg,Haiashi:2026eyn} and adjacent work~\cite{Luna:2023uwd,Aoude:2025xxq,Alaverdian:2024spu,Gatica:2024mur,Akpinar:2025tct,Gatica:2023iws,Bjerrum-Bohr:2026fhx,Akpinar:2024meg,Hoogeveen:2025tew,Akpinar:2025bkt,Bern:2023ity,Akpinar:2025huz,Bautista:2024agp,Alaverdian:2025jtw}. 
Spinning black holes also admit classical worldline descriptions suitable to all orders in spin~\cite{Ben-Shahar:2023djm,Haddad:2024ebn,Ben-Shahar:2025tiz,Bautista:2026iji}, or other classical spinning-particle descriptions~\cite{Guevara:2020xjx,Kim:2023drc,Kim:2023aff,Scheopner:2023rzp,Kim:2024grz,Bonocore:2025stf,Bjerrum-Bohr:2025lpw,Kim:2025xka,deFirmian:2026mln,Scheopner:2026czu,Kim:2026opo}. However, all of these descriptions are effective descriptions of classical GR, and they need to be supplemented by matching to black-hole perturbation theory~\cite{Teukolsky:1973ha,Teukolsky:1972my}. This has led to intense studies of Compton amplitudes for Kerr, $\sqrt{\mathrm{Kerr}}$ and other spinning matter~\cite{Bautista:2021wfy,Brandhuber:2021bsf,Bautista:2022wjf,Saketh:2022wap,Bjerrum-Bohr:2023iey,Bjerrum-Bohr:2023jau,Cangemi:2023bpe,Haddad:2023ylx,Bautista:2023sdf,Azevedo:2024rrf,Ema:2025qgd,Kumar:2025juz,Kumar:2025znu,Vazquez-Holm:2025ztz,Bjerrum-Bohr:2026low,Das:2026cae,Das:2026rmz,Cangemi:2026cjy}, see also \rcites{Correia:2024jgr,Akpinar:2025byi,Li:2026hdw,Zheng:2026tcb}, as well as work exploring the possible origin of  Kerr amplitudes from string theory~\cite{Cangemi:2022abk,Das:2025prw,Alessio:2025nzd,Firrotta:2026cvk}. For further recent work related to black-hole perturbation theory, wave scattering, and tidal response, see \rcites{Chen:2022clh,Ivanov:2022qqt,Saketh:2023bul,Ivanov:2024sds,Adamo:2025fqt,Bjerrum-Bohr:2025bqg,Kosmopoulos:2025rfj,
Caron-Huot:2025tlq,Akhtar:2026wlq,Bautista:2026fcp,
Bautista:2026qse,Bjerrum-Bohr:2026glv,Brunello:2026sgw,
Carmi:2026tka,Correia:2026utp,Saketh:2026bcx,
Takahara:2026mdo,Vanhove:2026ofv,Brunello:2026rdk,Brunello:2026lzf}. Our current work incorporates the quantum nature of spin, but it is not yet clear how to include absorption and horizon effects, as well as Hawking radiation that have been studied in~\rcites{Goldberger:2020wbx,Goldberger:2020fot,Chen:2023qzo,Aoude:2023fdm,Jones:2023ugm,Aoude:2024jxd,Aoude:2024sve,Bautista:2024emt,Aoki:2024boe,Aoki:2025ihc,Gatica:2025uhx,Akpinar:2026oni,Aoki:2026nva,Aoude:2026zrt}. Suitable amplitudes tools and methods for exploring higher-order field theory calculations for black holes are given in~\rcites{Chen:2024bpf,Kim:2025bng,Johansson:2025grx,Bautista:2026ozj,Jeong:2026pwk,Chen:2026dod}. Finally, we note that the motivation from black-hole physics has recently led to a resurgence of work on massive higher-spin field theory~\cite{Cangemi:2022bew,Cangemi:2023ysz,Lindwasser:2023dcv,Skvortsov:2023jbn,Delplanque:2024enh,Lang:2025ifq,Campanella:2026yrr,Delplanque:2026nor,Lang:2026iaz, Lindwasser:2023zwo,Delplanque:2024xst,Delplanque:2024bmn,Sharapov:2024rud,Fegebank:2024yft,Zinoviev:2025tpx}.

The paper is organized as follows.
In \sec{sec:chiral}, we briefly review the chiral-field approach to massive higher spins.
In \sec{sec:LagrangianGrav}, we compute the gravitational Compton amplitudes and construct the quartic interactions required to restore parity for arbitrary spin.
In \sec{sec:Classical}, we study the classical limit of the gravitational Compton amplitude, paying particular attention to the role of the parity-restoring contact terms. \sec{sec:LagrangianGauge} is devoted to the analogous construction for $\sqrt{\mathrm{Kerr}}$.
We conclude in \sec{sec:outro},
and several technical details are then relegated to the appendices.

\section{Chiral fields for massive higher spins}
\label{sec:chiral}

As was shown by Wigner \cite{Wigner:1939cj}, both elementary particles and asymptotic states in effective theories
must correspond to \emph{unitary irreducible representations} of the spacetime symmetry group: the Poincar\'{e} group ${\rm ISO}(d-1,1)$.
Within the quantum-field-theoretic approach, it is advantageous to describe the degrees of freedom in a manifestly Lorentz-covariant way.
However, in general, there is no unique way to encode the physical degrees of freedom into Lorentz-covariant quantum fields.
Given an asymptotic state of momentum $p^\mu$, the main condition on its Lorentz-covariant polarization (spin)-tensor is that it properly projects onto Wigner's little group: ${\rm SO}(d-1)$ for massive momenta and ${\rm SO}(d-2)$ for massless ones.\footnote{For light-like momenta, the little group is ${\rm ISO}(d-2)$; however, standard massless particles correspond to the case where the little-group translations act trivially, while faithful representations result in continuous-spin particles, which is beyond the scope of this paper.
}
Then the remaining challenge is in uplifting the physical states to interacting fields, so that the part that complements the physical representations in this little-group decomposition does not lead to propagating (unphysical) degrees of freedom. 

The above challenge is apparent already for free fields; let us illustrate this for a bosonic massive spin-$s$ particle. A standard treatment is to introduce a rank-$s$ symmetric traceless tensor $\varphi_{\mu_1...\mu_s}(x)$, subject to the on-shell conditions
\be
(\partial^2 + m^2) \varphi_{\mu_1\dots\mu_s} = 0\,, \qquad \quad
\partial^\mu \varphi_{\mu\mu_2\dots\mu_s} = 0\,,
\label{eq:FreeFETensor}
\ee
where the transversality constraint removes the longitudinal modes.
Restricting to the physical dimension $d=4$, Wigner's little group is ${\rm SO}(3)$, so it is convenient to describe the single irreducible representation using a rank-$2s$ symmetric little-group spinor $\varphi_{I_1 \dots I_{2s}}$ of ${\rm su}(2) \cong {\rm so}(3)$.
To close the gap between tensor and spinor representations, we can also use the fact that a symmetric tensor field $\varphi_{\mu_1...\mu_s}$ corresponds to a multispinor
$\varphi_{\alpha_1\dots\alpha_s\dot{\beta}_1\dots\dot{\beta}_s} :=
\varphi_{\mu_1\dots\mu_s} \sigma_{\alpha_1\dot{\beta}_1}^{\mu_1}\!\cdots
\sigma_{\alpha_s\dot{\beta}_s}^{\mu_s}$ of type $(s,s)$ of the Lorentz spin group ${\rm SL}(2,\mathbb{C})$.

For generic $s$, the free equations of motion \eqref{eq:FreeFETensor} naively appear to be non-Lagrangian, as the number of equations exceeds the field count.
Indeed, one needs to introduce auxiliary fields~\cite{Fierz:1939ix} in order to have an action that reproduces \eqn{eq:FreeFETensor} and, at the same time, implies that the auxiliary fields vanish themselves.
The canonical set of auxiliary fields \cite{Fierz:1939ix,Singh:1974qz,Singh:1974rc} consists of traceless tensors of ranks $s-2,s-3,\dots,1,0$.
There is also an extended version~\cite{Zinoviev:2001dt} that trades second-class constraints for first-class ones realized via massive gauge symmetry \`a la St\"uckelberg~\cite{Stueckelberg:1938hvi}.\footnote{In practice, the basic idea of Zinoviev's method~\cite{Zinoviev:2001dt} is to write down a Lagrangian for a massive field with spin $s$ as a sum of Lagrangians for massless fields with spins $0,1,\dots,s$ plus certain mixing terms and keep the usual gauge symmetry associated with massless fields with $s\geq1$.
}
The main problem at the interacting level is to make sure that the auxiliary fields and the longitudinal modes do not propagate, which has been the subject of many papers, see \eg \rcites{Buchbinder:2000ta,Metsaev:2005ar,Zinoviev:2008ck,Metsaev:2012uy,Cortese:2013lda,Zinoviev:2026azg}.

\paragraph{Chiral-field approach.}
In \rcite{Ochirov:2022nqz}, two of the current authors proposed a different approach --- to employ a type $(2s,0)$ tensor $\Phi_{\alpha_1...\alpha_{2s}}(x)$ of ${\rm SL}(2,\mathbb{C})$ instead of a type $(s,s)$ one, as above.
The field $\Phi_{\alpha_1...\alpha_{2s}}(x)$ is then maximally chiral, and so is the approach based on it.
The crucial advantage is that the transversality constraint is not needed anymore, and hence there is no need for auxiliary fields.
A disadvantage is that Lagrangians cannot be made manifestly hermitian, and thus CPT invariance is obscured or violated unless mitigating interactions are included.
In particular, for the case of interest it is sufficient to focus on parity invariance of the theory, and to introduce additional non-minimal couplings to achieve consistent parity-conserving amplitudes.
Finding such non-minimal interactions up to the quartic order is the subject of the present paper. 

In order to write down actions in an index-free way, let us introduce a condensed notation.
The free Lagrangian reads~\cite{Ochirov:2022nqz}
\be
{\cal L}_{\rm free}
= \frac{1}{2} (\partial_\mu \Phi^{\alpha_1\dots\alpha_{2s}})
  (\partial^\mu \Phi_{\alpha_1\dots\alpha_{2s}})
- \frac{m^2\!}{2} \Phi^{\alpha_1\dots\alpha_{2s}}
  \Phi_{\alpha_1\dots\alpha_{2s}}
=: \frac{1}{2} \braket{\partial^\mu \Phi|\partial_\mu \Phi} - \frac{m^2\!}{2} \braket{\Phi|\Phi}\,.
\label{ActionFree}
\ee
The index-free notation on the right-hand side uses the ${\rm SL}(2,\mathbb{C})$ inner product, which contracts the ket $|\Phi\rangle := \Phi_{\alpha_1\cdots\alpha_{2s}}$
with the bra $\langle\Phi| := \Phi^{\alpha_1\cdots\alpha_{2s}} = \epsilon^{\alpha_1\beta_1}\!\cdots\epsilon^{\alpha_{2s}\beta_{2s}} \Phi_{\beta_1\dots\beta_{2s}}$.
Note that the latter is obtained by raising the indices without complex conjugation, which would have given a right-handed spin-tensor.
The underlying matter fields are Grassmann-even for integer spin and Grassmann-odd for half-integer spin.
Minimal interactions (in this chiral-field formulation) are introduced, as always, via a covariant derivative.
For example, the gravitational covariant derivative acts on the chiral field via the spin connection:
\begin{equation}
\nabla_\mu\Phi_{\alpha_1\cdots\alpha_{2s}}
 = {}\partial_\mu\Phi_{\alpha_1\cdots\alpha_{2s}}
   +2s\,\omega_{\mu,(\alpha_1}{}^\beta
        \Phi_{\alpha_2\cdots\alpha_{2s})\beta} , \qquad \quad
\omega_{\mu,\alpha}{}^\beta :=\frac14\omega_\mu{}^{ab} \sigma_{a,\alpha\dot\gamma} \bar\sigma_{b}^{\dot\gamma\beta}\,.
\label{eq:covariant-derivative}
\end{equation}
The minimally coupled Lagrangian then reads~\cite{Ochirov:2022nqz}
\be
{\cal L}_2 = \sqrt{-g} \bigg\{
   \frac{1}{2} \braket{\nabla^\mu \Phi|\nabla_\mu \Phi}
 - \frac{m^2\!}{2} \braket{\Phi|\Phi}
   \bigg\}\,,
\label{ActionGravity}
\ee
and it produces the simple infinite family of all-helicity-plus amplitudes~\cite{Lazopoulos:2021mna,Ochirov:2022nqz}
\begin{equation}
\label{eq:AllPlus}\!\!
{\cal M}(\ms{1}^s\!,\ms{2}^s\!,3^+\!,\dots,n^+) = \frac{\braket{\ms{21}}^{2s}\!}{m^{2s}} {\cal M}(\ms{1}^0\!,\ms{2}^0\!,3^+\!,\dots,n^+)
\end{equation}
that are expected to correctly describe the Kerr amplitude to any multiplicity~\cite{Aoude:2020onz}.

The simple spin dependence of these amplitudes has a geometric origin~\cite{Ochirov:2022nqz}.
In a self-dual vacuum background, the undotted spin connection is flat and can be gauged away locally.
Each component of $\Phi$ then obeys the scalar wave equation, so that all spin dependence resides in the contraction of the external wavefunctions.

To what extent are these amplitudes unique?
Once the three-point amplitudes are fixed, factorization determines all residues recursively, leaving only local contact-term ambiguities.
Following the power-counting assumption of Appendix~B of~\cite{Cangemi:2023ysz}, we require that \emph{the contact terms carry no more derivatives than the corresponding exchange diagrams}. 
With the massive wavefunctions stripped off, tree diagrams built from
two-derivative vertices have momentum degree at most two.
On the other hand, a separately gauge-invariant local contact
term involving $n-2$ positive-helicity gravitons requires at
least $2(n-2)$ derivatives, two per linearized Weyl tensor.
This excludes any such ambiguity for $n\geq4$.

There is also considerable evidence that \eqn{eq:AllPlus} describes the Kerr amplitudes at arbitrary multiplicity.
In the classical limit, the spin factor exponentiates to $e^{q \cdot a}$~\cite{Aoude:2020onz} in terms of the momentum transfer $q=\sum_{i=3}^n p_i$ and the classical spin-length pseudovector $a^\mu:=S^\mu/m$, mimicking the elegant Kerr three-point spin exponentiation~\cite{Guevara:2018wpp,Guevara:2019fsj,Arkani-Hamed:2019ymq}.
At four points, this prediction for same-helicity (or ``helicity-reversing'' using in/out states)
scattering agrees with black-hole perturbation theory through
sixth order in spin~\cite{Bautista:2022wjf} and with the
far-zone contribution through eighth order~\cite{Bautista:2023sdf}.
The same exponentiation has recently been obtained at arbitrary multiplicity from a proposed worldline description of Kerr in self-dual gravitational backgrounds~\cite{Kim:2025xka}.

\paragraph{Parity.} The minimally coupled Lagrangian~\eqref{ActionGravity}
nevertheless violates parity already at three points. This flaw is easy to correct at the cubic level: a simple non-minimal interaction\footnote{In the approach based on symmetric Lorentz tensors, the minimal interaction fails to preserve the number of physical degrees of freedom and \emph{must} be completed with non-minimal terms order by order~\cite{Buchbinder:2000ta,Zinoviev:2008ck,Cortese:2013lda},
whereas the chiral-field approach automatically gives (infinitely many) healthy amplitudes~\cite{Ochirov:2022nqz}.
}
can be added, see~\rcite{Cangemi:2023bpe} and below discussion.
Likewise, at the quartic order, we have the correct $\mathcal{M}(\ms{1}^s\!,\ms{2}^s\!,3^+\!,4^+)$ from the chiral fields.
While parity invariant, the opposite-helicity amplitude $\mathcal{M}(\ms{1}^s\!,\ms{2}^s\!,3^+\!,4^-)$ admits plenty of freedom that allows for additional parity-preserving contact terms, whose determination requires further physical input, see~\rcite{Cangemi:2023bpe}. Thus the only parity violation that needs to be fixed is $\mathcal{M}(\ms{1}^s\!,\ms{2}^s\!,3^-\!,4^-)$.

Let us give some simple examples to illustrate parity (or, more generally, CPT) constraints both at the Lagrangian and amplitude level.
Consider a three-point amplitude involving a massive real scalar $\phi$ and two photons.
The helicity configurations dictate the following nonzero amplitudes:
\begin{equation}
 \mathcal M({\bm 1}^0,2^+\!,3^+)=c_+[23]^2\,, \qquad \quad
 \mathcal M({\bm 1}^0,2^-\!,3^-)=c_-\braket{23}^2\,.
\end{equation}
With matched overall phases, parity requires $c_-=c_+$, whereas
CPT invariance requires $c_-=c_+^*$,
see \app{app:CPT}.
We can choose
\begin{equation}
 c_+=a+ib\,,\qquad c_-=a-ib\,,
 \qquad a,b\in\mathbb R\,,
\end{equation}
where $a,b$ are the Wilson coefficients associated with real
couplings of the operators $\phi F_{\mu\nu}F^{\mu\nu}$ and
$\phi F_{\mu\nu}\widetilde F^{\mu\nu}$, respectively. The latter coupling is well known to violate parity but preserve CPT.

To illustrate further the distinction between parity and CPT invariance, which in QFT usually follows from the unitarity of the time evolution and/or the hermiticity of the action, consider the following quartic contact interactions of
a massive real scalar with the electromagnetic field:
\begin{equation}
\phi^2\big(  c_+' F_+^{\mu\nu} F^+_{\mu\nu} + c_-' F_-^{\mu\nu}F^-_{\mu\nu} \big)
 +c_0' (\partial_\mu\phi)(\partial_\nu\phi) T_{\rm EM}^{\mu\nu}\,,
\end{equation}
where $F_\pm$ are the two chiral components of the field
strength and $T_{\rm EM}^{\mu\nu}$ is the Maxwell stress
tensor.
Note that the latter interaction in the two-component spinor language has the form
$(\partial^{\dot\alpha\alpha}\phi) (\partial^{\dot\beta\beta}\phi)
F^-_{\alpha\beta} F^+_{\dot\alpha\dot\beta}$.
The corresponding four-point amplitudes are
\begin{equation}
\begin{aligned}
 \mathcal M({\bm 1}^0\!,{\bm 2}^0\!,3^+\!,4^+)
 &=c_+[34]^2\,, \qquad &
 \mathcal M({\bm 1}^0\!,{\bm 2}^0\!,3^-\!,4^-)
 &=c_-\braket{34}^2\,, \\
 \mathcal M({\bm 1}^0\!,{\bm 2}^0\!,3^-\!,4^+)
 &=c_0\bra{3}p_1|4]^2\,, \qquad &
 \mathcal M({\bm 1}^0\!,{\bm 2}^0\!,3^+\!,4^-)
 &=c_0\bra{4}p_1|3]^2\,,
\end{aligned}
\end{equation}
where the same Wilson coefficients are represented by $c_j \propto c_j'$ thus absorbing \emph{real} normalization/combinatorial prefactors.
Parity and CPT invariance impose different conditions on these coefficients:
\begin{equation}
\begin{aligned}
 \text{parity:}\qquad
 & c_-= c_+\,,\qquad c_0\in\mathbb C\,,
 \\
 \text{CPT invariance:}\qquad
 & c_-= c_+^*\,,\qquad c_0\in\mathbb R\,.
\end{aligned}
\end{equation}
For instance, $c_+=-c_-=i$ and $c_0=0$ correspond to
the hermitian but parity-violating interaction
$\phi^2 F_{\mu\nu}\widetilde F^{\mu\nu}$.
Conversely, $c_+=c_-=0$ and $c_0=i$ give a
parity-invariant but non-hermitian interaction.
Note that the two requirements become equivalent upon restricting
all three coefficients to be real.

\def\gE{a'}
\def\gO{b'}

The gravitational analogue is equally simple. Consider the curvature-squared operators
\begin{equation}
\sqrt{-g}\,\phi^2\left(
 \gE\, C_{\mu\nu\rho\sigma}C^{\mu\nu\rho\sigma}
 +\gO\, C_{\mu\nu\rho\sigma}\widetilde C^{\mu\nu\rho\sigma}
 \right)\,.
\end{equation}
Since the two chiral components of the Weyl tensor are
eigenstates of the Hodge dual with eigenvalues $\pm i$,
the corresponding four-point contact amplitudes read
\begin{equation}
\begin{aligned}
 \mathcal M({\bm 1}^0\!,{\bm 2}^0\!,3^+\!,4^+)
 &=(a+i b)\,[34]^4\,, \\
 \mathcal M({\bm 1}^0\!,{\bm 2}^0\!,3^-\!,4^-)
 &=(a-i b)\,\braket{34}^4\,, \\
 \mathcal M({\bm 1}^0\!,{\bm 2}^0\!,3^-\!,4^+)&=0\,.
\end{aligned}
\end{equation}
For arbitrary real $a$ and $b$, the interaction is hermitian and CPT-invariant, and the two same-helicity amplitudes are related by complex conjugation.
Parity invariance, however, requires $b=0$, which is indeed the relevant case for GR and Kerr black-hole interactions.
This example also illustrates that the reality of the coefficients in the Lagrangian does not necessarily imply the reality of the coefficients in the spinor-helicity representation of the amplitudes.

Next, a central goal of the present paper is to find a contact interaction that gives the correct $\mathcal{M}(\ms{1}^s\!,\ms{2}^s\!,3^-\!,4^-)$, which makes the chiral-field Lagrangian CPT- and parity-invariant up to the quartic order.
Apart from CPT and parity, there is one more characterization of interactions that is relevant for this paper: it is whether a given interaction has a well-defined classical limit, which we discuss in \sec{sec:Classical}.

\section{Chiral-field Lagrangian with gravity}
\label{sec:LagrangianGrav}

As advocated in the previous section, we describe a massive spin-$s$ particle by a completely symmetric chiral
field $\Phi_{\alpha_1\cdots\alpha_{2s}}$, with $s=0,\tfrac12,1,\tfrac32,2,\ldots$ and
mass $m>0$.
We will consider the following Lagrangian for massive spin $s$ fields interacting with gravity:
\begin{equation}
\begin{aligned}
 \mathcal L_{\rm Kerr}
 =\sqrt{-g}\bigg\{&
   \frac12\langle\nabla_\mu\Phi|\nabla^\mu\Phi\rangle
   -\frac{m^2}{2}\langle\Phi|\Phi\rangle
 \\[2pt]
 &-\frac14\sum_{k=0}^{2s-2}\frac{2s-k-1}{m^{2k}}
   \langle\Phi|\Bigl\{
     \bigl(\lvert\overset{\leftarrow}{\nabla}\rvert
                  \overset{\rightarrow}{\nabla}\rvert\bigr)^{\odot k}
     \odot\lvert C_-\rvert
   \Bigr\}|\Phi\rangle
 \bigg\}
 +\mathcal O(R^2)\,,
\end{aligned}
\label{eq:Kerr-Lagrangian}
\end{equation}
and we will sometimes call the displayed terms ${\cal L}_3$, since the fields $\Phi, C_-$ are given up to cubic order. 
As was shown in~\rcite{Cangemi:2023bpe}, this Lagrangian is precisely built to produce the finite-spin Kerr amplitudes~\cite{Guevara:2018wpp,Chung:2018kqs,Arkani-Hamed:2019ymq} at three points,
\begin{equation}\label{eq:ampl3A}
\mathcal M_3(\ms{1}^s\!,\ms{2}^s\!,3^+)
=
-2\kappa\,(p_1\!\cdot\varepsilon_3^+)^2
\frac{\langle\mathbf{21}\rangle^{2s}\!}{m^{2s}} , \qquad \quad
\mathcal M_3(\ms{1}^s\!,\ms{2}^s\!,3^-)
=
-2\kappa\,(p_1\!\cdot\varepsilon_3^-)^2
\frac{[\mathbf{21}]^{2s}\!}{m^{2s}} ,
\end{equation}
where $\kappa:=\sqrt{8\pi G_\mathrm{N}}$ is the gravitational coupling.\footnote{We use a slightly nonstandard $\kappa$ normalization; it differs from the coupling $\sqrt{32\pi G_\mathrm{N}}$ used in \rcite{Cangemi:2023bpe}.
}
In \eqn{eq:ampl3A}, bold spinors have their massive little-group indices contracted with auxiliary ${\rm SU}(2)$ spinors, which automatically symmetrizes them.
In \eqn{eq:Kerr-Lagrangian}, the arrows specify which
matter field each derivative acts on, and $\odot$ denotes a
symmetrized tensor product.
The anti-self-dual Riemann and Weyl curvature spinors are defined by
\begin{equation}
\begin{aligned}
R_{-\alpha}{}^\beta{}_\gamma{}^\delta &
:=\frac14 R_{ab\,cd} \sigma^a_{\alpha\dot\varepsilon} \bar\sigma^{b,\dot\varepsilon\beta} \sigma^c_{\gamma\dot\zeta} \bar\sigma^{d,\dot\zeta\delta}\,,\\
C_{-\alpha\beta\gamma\delta} & := R_{-(\alpha\beta\gamma\delta)}\,,
\end{aligned}
\label{eq:ASD-Riemann-Weyl}
\end{equation}
where the remaining spinor indices of $R_-$ are lowered before taking the complete symmetrization.
The Latin indices refer to a local orthonormal frame and are related to world indices by the vierbein.
When written out explicitly, the $k$-th term reads
\begin{align}   
    \langle\Phi|\Bigl\{
     \bigl(\lvert\overset{\leftarrow}{\nabla}\rvert
                  \overset{\rightarrow}{\nabla}\rvert\bigr)^{\odot k}
     \odot\lvert C_-\rvert
   \Bigr\}|\Phi\rangle&=(\nabla_{\alpha_1\dot{\gamma}_1}\!\cdots\!\nabla_{\alpha_k\dot{\gamma}_k}
  \Phi^{\alpha_1\dots\alpha_{2s}}) \\* & \times
  C_{-\alpha_{k+1}}{}^{\beta_{k+1}}{}_{\alpha_{k+2}}{}^{\beta_{k+2}}
  \delta_{\alpha_{k+3}}^{\beta_{k+3}}\!\cdots
  \delta_{\alpha_{2s}}^{\beta_{2s}} 
  (\nabla^{\dot{\gamma}_1\beta_1}\!\cdots\!\nabla^{\dot{\gamma}_k\beta_k}
  \Phi_{\beta_1\dots\beta_{2s}} )\,.\nn 
\end{align}

The $\mathcal O(R^2)$ terms in \eqn{eq:Kerr-Lagrangian} denote independent operators containing two
or more curvatures (whether the curvature is Riemann or Weyl is not important for the on-shell Compton process), which are going to be fixed below to ensure parity at quartic order and reproduce the four-point extension of the Kerr amplitudes in all helicity sectors.
We start, however, by focusing on the explicitly shown action, without the missing curvature-squared operators.

A different, more explicit way of expressing the non-minimal operators in \eqn{eq:Kerr-Lagrangian} can be achieved by introducing generating functions both for massive and massless fields: 
\begin{subequations} \begin{align}
\label{eq:matter-generators}
\Phi(x,y) & :=  \frac{1}{(2s)!}\,\Phi_{\alpha_1\dots\alpha_{2s}}(x)\, y^{\alpha_1}\!\dots y^{\alpha_{2s}} \,, \\
\label{eq:weyl-generator}
\mathcal C(x,y) & := \frac{1}{(2|h|)!}\,\mathcal C^-_{\alpha_1\dots\alpha_{2|h|}}\!(x)\, y^{\alpha_1}\!\dots y^{\alpha_{2|h|}} \,.
\end{align} \label{eq:GeneratingFields}%
\end{subequations}
Here, we set $|h|=1$ and $\mathcal C^- = F^-$ for gauge theory, whereas for gravity we have $|h|=2$ and $\mathcal C^- = C^-$.
Using these generating functions to distinguish which derivatives act on each field (via partial differentiation with respect to the auxiliary variables $\partial_{j\alpha}:=\partial/\partial y_j^\alpha$), we can express the $k$-th term in the vertex as
\begin{equation}\!\!
\big((\nabla_{\alpha \dot\gamma}^{(1)} \partial_1^\alpha)(\nabla^{(2) \,\dot\gamma \beta} \partial_{2\beta})\big)^k\,\braket{\partial_1 \partial_3}^h \braket{\partial_2 \partial_3}^h\braket{\partial_1 \partial_2}^{2s-k-h}\:\Phi(x_1,y_1)\Phi(x_2,y_2) \mathcal C(x_3,y_3)\,\Big|_{\substack{x_i=x \\ y_i=0}}\,.\!
\end{equation}
This approach will be developed in more detail in \sec{sec:gravity-contact-operators}, where we will use it to express the local operators restoring parity at the level of the Compton amplitude.

\subsection{Vierbein expansion and nested derivatives}
\label{sec:vierbein-expansion}

Since the chiral-field formulation is designed to work with spinorial quantities by construction, it is simpler to work in the frame-like formalism, in which the perturbative expansion is implemented at the level of the vierbein instead of the metric.
In the symmetric-vierbein gauge, with signature $(+,-,-,-)$, we write
\begin{equation}
\begin{aligned}
e^a{}_\mu = &\,\delta^a_\mu+\kappa \,h^a{}_\mu\,, \qquad\;\qquad h_{ab}=h_{ba}\,,\\
h_{\alpha\beta\dot\alpha\dot\beta}
:= &\,\sigma^a_{\alpha\dot\alpha}\sigma^b_{\beta\dot\beta}h_{ab}\,, \qquad \quad
h_{\alpha\beta\dot\alpha\dot\beta} = h_{\beta\alpha\dot\beta\dot\alpha}\,.
\end{aligned}
\label{eq:vierbein-perturbation}
\end{equation}
The background vierbein identifies world and frame indices order by order, allowing the perturbative coefficients to be expressed using background Pauli matrices.
In particular,
\begin{equation}
 g_{\mu\nu}=\eta_{\mu\nu}+2\kappa\,h_{\mu\nu}
 +\kappa^2 \,h_{\mu\rho}h^\rho{}_\nu\,.
\label{eq:vierbein-metric-relation}
\end{equation}
Thus the $2 \kappa h$ term agrees with the metric perturbation only at linear order, and the quartic vertices derived below will differ from the ones obtained from metric perturbation theory, being related to them by the above nonlinear field redefinition.

Writing spinor indices explicitly and setting $|e|:=\det\{e^a{}_\mu\}$, the Lagrangian \eqref{eq:Kerr-Lagrangian} is
\begin{align}
\label{eq:KerrLagrangianFramelike}
\mathcal{L}_{\mathrm{Kerr}}  = |e| \Bigg\{ &
   \frac12 \nabla_\mu \Phi^{\ga(2s)} \nabla^\mu\Phi_{\ga(2s)}-\frac{m^2}2\Phi^{\ga(2s)} \Phi_{\ga(2s)} \\
 - \frac14 \sum_{k=0}^{2s-2} & \frac{2s-1-k}{m^{2k}}\nabla_{\gd(k)\gdd(k)}\Phi^{\gd(k)\ga(2s-k)} C_-\fdu{\ga\ga}{\gb\gb} \nabla^{\gb(k)\gdd(k)}\Phi_{\ga(2s-k-2)\gb(k+2)} \Bigg\}+\mathcal{O}(R^2)\,. \nn
\end{align}
We use the multi-index notation $\alpha(n)=(\alpha_1\cdots\alpha_n)$.
The frame-covariant derivatives are
\begin{equation}
 \nabla_{\gamma\dot\gamma}
 :=\sigma^a_{\gamma\dot\gamma}e_a{}^\mu\nabla_\mu\,, \qquad \quad
 \nabla_{\gamma(k)\dot\gamma(k)}
 :=\nabla_{(\gamma_1(\dot\gamma_1}\cdots
       \nabla_{\gamma_k)\dot\gamma_k)}\,.
\label{eq:frame-nested-derivatives}
\end{equation}
Each frame-covariant derivative~\eqref{eq:covariant-derivative} includes both an inverse-vierbein-dressed partial derivative and a spin connection.
In a nested derivative, every outer covariant derivative acts on all undotted and dotted indices introduced by the inner derivatives, as well as on the matter indices.
Its ordinary derivative also differentiates the inverse vierbeins and spin connections generated by the inner derivatives.
Keeping these actions is essential for the off-shell quartic vertex.

\subsection{Cubic and quartic matter-graviton vertices}
\label{sec:matter-graviton-vertices}

We take all momenta to be incoming, denoting the chiral-field momenta by $p_1$ and $p_2$ and the graviton momenta by $p_3$ and $p_4$:
\begin{equation}
 p_1+p_2+p_3=0\quad\hbox{(cubic)}\,,\qquad
 p_1+p_2+p_3+p_4=0\quad\hbox{(quartic)}\,.
 \label{eq:vertex-momentum-conservation}
\end{equation}
Expanding the terms in the Lagrangian~\eqref{eq:KerrLagrangianFramelike} depending on the vierbein around the Minkowski background one can derive Feynman rules for this theory. To provide compact forms for the interaction vertex rules for each matter leg we introduce a commuting auxiliary spinor $\xi_i$,
and for each graviton an unrestricted auxiliary bispinor $\epsilon_{i}$ to soak up all free indices. These auxiliary (bi)spinors should not be confused with their corresponding on-shell variables $\lambda_i,\varepsilon_i$. 
Importantly, the auxiliary bispinor $\epsilon$ is assumed to be neither transverse nor null, to preserve the off-shell longitudinal and traceful graviton components, required for gauge invariance. 
The auxiliary spinors $\xi_i$ are unconstrained and commute also when the matter fields are fermionic.

In the Feynman rules below, all expressions are interpreted as polynomials: empty sums vanish,
terms with zero integer prefactors are omitted before their powers are
evaluated, and zeroth powers are polynomial constants even when their
base vanishes. 

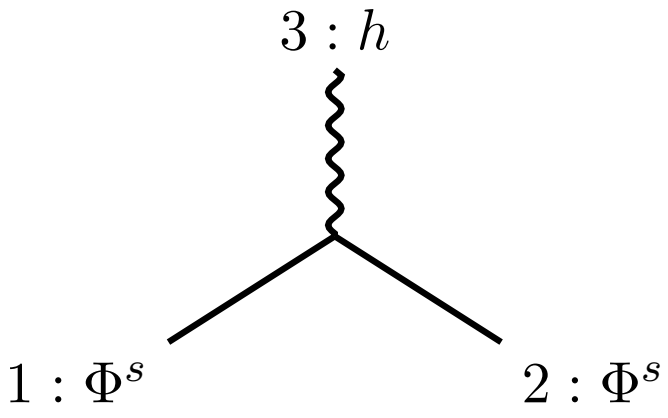
\begin{figure}[h]
\centering
\begin{minipage}[c]{0.2\textwidth}
\begin{tikzpicture}
\begin{feynman}
\vertex (v)  at (0,0);
\vertex (p1) at (-1.1,-0.70);
\vertex (p2) at ( 1.1,-0.70);
\vertex (h)  at ( 0, 1.1);
\diagram*{
    (p1) -- [plain, very thick] (v)
         -- [plain, very thick] (p2),

    (v)  -- [photon, very thick] (h),
};
\node[below left]  at (p1) {$1:\Phi^s$};
\node[below right] at (p2) {$2:\Phi^s$};
\node[above] at (h)  {$3:h$};
\end{feynman}
\end{tikzpicture}
\end{minipage}
\hfill
\begin{minipage}[c]{0.66\textwidth}
\begin{align}
\frac{\mathcal{V}_3}{\kappa}=\left\{
\begin{aligned}
 &
 \Big[
 2(p_1\!\cdot \epsilon_3)(p_2\!\cdot \epsilon_3)
 -(p_1\!\cdot p_2+m^2)\epsilon_3^2
 \Big]\langle\xi_1\xi_2\rangle^{2s}
 \\[2pt]
 &+\frac{s}{2}\langle\xi_1\xi_2\rangle^{2s-1}
 (p_1-p_2)\!\cdot \epsilon_3\,
 \langle\xi_1|[p_3,\epsilon_3]|\xi_2\rangle
 \\[2pt]
 &-\frac1{24}\Big[
 3\langle\xi_1|[p_3,\epsilon_3]|\xi_2\rangle^2
 +4\bigl(p_3^2\epsilon_3^2-(p_3\!\cdot \epsilon_3)^2\bigr)
    \langle\xi_1\xi_2\rangle^2
 \Big]
 \\[2pt]
 &\times
 \sum_{j=0}^{2s-2}(2s-j-1)
   \langle\xi_1\xi_2\rangle^{2s-j-2}
   \left(-\frac{\langle\xi_1|p_1p_2|\xi_2\rangle}{m^2}\right)^j
 \,.
\end{aligned}
\right.
\end{align}
\end{minipage}
\caption{
Three-point Feynman-rule interaction between two higher-spin matter fields
$\Phi^s$ and a graviton $h_{\mu\nu}$ with free indices saturated by auxiliary spinors.}
\label{fig:graviton-3pt-vertex}
\end{figure}

\paragraph{Cubic vertex.}
The cubic gravitational interaction $\mathcal V_3(\xi_1,\xi_2,\epsilon_3)$ is given in \fig{fig:graviton-3pt-vertex}.
The first two terms arise from the minimal interactions, while the rest arise from the linearized non-minimal interaction term, of the displayed terms in the Lagrangian \eqref{eq:Kerr-Lagrangian}. 

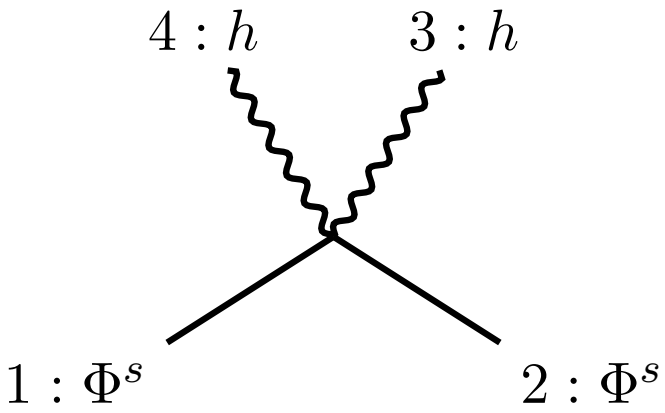
\begin{figure}[h]
\centering
\begin{minipage}[c]{0.2\textwidth}
\begin{tikzpicture}
\begin{feynman}
\vertex (v)  at (0,0);
\vertex (p1) at (-1.1,-0.70);
\vertex (p2) at ( 1.1,-0.70);
\vertex (h3)  at (0.7, 1.1);
\vertex (h4)  at (-0.7, 1.1);
\diagram*{
    (p1) -- [plain, very thick] (v)
         -- [plain, very thick] (p2),

    (v)  -- [photon, very thick] (h3),
    (v)  -- [photon, very thick] (h4),
};
\node[below left]  at (p1) {$1:\Phi^s$};
\node[below right] at (p2) {$2:\Phi^s$};
\node[above] at (h3)  {$~~\,3:h$};
\node[above] at (h4)  {$4:h~~\,$};
\end{feynman}
\end{tikzpicture}
\end{minipage}
\hspace{.5cm}
\begin{minipage}[c]{0.6\textwidth}
\begin{align}
\mathcal V_4= \kappa^2 \big(\mathcal{V}_4^{(1)}+\mathcal{V}_4^{(2)}+\mathcal{V}_4^{(3)}\big)\,. 
\end{align}
\end{minipage}
\caption{
The four-point Feynman-rule interaction between two spin $s$ matter fields
$\Phi^s$ and two gravitons $h$.
}
\label{fig:min-graviton-4pt-vertex}
\end{figure}

\paragraph{Quartic contact vertex.} The quartic interaction $\mathcal V_4$, from the displayed terms in the Lagrangian \eqref{eq:Kerr-Lagrangian}, is depicted in \fig{fig:min-graviton-4pt-vertex}. The three contributions arise from: the minimal interactions, from the interaction terms in the non-minimal Lagrangian with zeroth-order covariant derivatives and from the terms with first-order nested covariant derivatives, respectively. 

The graviton-label sum runs over $(i,j)\in\{(3,4),(4,3)\}$, whereas
the matter-label sum runs over $(k,\ell)\in\{(1,2),(2,1)\}$. The factor $(-1)^{2s(k-1)}$ implements graded exchange of the two matter legs. 

The explicit expressions for the $\mathcal{V}_4^{(r)}$ are
\begin{subequations}
\begin{align}
&\mathcal{V}_4^{(1)}=\langle\xi_1\xi_2\rangle^{2s}\Bigg\{
 \sum_{(i,j)=(3,4),(4,3)}
 \Big[2\epsilon_i^2(p_1\!\cdot \epsilon_j)(p_2\!\cdot \epsilon_j)
 -3(\epsilon_i\!\cdot \epsilon_j)(p_1\!\cdot \epsilon_i)(p_2\!\cdot \epsilon_j)\Big]\notag\\
&-(p_1\!\cdot p_2+m^2)
 \big[\epsilon_3^2\epsilon_4^2-(\epsilon_3\!\cdot \epsilon_4)^2\big]
 +\frac{s}{8}(\epsilon_3\!\cdot \epsilon_4)
 \operatorname{tr}\!\big([p_3,\epsilon_3][p_4,\epsilon_4]\big)
 \Bigg\}+\frac{s}{4}\langle\xi_1\xi_2\rangle^{2s-1}
 \sum_{(i,j)}\Bigg\{\notag\\
&\quad 2\epsilon_i^2(p_1-p_2)\!\cdot \epsilon_j\,
 \langle\xi_1|[p_j,\epsilon_j]|\xi_2\rangle-(\epsilon_i\!\cdot \epsilon_j)(p_1-p_2)\!\cdot \epsilon_j\,
 \langle\xi_1|[3p_i+p_j,\epsilon_i]|\xi_2\rangle \nn \\
&\quad +\Big[(\epsilon_i\!\cdot \epsilon_j)(p_1-p_2)\!\cdot p_j
 -2(p_j\!\cdot \epsilon_i)(p_1-p_2)\!\cdot \epsilon_j\Big]
 \langle\xi_1|[\epsilon_i,\epsilon_j]|\xi_2\rangle
 \Bigg\}\notag\\
&\quad +\frac{s(2s-1)}4\langle\xi_1\xi_2\rangle^{2s-2}
 (\epsilon_3\!\cdot \epsilon_4)
 \langle\xi_1|[p_3,\epsilon_3]|\xi_2\rangle
 \langle\xi_1|[p_4,\epsilon_4]|\xi_2\rangle\,,
 \label{eq:Vmin}
\end{align}
\begin{align}
&\mathcal{V}_4^{(2)}=-\sum_{n=0}^{2s-2}(2s-n-1)
 \langle\xi_1\xi_2\rangle^{2s-n-2}
 \left(-\frac{\langle\xi_1|p_1p_2|\xi_2\rangle}{m^2}\right)^n
 \sum_{(i,j)}\Bigg\{\notag\\[2pt]
&\quad \frac18\langle\xi_1|[\epsilon_i,\epsilon_j]|\xi_2\rangle
 \Big[(\epsilon_i\!\cdot\epsilon_j)
 \langle\xi_1|[p_i,p_j]|\xi_2\rangle
 -(\epsilon_i\!\cdot p_j)
 \langle\xi_1|[p_i+p_j,\epsilon_j]|\xi_2\rangle
 \notag\\[1pt]
&\qquad\qquad
 +(\epsilon_i\!\cdot p_i)
 \langle\xi_1|[p_j,\epsilon_j]|\xi_2\rangle\Big]
 \notag\\[2pt]
&\quad +\frac18(\epsilon_i\!\cdot\epsilon_j)
 \langle\xi_1|[p_i,\epsilon_i]|\xi_2\rangle
 \langle\xi_1|[p_j,\epsilon_j]|\xi_2\rangle
 +\frac18\epsilon_i^2
 \langle\xi_1|[p_j,\epsilon_j]|\xi_2\rangle
 \langle\xi_1|[p_j-p_i,\epsilon_j]|\xi_2\rangle
 \notag\\[2pt]
&\quad +\frac{\langle\xi_1\xi_2\rangle^2}{6}
 \Big[\frac12\epsilon_i^2\epsilon_j^2(p_i-p_j)^2
 +(\epsilon_i\!\cdot\epsilon_j)^2(p_i\!\cdot p_j)
 -\epsilon_j^2\big[(\epsilon_i\!\cdot p_i)^2
 +(\epsilon_i\!\cdot p_j)^2
 \notag\\[1pt]
&\qquad\qquad
 -(\epsilon_i\!\cdot p_i)(\epsilon_i\!\cdot p_j)\big]
 +(\epsilon_i\!\cdot\epsilon_j)
 \big[\epsilon_i\!\cdot(p_i-p_j)\big](\epsilon_j\!\cdot p_i)\Big]
 \notag\\[2pt]
&\quad -\frac18\langle\xi_1|[p_j,\epsilon_j]|\xi_2\rangle
 \Big[(\epsilon_i\!\cdot p_j)
 \langle\xi_1|[\epsilon_i,\epsilon_j]|\xi_2\rangle
 +(\epsilon_i\!\cdot\epsilon_j)
 \langle\xi_1|[p_j,\epsilon_i]|\xi_2\rangle\Big]
 \notag\\[2pt]
&\quad -\frac{\langle\xi_1\xi_2\rangle^2}{6}
 \Big[(\epsilon_i\!\cdot p_j)^2\epsilon_j^2
 +(\epsilon_i\!\cdot\epsilon_j)^2p_j^2
 -2(\epsilon_i\!\cdot\epsilon_j)(\epsilon_i\!\cdot p_j)
   (\epsilon_j\!\cdot p_j)\Big]
 \Bigg\}\,,
 \label{eq:VR2}
\end{align}
\begin{align}
&\mathcal{V}_4^{(3)}=-\frac12\sum_{(i,j)}\sum_{(k,\ell)}
 \sum_{n=1}^{2s-2}\frac{(2s-n-1)(-1)^{n+2s(k-1)}}{m^{2n}}
 \sum_{x=0}^{n-1}\Bigg\{\notag\\[-1pt]
&\quad\langle\xi_k\xi_\ell\rangle^{2s-n-2}
 \langle\xi_k|(p_k+p_j)p_\ell|\xi_\ell\rangle^x
 \langle\xi_k|p_kp_\ell|\xi_\ell\rangle^{n-x-1}
 \times\bigg[\langle\xi_k|\epsilon_jp_\ell|\xi_\ell\rangle
 \bigg(\frac18\langle\xi_k|[p_i,\epsilon_i]|\xi_\ell\rangle\notag\\[-1pt]
&\qquad\langle\xi_k|[p_j,\epsilon_j][p_i,\epsilon_i]|\xi_\ell\rangle
 +\frac16\big[p_i^2\epsilon_i^2-(p_i\!\cdot \epsilon_i)^2\big]
 \langle\xi_k\xi_\ell\rangle
 \langle\xi_k|[p_j,\epsilon_j]|\xi_\ell\rangle\bigg)\notag\\[2pt]
&{}+\bigg(\frac14\langle\xi_k|[p_i,\epsilon_i]|\xi_\ell\rangle^2
 \!+\!\frac13\big[p_i^2\epsilon_i^2-(p_i\!\cdot \epsilon_i)^2\big]
 \langle\xi_k\xi_\ell\rangle^2\bigg)
 \!\times\!\bigg(\frac{\epsilon_j^2}{2}\langle\xi_k|p_jp_\ell|\xi_\ell\rangle
\!-\!\big[(p_k+\tfrac12 p_j)\!\cdot \epsilon_j\big]\notag\\[2pt]
&\quad\langle\xi_k|\epsilon_jp_\ell|\xi_\ell\rangle\bigg)\bigg]
+\Big(\frac14\langle\xi_k|[p_i,\epsilon_i]|\xi_\ell\rangle^2
 +\frac13\big[p_i^2\epsilon_i^2-(p_i\!\cdot \epsilon_i)^2\big]
 \langle\xi_k\xi_\ell\rangle^2\Big)
 \frac{\langle\xi_k|\epsilon_jp_\ell|\xi_\ell\rangle}{4}\\[-1pt]
&\quad\times\bigg[
 (2s-n-2)\langle\xi_k\xi_\ell\rangle^{2s-n-3}
 \langle\xi_k|[p_j,\epsilon_j]|\xi_\ell\rangle
 \times\langle\xi_k|(p_k+p_j)p_\ell|\xi_\ell\rangle^x
 \langle\xi_k|p_kp_\ell|\xi_\ell\rangle^{n-x-1}\notag\\[2pt]
&\quad+x\langle\xi_k\xi_\ell\rangle^{2s-n-2}
 \langle\xi_k|(p_k+p_j)p_\ell|\xi_\ell\rangle^{x-1}
 \langle\xi_k|p_kp_\ell|\xi_\ell\rangle^{n-x-1}
 \times\langle\xi_k|[p_j,\epsilon_j](p_k+p_j)p_\ell|\xi_\ell\rangle\notag\\[2pt]
&\quad+(n{-}x{-}1)\langle\xi_k\xi_\ell\rangle^{2s-n-2}
 \langle\xi_k|(p_k+p_j)p_\ell|\xi_\ell\rangle^x
 \langle\xi_k|p_kp_\ell|\xi_\ell\rangle^{n-x-2}
 \times\langle\xi_k|p_k[p_j,\epsilon_j]p_\ell|\xi_\ell\rangle
 \bigg]\Bigg\}\,. \notag
\end{align}
\end{subequations}

\subsubsection{Recovering tensor vertices}

The generating polynomials have degree $2s$ in each $\xi_i$ and degree two in each graviton auxiliary bispinor.
To expose their free indices, differentiate with respect to the auxiliary components and divide by the corresponding factorials.
For example, we have
\begin{equation}
\begin{aligned}
 \mathcal V_3(\xi_1,\xi_2,\epsilon_3) &
 = \mathcal V_3^{\alpha_1\cdots\alpha_{2s}\,
 \beta_1\cdots\beta_{2s}\,\gamma_1\gamma_2\dot\gamma_1\dot\gamma_2}
 \xi_{1\alpha_1}\!\cdots\xi_{1\alpha_{2s}} \xi_{2\beta_1}\!\cdots\xi_{2\beta_{2s}}
\epsilon_{3\,\gamma_1\dot\gamma_1}\epsilon_{3\,\gamma_2\dot\gamma_2}\,, \\\!\!
 \mathcal V_3^{\alpha_1\cdots\alpha_{2s}\,\beta_1\cdots\beta_{2s}\,\gamma_1\gamma_2\dot\gamma_1\dot\gamma_2} &
 = \frac{1}{2![(2s)!]^2}\,
 \frac{\partial^{4s+2}\mathcal V_3}
 {\partial\xi_{1\alpha_1}\!\cdots\partial\xi_{1\alpha_{2s}}
  \partial\xi_{2\beta_1}\!\cdots\partial\xi_{2\beta_{2s}}
  \partial\epsilon_{3\,\gamma_1\dot\gamma_1}\partial \epsilon_{3\,\gamma_2\dot\gamma_2}}\,.
\end{aligned}
\end{equation}
For the quartic vertex, differentiate $2s$ times with respect to each of
$\xi_i$ and twice with respect to the $\epsilon_i$, and divide by $(2!)^2[(2s)!]^2$.

\subsection{Kerr four-point amplitudes}
\label{sec:gravity-amplitudes}

Using the given Feynman rules, it is now possible to obtain an analytic expression for the Compton amplitude at any spin and for all graviton helicity configurations generated by the Lagrangian~\eqref{eq:Kerr-Lagrangian}.
Below we discuss the results in the various helicity configurations.

\subsubsection{Plus-plus helicity}

As discussed in~\rcite{Ochirov:2022nqz}, the minimal part of \eqn{eq:Kerr-Lagrangian} yields the following four-point amplitude in the plus-plus same-helicity sector: 
\begin{equation}
\label{eq:A4ptPlusPlus}
i  \mathcal{M}(\ms{1}^s\!,\ms{2}^s\!,3^+\!,4^+)=\frac{i \kappa^2}{m^{2s-4}}\frac{\langle\ms{2 1}\rangle^{2 s}[ 3 4 ]^4 }{s_{12} t_{13} t_{14}}\,,
\end{equation}
which factorizes consistently into Kerr three-point amplitudes on its poles. The Mandelstam variables appear as $s_{ij}=(p_i+p_j)^2$ and $t_{1j}=2p_1\cdot p_j=s_{1j}-m^2$, with the relation $s_{12}+t_{13}+t_{14}=0$.  

Since the non-minimal interactions in \eqn{eq:Kerr-Lagrangian} require at least one negative-helicity graviton to be non-vanishing, our Lagrangian produces the correct expression for the amplitude in the $(++)$ helicity configuration by construction.

\subsubsection{Minus-plus helicity}

To express the Compton amplitude obtained from $\mathcal{L}_\text{Kerr}$ in a compact form, it is useful to follow \rcites{Cangemi:2023ysz,Cangemi:2023bpe} and define the following spin-dependent invariant combinations as natural variables that span a four-dimensional linear space\footnote{Compared to the conventions of~\rcites{Cangemi:2023ysz,Cangemi:2023bpe}, we here made the variables dimensionless.}
\begin{equation}
\begin{aligned}
&\varsigma_1=\frac{\langle {\bm 1}|1 {+} 4|{\bm 2}]}{m^2}\,,~~~\bar \varsigma_1=\frac{[{\bm 1}|1 {+} 4|{\bm 2}\rangle}{m^2}=-\varsigma_2+\varsigma_3 + \varsigma_4\,, \\
&\varsigma_2=\frac{\langle {\bm 2}|1 {+} 3|{\bm 1}]}{m^2}\,,~~~\bar \varsigma_2=\frac{[{\bm 2}|1 {+} 3|{\bm 1}\rangle}{m^2}=-\varsigma_1+\varsigma_3 + \varsigma_4\,, \\
&\varsigma_3=\frac{\langle \ms{21}\rangle}{m}\,,~~~~~~~~~~
\varsigma_4=\frac{[\ms{21}]}{m}\,, \\
&\varsigma_5=\varsigma_1 - \varsigma_2 +  \varsigma_4=\varsigma_1 +\bar \varsigma_1 -  \varsigma_3\,, \\
&\tilde\varsigma_5=\varsigma_2 - \varsigma_1 +  \varsigma_4=\varsigma_2 +\bar \varsigma_2 -  \varsigma_3\,,
\label{eq:varsigmasDef}
\end{aligned}
\end{equation}
as well as the vector variable
\begin{equation}
 \rho^\mu := \frac{1}{2}\left(
 \langle\ms{2}|\sigma^\mu|\ms{1}]
 +\langle\ms{1}|\sigma^\mu|\ms{2}]
 \right)\,.
 \label{eq:rho-definition}
\end{equation}
For integers $n\geq 1$ and $k\geq 0$, we also introduce  the complete
homogeneous symmetric polynomials
\begin{equation}
P_n^{(k)}(\varsigma_1,\ldots,\varsigma_n)
:= \sum_{i=1}^{n}
\frac{\varsigma_i^{\,k}}
{\prod\nolimits_{j\neq i}^n
(\varsigma_i-\varsigma_j)}= \sum_{\substack{a_1,\ldots,a_n\geq 0\\
                  a_1+\cdots+a_n=k-n+1}}
\varsigma_1^{a_1}\cdots\varsigma_n^{a_n}\,.
\label{eq:homogeneous-symmetric-polynomials}
\end{equation}
These polynomials have degree $k-n+1$, with
\begin{equation}
P_n^{(k)}=0 \quad (k<n-1)\,,
\qquad
P_n^{(n-1)}=1\,.
\end{equation}
For negative $k$, the vanishing is understood as a convention.

In terms of these variables, the generic-spin Compton amplitude in the opposite-helicity sector, obtained from the displayed minimal and linear-in-Weyl interactions of \eqn{eq:Kerr-Lagrangian}, can be worked out through our Feynman rules to take the following compact form:
\begin{align}
 \mathcal{M}(\ms{1}^s\!,\ms{2}^s\!,3^-\!,4^+)
 ={}&\frac{\langle3|1|4]^4P_1^{(2s)}}{s_{12}t_{13}t_{14}}
 -\frac{\braket{\ms{1}3}[4\bm2]\langle3|1|4]^3}
        {m^2s_{12}t_{13}}P_2^{(2s)}\nonumber\\
 &+\frac{\braket{\ms{1}3}\braket{3\bm2}[\ms{1}4][4\bm2]}
          {m^4s_{12}}
   \Bigl(\langle3|1|4]^2P_2^{(2s-1)}
        +\langle3|\rho|4]^2P_4^{(2s-1)}\Bigr)\nonumber\\
 &+\frac{\braket{\ms{1}3}\braket{3\bm2}[\ms{1}4][4\bm2]}
          {m^4s_{12}}
   \langle3|1|4]\langle3|\rho|4]
   \Bigl(P_2^{(2s-2)}
        -\varsigma_3\varsigma_4P_4^{(2s-2)}\Bigr)\nonumber\\
 &-\frac{\braket{\ms{1}3}^2\braket{3\bm2}^2
          [\ms{1}4]^2[4\bm2]^2}{m^6}
       \varsigma_3\varsigma_4
       P_{6|\varsigma_3\varsigma_4}^{(2s-1)}\,.
 \label{eq:quantumcomptonpm}
\end{align}
In the expression above, the arguments suppressed in $P_n^{(k)}$ are canonically $(\varsigma_1,\ldots,\varsigma_n)$ for $n\leq4$. Additional arguments are specified after the vertical bar in the subscript, thus $P_{6|\varsigma_3\varsigma_4}^{(2s-1)}:=P_6^{(2s-1)}(\varsigma_1,\varsigma_2,\varsigma_3,\varsigma_4,\varsigma_3,\varsigma_4)$.

The amplitude \eqref{eq:quantumcomptonpm} transforms correctly under parity, and it has the correct poles in order to factorize into the expected three-point amplitudes, without extra spurious singularities for any spin. Yet, it is still not fully satisfactory as an amplitude that originates from a consistent higher-spin theory, since, as will be discussed in \sec{sec:Classical}, the term involving the $P_6^{(2s-1)}$ polynomial diverges in the $\hbar \to 0$ limit. More precisely, its divergent term can be written (in terms of classical variables explained in~\sec{sec:Classical}) as
\be \label{eq:superCterm}
-m^4 \frac{(p \cdot \chi)^4}{(p \cdot q_\perp)^5} \frac{z}{y} (w^2 - z^2)^2  \tilde E_y+ {\cal O} (\hbar^0)\,,
\ee
where $\tilde E_y = \partial_y \tilde E$ is the derivative of the entire function $\tilde E(x,y,z)$ introduced in~\rcite{Cangemi:2023bpe},
\begin{equation}
\label{eq:Etilde}
 \widetilde{E}(x,y,z)
 =\frac{2x\cosh y+(x^2+y^2-z^2)\operatorname{sinhc} y}
 {\big[(x-y)^2-z^2\big]\big[(x+y)^2-z^2\big]}
 +\left(\substack{y\leftrightarrow z\\x\to -x}\right)e^x\,.
\end{equation}
Thus, while parity requires no extra contact terms beyond the cubic Lagrangian in \eqn{eq:Kerr-Lagrangian}, a finite classical limit will need the introduction of new quartic interactions. Indeed, the amplitude \eqref{eq:quantumcomptonpm} is very reminiscent of the one presented in \rcite{Cangemi:2023bpe}, except that there the $P_6^{(2s-1)}$ polynomial is absent, and instead replaced by $P_5^{(2s-2)}$ polynomials. We will return to this discussion in~\sec{Sec:OH-classical-limit}.

\subsubsection{Minus-minus helicity and parity constraints}

Let us now turn to the more cumbersome computation of the Compton amplitude in the
minus-minus helicity sector. Using the Feynman rules derived in
\sec{sec:matter-graviton-vertices}, we obtain an analytic
expression for the amplitude generated by the terms displayed
explicitly in \eqn{eq:Kerr-Lagrangian}, for arbitrary spin $s$.

The computation involves four Feynman diagrams: two massive-particle
exchange diagrams in the $t$ and $u$ channels, a graviton
exchange diagram in the $s$ channel involving the three-graviton vertex from the Einstein--Hilbert action, and a
contact diagram arising from the quartic matter-graviton vertex
$\mathcal V_4$. In particular, the massive-particle exchange diagrams
receive contributions involving zero, one or two insertions of the
non-minimal cubic interaction linear in $C_-$, while the quartic
vertex already contains contributions from both the minimal and
non-minimal parts of the Lagrangian.

After performing the contractions over the internal states and
simplifying the resulting expressions using momentum conservation,
the Dirac equation for the massive spinors and the transversality
of the graviton polarizations, we find that the contribution
arising purely from minimal interactions takes the relatively
simple form
\beal
i\mathcal M_{\mathrm{min}}^{(s)}(\ms{1}^s\!,\ms{2}^s\!,3^-\!,4^-)
=-\frac{i\braket{34}^2\langle\mathbf{21}\rangle^{2s-2}}
{m^{2s-2}s_{12}t_{13}t_{14}}
\Bigl\{ & m^2\braket{34}^2\langle\ms{12}\rangle
\bigl[(2s-1)\langle\ms{12}\rangle-2s[\ms{12}]\bigr]
\\& \quad -2s(2s-1)s_{12}
\langle\ms{1}3\rangle\langle\ms{1}4\rangle
\langle\ms{2}3\rangle\langle\ms{2}4\rangle\Bigr\}\,.
\label{eq:MminminMinimal}
\eeal
Here and in \app{app:ArbitrarySpinM} we have suppressed
the overall factor of $\kappa^2$.

The contributions involving non-minimal interactions are considerably
more lengthy, and we therefore relegate the full expression for
the amplitude at arbitrary spin to \app{app:ArbitrarySpinM}.
We shall illustrate the details of the computation in
\sec{sec:LagrangianGauge} for the simpler but structurally
similar case of gauge theory.

In a parity-preserving theory like gravity, negative- and positive-helicity sectors should be related by parity transformations. For the tree-level amplitudes considered
below, whose coefficients in the spinor-bracket basis are real
rational functions of the kinematic invariants, the action of
parity can equivalently be expressed in terms of complex
conjugation for real momenta. In particular, for two massive
spin-$s$ particles and an arbitrary number of gravitons, we can use that CPT and parity are equivalent, which implies that
\begin{align}
\label{eq:ParityConstraintGravity}
 \big[
 \mathcal M\big(
 \ms{1}^{(I_1\cdots I_{2s})},
 \ms{2}^{(J_1\cdots J_{2s})},
 3^{h_3},\ldots,n^{h_n}
 \big)\big]^*
 =&\,
 \big[{-}\sgn(p_1^0)\sgn(p_2^0)\big]^{2s} \prod_{j=3}^n \sgn(p_j^0)^{2h_j} \\ & \times\!
 \mathcal M\big(
 \ms{1}_{(I_1\cdots I_{2s})},
 \ms{2}_{(J_1\cdots J_{2s})},
 3^{-h_3},\ldots,n^{-h_n}
 \big)\,, \nn
\end{align}
where for once we have made all quantum numbers as explicit as possible. The subtle overall sign depending on the particle energies is convention-dependent
and is consistent with our chosen spinor conjugation rules:\footnote{In \rcite{Cangemi:2023ysz}, the sign in \eqn{eq:ParityConstraintGravity} was taken as +1,
since all massless particles have integer spin 1,
and particle $\ms{1}$ was assumed to be incoming and particle $\bar{\ms{2}}$ outgoing.
}
\be
\text{massless: }\ket{p}^*\!= \sgn(p^0) [p|\,, \qquad \quad
\text{massive: }\left\{
\begin{aligned}\ket{p^I}^*\!&= \sgn(p^0) [p_I|\,, \\
[p^I|^*\!&\overset{\substack{\Updownarrow\\~}}{=} -\sgn(p^0) \ket{p_I}\,,
\end{aligned}\right.
\label{SpinorConjugation}
\ee
which in particular imply
\be
\braket{2^J 1^I}^*\!= -\sgn(p_1^0) \sgn(p_2^0) [2_J 1_I]\,.
\ee
In other words, \eqn{eq:ParityConstraintGravity} expresses CPT, which, when combined with real coefficients, implies parity. The actual parity implies  \begin{align}
\label{eq:ParityConstraintGravity2}
&\mathcal P\left[
 \mathcal M\big(
 \ms{1}^{(I_1\cdots I_{2s})},
 \ms{2}^{(J_1\cdots J_{2s})},
 3^{h_3},\ldots,n^{h_n}
 \big)\right]
=
 (-1)^{2s}\,
 \mathcal M\big(
 \ms{1}_{(I_1\cdots I_{2s})},
 \ms{2}_{(J_1\cdots J_{2s})},
 3^{-h_3},\ldots,n^{-h_n}
 \big)\,,
\end{align}
where $\mathcal P$ acts complex-linearly on the
spinor-helicity variables as specified in
\tab{tab:CPT}. The overall sign $(-1)^{2s}$
is the product of the intrinsic parities of a particle
and its antiparticle in the all-incoming convention.

At four points, parity requires the Compton amplitude in the minus-minus helicity sector to be
\begin{equation}
\label{eq:A4ptMinusMinus}
i  \mathcal{M}(\ms{1}^s\!,\ms{2}^s\!,3^-\!,4^-)\overset{\text{want!}}{=}\frac{i \kappa^2}{m^{2s-4}} \frac{[\ms{2 1}]^{2 s}\langle3 4 \rangle^4 }{s_{12} t_{13} t_{14}}\,.
\end{equation}

However, it was shown in~\rcite{Ochirov:2022nqz} that the minimal chiral-field Lagrangian fails to produce \eqn{eq:A4ptMinusMinus}, and while the linear in $C_-$ non-minimal terms in \eqn{eq:Kerr-Lagrangian} designed to restore parity at the level of the three-point amplitudes between two matter fields and a graviton induce quartic interactions that contribute to $\mathcal{M}(\ms{1}^s\!,\ms{2}^s\!,3^-\!,4^-)$, we find in our computation that their contribution alone does not suffice to correct the result from the minimal interactions.
The minus-minus helicity amplitude displayed in \app{app:ArbitrarySpinM} has the same pole structure as \eqn{eq:A4ptMinusMinus} and thus factorizes correctly into lower-point Kerr amplitudes as desired, but differs from the parity-preserving amplitude by local contact terms that must be removed in order to restore parity at quartic order. 

The strategy to find the parity-restoring contact terms rests on the fact that a linearized anti-self-dual Weyl spinor $C^{(1)}_{\alpha\beta\gamma\delta}$ vanishes when put on shell with plus helicity, and becomes proportional to four undotted momentum spinors for minus helicity:
\begin{equation}
    \left.C_{-\alpha\beta\gamma\delta}\right|_{\varepsilon_+(p)}=0\,, \quad~~~ \left.C_{-\alpha\beta\gamma\delta}\right|_{\varepsilon_-(p)}=2\kappa \,|p\rangle_{\alpha}|p\rangle_{\beta}|p\rangle_{\gamma}|p\rangle_{\delta}\,.
\end{equation}

This implies that adding operators quadratic in $C_-$ to~\eqn{eq:Kerr-Lagrangian} will leave the $(++)$ and $(+-)$ sectors unaffected at the level of the four-point amplitude, while modifying its local part in the $(--)$ helicity sector. We can therefore in principle introduce new non-minimal terms in the Lagrangian involving two factors of $C_-$ coupled to two chiral fields in order to account for the contact terms required to restore parity without spoiling the form of the amplitude in the other helicity sectors. The task is then to find the appropriate operators.

\subsection{Finding parity-restoring contact terms for negative helicities}
\label{sec:contact-terms}

While perhaps conceptually more intuitive, working at the level of Lagrangian operators comes with all the inconveniences related to field redefinition and integration by parts ambiguities. These can instead be removed by adopting an on-shell approach to fix the contact terms, and only then try to reconstruct the simplest Lagrangian insertions compatible with such on-shell local contributions to the amplitude. This is the approach we follow in this work.

Denote by $\mathcal{M}_{\mathcal{L}_3}(\ms{1}^s\!,\ms{2}^s\!,3^-\!,4^-)$ the amplitude obtained from the Lagrangian~\eqref{eq:Kerr-Lagrangian} including terms up to linear order in $C_-$, and $\mathcal{M}_{\mathcal{P}}(\ms{1}^s\!,\ms{2}^s\!,3^-\!,4^-)$ the desired parity-preserving amplitude~\eqref{eq:A4ptMinusMinus}. The goal is to find, for each given spin $s$, the local on-shell contribution $C^{(s)}$ relating them, namely 
\begin{equation}
\label{eq:MCdef}
  C^{(s)}:= \mathcal{M}_{\mathcal{P}}(\ms{1}^s\!,\ms{2}^s\!,3^-\!,4^-)- \mathcal{M}_{\mathcal{L}_3}(\ms{1}^s\!,\ms{2}^s\!,3^-\!,4^-)\,.
\end{equation}

At each given spin we can compute the contact contribution by simply subtracting the terms in the right-hand side of \eqn{eq:MCdef}. However, generically these expressions are very complicated functions, and our goal is to find a simple expression valid at arbitrary spin such that we can reconstruct the Lagrangian insertions producing them. 

In order to do so, we assume a simple polynomial ansatz for $C^{(s)}$ in terms of suitable kinematical variables and fit it by matching numerically to~\eqn{eq:MCdef} at sufficient kinematical configurations. 
We choose the $\varsigma$ variables defined in \eqn{eq:varsigmasDef}, supplemented by the Mandelstam variables to describe the parity-restoring local contributions to the amplitude.

It is also useful to introduce a set of independent building blocks for the possible structures arising from different index contraction patterns among two anti-self-dual Weyl curvature spinors. This set is five-dimensional and spanned by the following structures, classified by the value of the spin of the matter fields at which they can first arise:
\beal
\label{eq:gravitybasis}
\text{spin-0}:&~~\;\,T_0:= \braket{34}^4\,,  \\
\text{spin-1/2}:&~T_{1/2}:= \frac{1}{m} \braket{34}^3 (\braket{\ms{1}3}\braket{4\ms{2}} +\braket{\ms{1}4} \braket{3\ms{2}} )\,, \\
\text{spin-1}:&~~\;\,T_1 := \frac{1}{m^2} \braket{34}^2 \braket{\ms{1}3} \braket{\ms{1}4} \braket{3\ms{2}} \braket{4\ms{2}}\,, \\
\text{spin-3/2}:&~T_{3/2} := \frac{1}{m^3} \braket{34} \braket{\ms{1}3} \braket{\ms{1}4} \braket{3\ms{2}} \braket{4\ms{2}} (\braket{\ms{1}3}\braket{4\ms{2}} +\braket{\ms{1}4} \braket{3\ms{2}} )\,, \\
\text{spin-2}:&~~\;\,T_2 := \frac{1}{m^4} (\braket{\ms{1}3} \braket{\ms{1}4} \braket{3\ms{2}} \braket{4\ms{2}})^2\,.
\eeal
The $T_k$ are defined to have mass dimension 4 as expected for a curvature-squared interaction. For completeness, the specific contraction patterns that generate the $T_k$ when put on shell at four points are
\begin{equation}
\left\{
\begin{alignedat}{2}
 &C_{-,3}^{\gamma\delta\varepsilon\zeta}C_{-,4\,\gamma\delta\varepsilon\zeta}
 &\quad&\xrightarrow{3^-\!,4^-}T_0\,,
 \\[2pt]
 &\lambda_1^\alpha\lambda_{2\beta}
 \Bigl(C_{-,3\,\alpha}{}^{\gamma\delta\varepsilon}
       C_{-,4\,\gamma\delta\varepsilon}{}^\beta
      -C_{-,4\,\alpha}{}^{\gamma\delta\varepsilon}
       C_{-,3\,\gamma\delta\varepsilon}{}^\beta\Bigr)
 &\quad&\xrightarrow{3^-\!,4^-}T_{1/2}\,,
 \\[2pt]
 &\lambda_1^{\alpha(2)}\lambda_{2\beta(2)}
 C_{-,3\,\alpha_1}{}^{\beta_1\gamma\delta}
 C_{-,4\,\alpha_2\gamma\delta}{}^{\beta_2}
 &\quad&\xrightarrow{3^-\!,4^-}T_1\,,
 \\[2pt]
 &\lambda_1^{\alpha(3)}\lambda_{2\beta(3)}
 \Bigl(C_{-,3\,\alpha_1\alpha_2}{}^{\beta_1\gamma}
  C_{-,4\,\alpha_3\gamma}{}^{\beta_2\beta_3}
  -C_{-,4\,\alpha_1\alpha_2}{}^{\beta_1\gamma}
   C_{-,3\,\alpha_3\gamma}{}^{\beta_2\beta_3}\Bigr)
 &\quad&\xrightarrow{3^-\!,4^-}T_{3/2}\,,
 \\[2pt]
 &\lambda_1^{\alpha(4)}\lambda_{2\beta(4)}
 C_{-,3\,\alpha_1\alpha_2}{}^{\beta_1\beta_2}
 C_{-,4\,\alpha_3\alpha_4}{}^{\beta_3\beta_4}
 &\quad&\xrightarrow{3^-\!,4^-}T_2\,,
\end{alignedat}
\right.
\label{eq:weyl-contraction-patterns}
\end{equation}
where the Weyl spinor curvatures were labeled to choose a specific graviton leg ordering, and  the $\lambda_i^{\alpha(r)}
 :=\lambda_i^{\alpha_1}\cdots\lambda_i^{\alpha_r}$ implement the contraction of the remaining indices with the massive on-shell wavefunctions, as should be the case when putting these contact terms on-shell to consider their contribution to four-point amplitudes. Note that the spin 1/2 and 3/2 structures vanish for identical curvatures at the same point; in local interactions they must be dressed by an antisymmetric tensor supplied by derivatives acting on the Weyl curvatures to yield a non-vanishing contribution.

In terms of these objects, the ansatz used to fit the contact term contribution should correspond to the sum of all the $T_k$'s dressed by a polynomial in the $\varsigma$ and Mandelstam variables, with degree $2s-2k$ in the $\varsigma$ in order for the ansatz to have the right little-group weight $2s$ in the massive spinors. To keep the ansatz as simple as possible, we impose the additional constraint that the number of derivatives in the quartic interactions must be bounded from above by the number of derivatives of the exchange diagrams involving non-minimal cubic vertices from~\eqref{eq:Kerr-Lagrangian}, namely $N_{\rm der.}\leq8s-6$. Finally, we use the observation that a factor of $\varsigma_4$ can always be factored out and that the Mandelstam variables $s_{13}$ and $s_{14}$ always appear multiplied by the variable $\varsigma_4$ to arrive at the form of our ansatz:
\begin{equation}
\label{eq:Cansatz}
 C^{(s)} = \frac{\varsigma_4 }{m^2}\sum_{k }T_{k}\, Q_k^{(s)}(\varsigma_1,\varsigma_2,\varsigma_3,\varsigma_4,\frac{s_{13}\varsigma_4}{m^2}, \frac{s_{14} \varsigma_4}{m^2})\,,\quad k\in \{0,1/2,\dots,2\}\,,
\end{equation}
where the $Q_k^{(s)}$ are polynomials of degree $2s-2k-1$ subject to the constraint
\begin{equation}
    \alpha_1 +\alpha_2 +\alpha_4 + \alpha_{13} + 2\alpha_{14} \leq 4s-6\,,
\end{equation}
where $\alpha_{i}$ are the powers of the $\varsigma_i$ and $\alpha_{ij}$ is the power of $\varsigma_{j}s_{ij}/m^2$ in each monomial of $Q^{(s)}_k$. Note that $\varsigma_1, \varsigma_2, \varsigma_4, s_{13}, s_{14}$ correspond to two-derivative interactions while $\varsigma_3$ comes from the contraction of the massive wavefunctions and thus involves no derivatives, and $T_k \propto R^2$ carries 4 derivatives.

To find the explicit form of the contact terms we solve the linear system obtained by equating the ansatz~\eqref{eq:Cansatz} to the right-hand side of \eqn{eq:MCdef} in a sufficient number of kinematical configurations for each given spin. An efficient way to deal with this sort of problem are finite-field methods. We used this approach with the aid of the public package \texttt{FiniteFieldSolve}~\cite{Mangan:2023eeb}, using a rational parametrization for the spinors described in Appendix~\ref{sec:rationalspinors}.

Carrying out the above program, we found the polynomials producing the necessary contact terms up to spin $s=8$, which we then resummed into a generating function that predicts the contact terms for arbitrary spin. This generating function was checked explicitly against \eqn{eq:MCdef} up to $s=10$. Its precise form in terms of the $\varsigma_i$ variables and the structures $T_{k}$ is
\begin{align}
\label{eq:ContactTermsGravity}
\sum_{2s=0}^\infty C^{(s)} & = \frac{ \varsigma_4}{m^2(1 - \varsigma_4)} \Big[\Big(\frac{2}{ (1 - \varsigma_1) (1 - \bar\varsigma_1) (1 - \varsigma_3)^3} 
+ \frac{(2 - \varsigma_1 - \bar\varsigma_1)^2} { (1 - \varsigma_1)^2 (1 - \bar\varsigma_1)^2  (1 - \varsigma_3)^2  (1 - \varsigma_5)}\Big) T_2 \nn \\
& 
+ \Big(\frac{1}{(1 - \varsigma_3)^2 } + \frac{(2 - \varsigma_1 - \bar\varsigma_1)^2}{(1 - \varsigma_1) (1 - \bar\varsigma_1) (1 - \varsigma_3)  (1 - \varsigma_5)}   
+\frac{1}{(1 - \varsigma_5)^2} \Big) \frac{T_{3/2} - \varsigma_3 T_1}{2(1 - \varsigma_1) (1 - \bar\varsigma_1)} 
\nn \\ &
+ \frac{ T_1}{(1 - \varsigma_5)^3}
+ \frac{(\varsigma_1 \bar\varsigma_1-\varsigma_3)(T_{1/2} + \varsigma_3 T_{0})}{2(1 - \varsigma_5)^4}  
+ \frac{(\varsigma_1 \bar\varsigma_1-\varsigma_3)^2 T_{0}}{ (1 - \varsigma_5)^4 (1 - \frac{s_{14}}{m^2} \varsigma_4)}\Big] \nn \\
& +\Big\{ \varsigma_1 \to \varsigma_2,\, \bar \varsigma_1 \to \bar\varsigma_2, \, \varsigma_5 \to \tilde\varsigma_5, \, s_{14} \to s_{13}, \, T_k\to (-1)^{2k}T_k\Big\}\,.
\end{align}
The first few explicit low-spin contact terms that can be read off from \eqn{eq:ContactTermsGravity} are
\begin{equation}
\begin{split}
    &C^{(0)}=C^{(1/2)}=C^{(1)}=0\,, \quad C^{(3/2)}=\frac{\varsigma_4}{m^2}
   \left(\varsigma_3^2T_0+2T_1\right)\,,\\
   &C^{(2)}=\frac{\varsigma_4}{m^2}\Bigl[
   Q_0^{(2)}T_0
   -\frac12(\varsigma_1-\varsigma_2)
      (7\varsigma_3-\varsigma_4)T_{1/2}
   +(8\varsigma_4-6\varsigma_3)T_1
   \Bigr]\,,
\end{split}
\end{equation}
with $Q_0^{(2)}=
 3\varsigma_1\varsigma_2\varsigma_3-\frac32(\varsigma_1+\varsigma_2)\varsigma_3(\varsigma_3+\varsigma_4)+(5+s_{13}/m^2+s_{14}/m^2)\varsigma_3^2\varsigma_4$.

\subsection{From on-shell contact terms to Lagrangian operators}
\label{sec:gravity-contact-operators}

 Once the form for the contact terms that restore parity at the level of the four-point amplitudes is known for arbitrary spin, our next task is to find Lagrangian operators made up of two massive chiral fields and two anti-self-dual Weyl curvature spinors that generate them when put on shell. Naturally, there is no unique map from terms in the Lagrangian to on-shell contact terms, as infinitely many off-shell operators related by field redefinitions, integration by parts and the equations of motion can yield the same on-shell quantities. Thus, we simply look for the simplest operators that are compatible with the above contact terms, at any spin.

This can be achieved in a systematic way by using the generating functions defined in \eqn{eq:GeneratingFields} for the off-shell fields.
They involve the auxiliary spinors $y_j$ that are used to implement symmetrized spin contractions, while the distinguished coordinates $x_j$ allow to define covariant derivatives $\nabla^{(j)}:=\nabla_{x_j}$ that act only on the field with argument $x_j$.

Any quartic term in the Lagrangian containing two chiral fields and two anti-self-dual Weyl curvature spinors can be expressed as a differential operator acting on the object
\begin{equation}
 \Phi_s(x_1,y_1)\,\Phi_s(x_2,y_2)\,\mathcal{C}_-(x_3,y_3)\,\mathcal{C}_-(x_4,y_4)
 \label{eq:quartic-product}
\end{equation}
and evaluating the result at $x_1=x_2=x_3=x_4=x$, $y_1=y_2=y_3=y_4=0$. In particular, we can construct differential operators associated to each Weyl structure $T_k$ as well as for each kinematical variable $\varsigma$, $s_{ij}$ appearing in the contact terms, establishing a dictionary between the parity-restoring on-shell contact terms from the previous section and local operators. Define the basic index-contracting differential operators:
\begin{equation}
 \partial_{i\alpha}:=\frac{\partial}{\partial y_i^\alpha}\,,
 \qquad \quad
 D_{ij} := \epsilon^{\alpha\beta} \partial_{i\beta}\partial_{j\alpha}
  = \braket{\partial_i \partial_j}\,.
 \label{eq:Dij}
\end{equation}
The differential operators $\widehat{T}_k$ associated to the $T_k$'s from~\eqref{eq:gravitybasis} are defined as follows:
\begin{align}
 \widehat T_0
 &=\frac{1}{4}(D_{34})^4\,, \\
 \widehat T_{1/2}
 &=\frac{1}{4m}(D_{34})^3
   \bigl(D_{13}D_{42}+D_{14}D_{32}\bigr)\,, \\
 \widehat T_1
 &=\frac{1}{4m^2}(D_{34})^2
   D_{13}D_{42}D_{14}D_{32}\,, \\
 \widehat T_{3/2}
 &=\frac{1}{4m^3}D_{34}D_{13}D_{42}D_{14}D_{32}
   \bigl(D_{13}D_{42}+D_{14}D_{32}\bigr)\,, \\
 \widehat T_2
 &=\frac{1}{4m^4}(D_{13}D_{42})^2(D_{14}D_{32})^2\,.
 \label{eq:T-operators}
\end{align}
Similarly, the differential operators associated to the $\varsigma$ variables are
\begin{subequations}
\begin{align}
\label{eq:varsigma1DIFF}
 \widehat\varsigma_1
 &:=\frac{1}{m^3}
   (\nabla^{(1)}+\nabla^{(4)})_{\alpha\dot\alpha}
   \nabla^{(2)}_{\beta}{}^{\dot\alpha}
   \partial_1^{\alpha}\partial_2^{\beta}\,,\\
 \widehat\varsigma_2
 &:=-\frac{1}{m^3}
   \nabla^{(1)}_{\alpha\dot\alpha}
   (\nabla^{(1)}+\nabla^{(3)})_{\beta}{}^{\dot\alpha}
   \partial_1^{\alpha}\partial_2^{\beta}\,,\\
 \widehat\varsigma_3
 &:=-\frac{1}{m}D_{12}\,,\\
 \widehat\varsigma_4
 &:=\frac{1}{m^3}
   \nabla^{(1)}_{\alpha\dot\alpha}
   \nabla^{(2)}_{\beta}{}^{\dot\alpha}
   \partial_1^{\alpha}\partial_2^{\beta}\,,
 \label{eq:sigma-operators}
\end{align} \label{eq:sigmaAll}
\end{subequations}
with the remaining variables represented by the same polynomials in the hatted operators:
\begin{align}
\begin{aligned}
 \widehat{\bar\varsigma}_1
 &:=-\widehat\varsigma_2+\widehat\varsigma_3+\widehat\varsigma_4\,, \qquad
 & \widehat{\bar\varsigma}_2
 &:=-\widehat\varsigma_1+\widehat\varsigma_3+\widehat\varsigma_4\,,
 \\
 \widehat\varsigma_5
 &:=\widehat\varsigma_1-\widehat\varsigma_2+\widehat\varsigma_4\,, \qquad
 & \widehat{\widetilde\varsigma}_5
 &:=\widehat\varsigma_2-\widehat\varsigma_1+\widehat\varsigma_4\,.
\end{aligned}\label{eq:derived-sigma-operators}
\end{align}
Finally, the Mandelstam variables are associated to the following differential operators:
\begin{equation}
    \widehat s_{ij}:=-\frac{1}{2}
 (\nabla^{(i)}+\nabla^{(j)})_{\alpha\dot\alpha}
 (\nabla^{(i)}+\nabla^{(j)})^{\dot\alpha\alpha}\,.
 \label{eq:mandelstam-operators}
\end{equation}
These differential operators are associated to the on-shell quantities appearing in the contact terms in the sense that, when they act on the basic four-point field generating function~\eqref{eq:quartic-product}, they produce the derivative and index contraction patterns required to generate their associated on-shell object when putting the quartic term on shell.

We are now in a position to introduce a dictionary between each spin-$s$ contact term $C^{(s)}$ and a Lagrangian operator. Define the differential operator associated to the contact term $C^{(s)}$ by
\begin{equation}
   \widehat C^{(s)}:= C^{(s)} \bigg|_{\substack{\varsigma_i\to\widehat\varsigma_i,\;\\
                    s_{ij}\to\widehat s_{ij},\\
                    T_k\to\widehat T_k}}\,.
\end{equation}
Then, a quartic local operator in the Lagrangian that produces the spin-$s$ contact term when put on shell is
\begin{equation}
 \Delta\mathcal{L}^{(s)}_{--}
 =\frac{\sqrt{-g}}{2!\,2!}\,(-1)^{2s}m^{2s}\,\widehat C^{(s)} \Big[
 \Phi_s(x_1,y_1)
 \Phi_s(x_2,y_2)
 \mathcal{C}_-(x_3,y_3)\mathcal{C}_-(x_4,y_4) \Big]
 \Big|_{\substack{x_i=x\\y_i=0}}\,. 
 \label{eq:MMLocalOperator}
\end{equation}
Let us unpack the above prescription. Firstly, note that the operator must have exactly $2s$ derivatives on the auxiliary variable associated to each matter field and $4$ on the ones associated to each graviton for~\eqref{eq:MMLocalOperator} to yield a nonzero result, but this is guaranteed by the massive spin and graviton little-group weight constraint on the contact terms. Next, the action of $\widehat{C}^{(s)}$ implements the index contraction and derivative patterns necessary to mimic the contact term when the operator is put on shell, and its action must be evaluated before setting $x_i=x$, $y_i=0$.

The order of the two matter fields in \eqn{eq:quartic-product}
deserves some care. The contraction of their wavefunctions in the
order $1,2$ gives $\langle\ms{12}\rangle^{2s}/m^{2s}$, whereas
our four-point amplitudes use the order $2,1$, as in
\eqref{eq:A4ptPlusPlus} and~\eqref{eq:A4ptMinusMinus}.
In this convention, assigning leg $i$ to the field at $x_i$ gives
a Wick contraction with sign $(-1)^{2s}$, compensated by the
explicit factor in \eqn{eq:MMLocalOperator}.

Exchanging the two matter legs gives the same contribution, since
the exchange sign of $C^{(s)}$ cancels that of the matter fields.
The two graviton assignments likewise give equal contributions by
Bose symmetry. This accounts for the factor $1/(2!\,2!)$, while
$m^{2s}$ compensates the normalization of the two massive
wavefunctions.

These parity-restoring contact terms are crucial for extending our program to amplitudes with a larger number of external gravitons, as they yield contributions to the quartic Feynman vertices that must be added to those of \sec{sec:matter-graviton-vertices}. Yet, they can be ignored at the level of five-point amplitude computations, as their contribution to the $(+++)$ and $(++-)$ amplitudes is vanishing. While the former statement is trivial, as in that case the linearized $C_-$ forming the five-point contact interaction must be coupled to an on-shell positive-helicity graviton, which vanishes automatically, the fact that the $(++-)$ amplitude receives no contribution from the above quadratic in $C_-$ quartic interactions is non-trivial, and is proved in \app{app:5pts}. 
Since the other helicity sectors can be obtained from the above two by parity conservation, our construction provides a relatively simple way of accessing five-point amplitudes for massive particles of arbitrary spin.

\subsubsection{Low-spin examples}
\label{sec:gravity-low-spin-examples}

For completeness, let us briefly show the explicit Lagrangians for spins $s<3/2$, for which the new local quartic operators do not contribute, and thus follow directly from~\eqref{eq:Kerr-Lagrangian}.

\paragraph{Spin $0$.}
For a scalar the non-minimal sum is empty. Its
Lagrangian is
\begin{equation}
 \mathcal L^{(0)}
 =\frac{\sqrt{-g}}{2}
  \Bigl(g^{\mu\nu}\partial_\mu\Phi\,\partial_\nu\Phi
        -m^2\Phi^2\Bigr)\,.
 \label{eq:gravity-lagrangian-spin-zero}
\end{equation}

\paragraph{Spin $1/2$.}
For a spin 1/2 fermion the non-minimal sum is again empty, so its second-order chiral-field Lagrangian is
\begin{equation}
 \mathcal L^{(1/2)}
 =\frac{\sqrt{-g}}{2}
  \Bigl((\nabla_\mu\Phi^\alpha)(\nabla^\mu\Phi_\alpha)
        -m^2\Phi^\alpha\Phi_\alpha\Bigr)\,.
 \label{eq:gravity-lagrangian-spin-half}
\end{equation}

\paragraph{Spin $1$.}
A spin 1 field is the first one receiving contributions from the non-minimal interactions linear in $C_-$. Its coefficient is
$-(2s-k-1)/4=-1/4$, giving
\begin{equation}
 \mathcal L^{(1)}=\sqrt{-g}\bigg\{
   \frac12(\nabla_\mu\Phi^{\alpha\beta})
           (\nabla^\mu\Phi_{\alpha\beta})
  -\frac{m^2}{2}\Phi^{\alpha\beta}\Phi_{\alpha\beta}
 -\frac14\Phi^{\alpha\beta}
           C_{-\alpha\beta\gamma\delta}\Phi^{\gamma\delta}
 \bigg\}\,.
\label{eq:gravity-lagrangian-spin-one}
\end{equation}

\subsubsection{Spin-3/2 example}
The first example for which an $\mathcal{ O}(C_-^2)$ operator is needed to restore parity is at $s=3/2$.
The differential operator associated to the spin $s=3/2$ contact term obtained by the above prescription is
\begin{equation}
    \widehat{C}^{(3/2)}=\frac{\widehat{\varsigma}_4}{m^2}
   \left(\widehat{\varsigma}_3\:\!^2 \widehat{T}_0+2\widehat{T}_1\right)=\frac1{4m^7}
 \nabla^{(1)}_{\alpha\dot\eta}\nabla^{(2)}_{\beta}{}^{\dot\eta}\partial_1^\alpha\partial_2^\beta \Bigl[
 D_{12}^2D_{34}^4
 +2D_{34}^2(D_{13}D_{42})(D_{14}D_{32})
 \Bigr]\,.
\end{equation}
Applying \eqn{eq:MMLocalOperator}, we find the quartic term in the Lagrangian associated to this contact term:
\begin{align}
\label{eq:L4spin3halves}
    & \Delta\mathcal{L}^{(3/2)}_{--}
 =-\frac{\sqrt{-g}}{4}\,m^{3}\,\widehat C^{(3/2)} \bigg[
 \Phi_{3/2}(x_1,y_1)
 \Phi_{3/2}(x_2,y_2)
 \mathcal{C}_-(x_3,y_3)\mathcal{C}_-(x_4,y_4) \bigg]
 \Bigg|_{\substack{x_i=x\\y_i=0}} \\
 &=-\frac{\sqrt{-g}}{16 m^4}\Bigl[
 (\nabla_{\alpha\dot\eta}\Phi^{\alpha\mu\nu})
  (\nabla_{\beta}{}^{\dot\eta}\Phi^\beta{}_{\mu\nu})
  C_-^{\rho\sigma\kappa\lambda}
  C_{-\rho\sigma\kappa\lambda}
 +2(\nabla_{\mu\dot\eta}\Phi^{\mu\alpha\beta})
    (\nabla_\nu{}^{\dot\eta}\Phi^{\nu\gamma\delta})
  C_{-\alpha\delta}{}^{\rho\sigma}
  C_{-\beta\gamma\rho\sigma}
 \Bigr]\,. \nn
\end{align}
Using the identity
\begin{equation}
2\,C_{-\alpha\beta}{}^{\rho\sigma}
   C_{-\gamma\delta\rho\sigma}=\frac{1}{2}\left(
 \epsilon_{\alpha\gamma}\epsilon_{\beta\delta}
 +\epsilon_{\alpha\delta}\epsilon_{\beta\gamma}
\right)
C_-^{\rho\sigma\kappa\lambda}
C_{-\rho\sigma\kappa\lambda}
+2\,C_{-\alpha(\gamma}{}^{\rho\sigma}
       C_{-\delta)\beta\rho\sigma}\,,
\end{equation}
consequence of the fully symmetric nature of $C_-$, we can write the spin-$3/2$ contact interaction in a simpler way:
\begin{equation}
\label{eq:L4spin3halvessimp}
   \Delta\mathcal{L}^{(3/2)}_{--}
   =\frac{\sqrt{-g}}{8m^4}
 (\nabla_{\mu\dot\eta}\Phi^{\mu\alpha\beta})
 C_{-\alpha\beta}{}^{\rho\sigma}
 C_{-\rho\sigma}{}^{\gamma\delta}
 (\nabla^{\dot\eta\nu}\Phi_{\nu\gamma\delta})\,.
\end{equation}

It is simple to check that indeed the contribution of the Lagrangian term~\eqref{eq:L4spin3halves} to the four-point amplitude yields exactly the contact term $C^{(3/2)}$, while the one from~\eqref{eq:L4spin3halvessimp} gives an equivalent rewriting via the application of the Schouten identity. Combining this term with the contributions from the original cubic Lagrangian, we obtain the expression for the spin-$3/2$ Lagrangian up to quartic order:
\begin{equation}
\begin{aligned}
 \mathcal L^{(3/2)}=\sqrt{-g}\Bigg\{&
 \frac12(\nabla_\mu\Phi^{\alpha\beta\gamma})
          (\nabla^\mu\Phi_{\alpha\beta\gamma})
 -\frac{m^2}{2}\Phi^{\alpha\beta\gamma}\Phi_{\alpha\beta\gamma}
 \\
 &-\frac12\Phi^{\alpha\beta\gamma}
       C_{-\alpha}{}^\mu{}_{\beta}{}^\nu\Phi_{\mu\nu\gamma}
-\frac{1}{4m^2}
   (\nabla_{\alpha\dot\eta}\Phi^{\alpha\beta\gamma})
   C_{-\beta}{}^\mu{}_{\gamma}{}^\nu
   (\nabla^{\dot\eta\rho}\Phi_{\rho\mu\nu}) \\
 &+\frac{1}{8m^4}(\nabla_{\mu\dot\eta}\Phi^{\mu\alpha\beta})
 C_{-\alpha\beta}{}^{\rho\sigma}
 C_{-\rho\sigma}{}^{\gamma\delta}
 (\nabla^{\dot\eta\nu}\Phi_{\nu\gamma\delta})
 \Bigg\}
 +\mathcal O(C_-^3)\,.
\end{aligned}
\end{equation}

It is interesting to compare our result to the rational Lagrangian found in~\rcite{Delplanque:2024enh} for a massive spin-$3/2$ particle coupled to gravity in an Einstein background in the chiral-field formalism: 
\begin{equation}
\begin{aligned}
 \mathcal L_{\rm rational}^{(3/2)}
 =\sqrt{-g}\Bigg\{&
   \frac12
   \langle\Phi|\Bigl\{
     \lvert\overset{\leftarrow}{\nabla}\rvert
                  \overset{\rightarrow}{\nabla}\rvert
     \odot \frac{1}{1+\frac{1}{2m^2} \lvert C_- \rvert}
   \Bigr\}|\Phi\rangle
    -\frac{m^2}{2}\langle\Phi|\Phi\rangle
 \Bigg\}\,.
\end{aligned}
\label{eq:KerrLagrangian32}
\end{equation}
This Lagrangian was obtained in~\rcite{Delplanque:2024enh} by performing chiral field redefinitions on a parity-preserving theory, and therefore its infinite tower of $C_-$ couplings enforces parity at all orders.

In what follows we show that our method matches its expansion up to quadratic terms in $C_-$. To compare \eqn{eq:KerrLagrangian32} with our Lagrangian we must first bring the kinetic term in \eqn{eq:KerrLagrangian32} to its canonical form $\tfrac{\sqrt{-g}}{2}\langle\nabla_\mu\Phi|\nabla^\mu\Phi\rangle
 $. The first step is using integration by parts:
\begin{equation}\nonumber
\frac12\langle\Phi|\Bigl\{
  \lvert\overset{\leftarrow}{\nabla}\rvert
        \overset{\rightarrow}{\nabla}\rvert\odot\ms{1}
 \Bigr\}|\Phi\rangle
 =\frac12(\nabla_{\alpha\dot\eta}\Phi^{\alpha\beta\gamma})
              (\nabla^{\dot\eta\delta}\Phi_{\delta\beta\gamma})
 =-\frac12\Phi^{\alpha\beta\gamma}
       \nabla_{\alpha\dot\eta}\nabla^{\dot\eta\delta}
       \Phi_{\delta\beta\gamma} + \text{total derivative}\,.
\end{equation}
Using the Fierz identity we have
\begin{equation}
 \nabla_{\alpha\dot\eta}\nabla^{\dot\eta\delta}
 =\delta_\alpha^\delta\Box
  +\frac12[\nabla_{\alpha\dot\eta},\nabla^{\dot\eta\delta}]\,,
 \qquad
 \Box:=\nabla_\mu\nabla^\mu
 =\frac12\nabla_{\rho\dot\rho}\nabla^{\dot\rho\rho}\,,
\end{equation}
with the covariant derivative commutator producing the necessary linear in the curvature term. Acting on $\Phi$, it gives
\begin{equation}
 [\nabla_{\alpha\dot\eta},\nabla^{\dot\eta\delta}]
 \Phi_{\delta\beta\gamma}
 ={}(R_-)_{\alpha}{}^\delta{}_{\delta}{}^\rho
                         \Phi_{\rho\beta\gamma}
 +(R_-)_{\alpha}{}^\delta{}_{\beta}{}^\rho
                         \Phi_{\delta\rho\gamma}
 +(R_-)_{\alpha}{}^\delta{}_{\gamma}{}^\rho
                         \Phi_{\beta\rho\delta}\,,
\end{equation}
with $R_-$ defined in \eqn{eq:ASD-Riemann-Weyl}. It can be decomposed as 
\begin{equation}
 (R_-)_{\alpha}{}^\delta{}_{\beta}{}^\rho
 =(C_-)_{\alpha}{}^\delta{}_{\beta}{}^\rho
 -\frac R3\left(
 \delta_\alpha^\rho\delta_\beta^\delta
 -\frac12\delta_\alpha^\delta\delta_\beta^\rho
 \right)\,.
\end{equation}
Collecting the terms proportional to $C_-$ and $R$, the contribution from the covariant derivatives commutator is 
\begin{equation}
    \frac12\Phi^{\alpha\beta\gamma}
 [\nabla_{\alpha\dot\eta},\nabla^{\dot\eta\delta}]
 \Phi_{\delta\beta\gamma}=\langle\Phi|C_-|\Phi\rangle
  -\frac5{12}R\langle\Phi|\Phi\rangle\,.
\end{equation}
Collecting all the contributions up to quadratic order in $C_-$, the Lagrangian~\eqref{eq:KerrLagrangian32} is equivalent to
\begin{equation}
\begin{aligned}
\mathcal L_{\rm rational}^{(3/2)}=\sqrt{-g}\Bigg\{&
 \frac12\langle\nabla_\mu\Phi|\nabla^\mu\Phi\rangle
 -\frac{m^2}{2}\langle\Phi|\Phi\rangle
 +\frac{5R}{24}\langle\Phi|\Phi\rangle
 -\frac12\langle\Phi||C_-||\Phi\rangle
 \\
 &-\frac{1}{4m^2}\langle\Phi|\Bigl\{
   \lvert\overset{\leftarrow}{\nabla}\rvert
         \overset{\rightarrow}{\nabla}\rvert\odot|C_-|
 \Bigr\}|\Phi\rangle+\frac{1}{8m^4}\langle\Phi|\Bigl\{
   \lvert\overset{\leftarrow}{\nabla}\rvert
         \overset{\rightarrow}{\nabla}\rvert\odot|C_-|^2
 \Bigr\}|\Phi\rangle
 \Bigg\}\,,
\end{aligned}
\end{equation}
which precisely matches our Lagrangian~\eqref{eq:Kerr-Lagrangian} evaluated at spin-$3/2$ supplemented by the parity-restoring contact term~\eqref{eq:L4spin3halvessimp}, except for the term proportional to $R\langle\Phi|\Phi\rangle$. However, this term contributes to neither the three-point nor the four-point amplitude involving two massive chiral fields and external gravitons. The two Lagrangians are therefore equivalent on shell. 

At three points this is immediate from the fact that the on-shell linearized scalar curvature yields the vanishing trace of the graviton's polarization. At four points the cancellation is less trivial, and can be seen using the equations of motion. Since the matter legs contract exclusively among themselves, we can ignore them for the argument as their contribution will factor out from all diagrams. At this order the only non-vanishing contributions to the amplitude are a contact interaction from contracting the two on-shell external gravitons with a second-order scalar curvature $R^{(2)}$ and an exchange diagram from joining the external gravitons in a three-graviton Einstein--Hilbert vertex and attaching the off-shell leg to the linearized scalar curvature $R^{(1)}$ with a free graviton propagator. 

These two contributions cancel out identically as a consequence of the vacuum Einstein equations satisfied by the fields at this order, as all interactions with matter are quadratic in $\Phi$ and thus the metric's backreaction to the coupling to matter, which is controlled by the stress tensor, only contributes starting a quartic order in $\Phi$. To see this schematically, note that the vacuum Einstein equations at second order are
\begin{equation}
\label{eq:Einstein2ord}
   G^{(2)}_{\mu\nu}[H_3,H_4]+ G^{(1)}_{\mu \nu}[H_{34}]=0\,,
\end{equation}
where the first term is the quadratic Einstein tensor contracted with the two external, on-shell graviton fluctuations $H_3$, $H_4$, and the second is the linearized Einstein tensor contracted with the second order, off-shell metric fluctuation. The first term corresponds to the contact interaction and the second to the graviton exchange diagram, which is seen by inverting $G^{(1)}$ and solving for $H_{34}=-\frac{1}{G^{(1)}}G^{(2)}_{\mu\nu}[H_3,H_4]$. $[G^{(1)}]^{(-1)}$ is just the free propagator, while $G^{(2)}$ corresponds to a variation of the cubic term in $S_{{EH}}$ and thus $H_{34}$ is a 3-graviton vertex with two on-shell legs and an off-shell leg attached to a propagator. Plugging this solution for $H_{34}$ into~\eqn{eq:Einstein2ord} and taking its trace shows that the contact and exchange contributions from the $R\langle\Phi|\Phi\rangle$ cancel identically.

\subsubsection{Spin-2 example}
As a final example, let us show the parity-restoring contact term at spin 2 obtained by applying the above procedure:
\begin{align}
 \Delta\mathcal L^{(2)}_{--}(x) =
 \frac{\sqrt{-g}}{16m^8}\bigg\{&
 -12m^4
 (\nabla_{\alpha\dot\eta}\Phi^{\alpha\mu\nu\rho})
 C_{-\mu\nu\sigma\lambda}
 (C_-)^\lambda{}_{\rho\tau\chi}
 (\nabla_\beta{}^{\dot\eta}\Phi^{\beta\sigma\tau\chi})
 \\
 &+4m^4
 (\nabla_\beta{}^{\dot\eta}\Phi^\beta{}_{\gamma}{}^{\sigma\tau})
 (C_-)^{\lambda\kappa}{}_{\sigma\tau}
 C_{-\mu\nu\lambda\kappa}
 (\nabla_{\alpha\dot\eta}\Phi^{\alpha\gamma\mu\nu}) \nn
 \\
 &+6m^2
 (\nabla_\beta{}^{\dot\eta}\nabla_\delta{}^{\dot\zeta}
                         \Phi^{\beta\delta\sigma\tau})
 (C_-)^{\lambda\kappa}{}_{\sigma\tau}
 C_{-\mu\nu\lambda\kappa}
 (\nabla_{\alpha\dot\eta}\nabla_{\gamma\dot\zeta}
                         \Phi^{\alpha\gamma\mu\nu}) \nn
 \\
 &+4m^2
 (\nabla_\beta{}^{\dot\eta}\nabla_\delta{}^{\dot\zeta}
                         \Phi^{\beta\delta\sigma\tau})
 (C_-)^{\lambda\kappa}{}_{\sigma\tau}
 (\nabla_{\gamma\dot\zeta}C_{-\mu\nu\lambda\kappa})
 (\nabla_{\alpha\dot\eta}\Phi^{\alpha\gamma\mu\nu}) \nn
 \\
 &-4m^2
 (\nabla_\beta{}^{\dot\eta}\Phi^{\beta\delta\sigma\tau})
 (C_-)^{\lambda\kappa}{}_{\sigma\tau}C_{-\mu\nu\lambda\kappa}
 (\nabla_{\alpha\dot\eta}\nabla_{\gamma\dot\zeta}
  \nabla_\delta{}^{\dot\zeta}\Phi^{\alpha\gamma\mu\nu}) \nn
 \\
 &-4m^2
 (\nabla_\beta{}^{\dot\eta}\Phi^{\beta\delta\sigma\tau})
 (C_-)^{\lambda\kappa}{}_{\sigma\tau}
 (\nabla_\delta{}^{\dot\zeta}C_{-\mu\nu\lambda\kappa})
 (\nabla_{\alpha\dot\eta}\nabla_{\gamma\dot\zeta}
                         \Phi^{\alpha\gamma\mu\nu}) \nn
 \\
 &-(\nabla_\beta{}^{\dot\eta}\nabla_\delta{}^{\dot\zeta}
                         \Phi^{\beta\delta\sigma\tau})
 (C_-)^{\lambda\kappa}{}_{\sigma\tau}
 \nabla_{\xi\dot\xi}\nabla^{\xi\dot\xi}
 \Big[C_{-\mu\nu\lambda\kappa}
 (\nabla_{\alpha\dot\eta}\nabla_{\gamma\dot\zeta}
                         \Phi^{\alpha\gamma\mu\nu})\Big]
 \bigg\}\,. \nn
\label{eq:gravity-spin-two-explicit-local}
\end{align}
The spin-2 Lagrangian up to quadratic order in $C_-$ is
\begin{equation}
\begin{aligned}
 \mathcal L^{(2)}=\sqrt{-g}\bigg\{&
 \frac12(\nabla_\mu\Phi^{\alpha\beta\gamma\delta})
          (\nabla^\mu\Phi_{\alpha\beta\gamma\delta})
 -\frac{m^2}{2}\Phi^{\alpha\beta\gamma\delta}
                   \Phi_{\alpha\beta\gamma\delta}
 -\frac34\Phi^{\alpha\beta\gamma\delta}
       C_{-\alpha}{}^\mu{}_{\beta}{}^\nu
       \Phi_{\mu\nu\gamma\delta}
 \\
 &-\frac{1}{2m^2}
   (\nabla_{\alpha\dot\eta}\Phi^{\alpha\beta\gamma\delta})
   C_{-\beta}{}^\mu{}_{\gamma}{}^\nu
   (\nabla^{\dot\eta\rho}\Phi_{\rho\mu\nu\delta})
 \\
 &-\frac{1}{4m^4}
   (\nabla_{\alpha\dot\eta}\nabla_{\beta\dot\zeta}
       \Phi^{\alpha\beta\gamma\delta})
   C_{-\gamma}{}^\mu{}_{\delta}{}^\nu
   (\nabla^{\dot\eta\rho}\nabla^{\dot\zeta\sigma}
       \Phi_{\rho\sigma\mu\nu})
 \bigg\}
 +\Delta\mathcal L^{(2)}_{--}
 +\mathcal O(C_-^3)\,.
\end{aligned}
\label{eq:gravity-full-lagrangian-spin-two}
\end{equation}

\section{Classical limit}
\label{sec:Classical}

We now turn to the classical limit of the gravitational Compton
amplitude. In this limit, the radiation is soft compared to the mass
of the spinning particle, which consequently experiences a small
recoil. We take $\hbar\to0$ while keeping the mass, initial velocity
and physical spin of the massive particle fixed, together with the
propagation directions and mean frequency of the incident and
scattered waves in its initial rest frame.

\subsection{Suitable classical limit variables}

Following~\rcite{Cangemi:2023ysz}, we introduce the following
combinations of the external momenta, with all momenta taken to be incoming and $\hbar$ scaling chosen in a way compatible with the above scenario:
\begin{equation}
\label{eq:classical-momenta}
 p^\mu:=p_1^\mu=mv^\mu\sim 1\,,\qquad
 q^\mu:=(p_3+p_4)^\mu\sim\hbar\,,\qquad
 q_\perp^\mu:=(p_4-p_3)^\mu\sim\hbar\,.
\end{equation}
Here $q^\mu$ is the momentum transferred to the massive particle,
such that $-p_2^\mu=p^\mu+q^\mu$. The mass-shell conditions imply
\begin{equation}
\label{eq:classical-invariants}
 p^2=m^2\sim 1\,,\qquad
 q_\perp^2=2p\cdot q=-q^2\sim\hbar^2\,,\qquad
 p\cdot q_\perp\sim\hbar\,,\qquad
 q\cdot q_\perp=0\,.
\end{equation}
In particular, the energy transferred to the massive particle is
suppressed by one additional power of $\hbar$ compared to the energy
of the radiation.

These variables are related to $\omega$, the energy of the radiation in the rest frame of the massive body, and the dimensionless optical parameter $\xi$ by
\begin{equation}
\label{eq:classical-omega-xi}
 \omega:=\frac{p\cdot q_\perp}{2m}
        =\frac{v\cdot q_\perp}{2}\sim\hbar\,,
 \qquad
 \xi^{-1}:=\frac{m^2q^2}{(p\cdot q_\perp)^2}
          =\frac{q^2}{4\omega^2}\sim 1\,.
\end{equation}
The frequency held fixed in the classical limit is $\omega/\hbar$,
while the optical parameter encodes the deflection angle by
\begin{equation}
    \cos \theta =1+\frac{2}{\xi} +\mathcal{O}(\hbar^2)\,.
\end{equation}

In order to describe the polarization dependence of the amplitude
in the $(--)$ helicity sector, we introduce the complex null vector
\begin{equation}
\label{eq:classical-Xbar}
 \bar X^\mu:=
 \langle3|(v\cdot\sigma)\bar\sigma^\mu|4\rangle
 \sim\hbar\,,\qquad
 v\cdot\bar X=\braket{34}\sim\hbar\,.
\end{equation}
This is the angle-spinor counterpart of the vector introduced
in~\rcite{Ben-Shahar:2025tiz} for the $(++)$ helicity sector. The combination $(v\cdot\bar X)^4$ carries the little-group weights of the two negative-helicity gravitons, and we find it useful to define the little-group invariant combination $\bar u$ as
\begin{equation}
    \label{eq:ubardef}
    \bar u:=(v\cdot q_\perp)\frac{a\cdot\bar X}{v\cdot\bar X}\,,
\end{equation}
where $a^\mu$ is the Kerr ring-radius vector, which is defined properly below in \eqn{eq:classical-spin-vector}. In general, $a^\mu$ is defined by being transverse to $v$ and $a^\mu =S^\mu/m$, where $S^\mu$ is the spin vector. To fully account for the dependence of the amplitude on $a^\mu$, we introduce the spin projections $x$, $y$ and the spheroidicity $z$ defined as
\begin{equation}
 x:=a\cdot q_\perp\,,\qquad y:=a\cdot q\,,\qquad z:=|a|\,v\cdot q_\perp=2\omega\sqrt{-a^2}\,.
 \label{eq:spinvariables}
\end{equation}

\subsection{Coherent-spin states and classical limit}

To take the classical limit of the amplitudes obtained in the previous
sections, we adopt the coherent-spin state formalism developed
in~\rcite{Aoude:2021oqj}. The basic idea is to describe the massive
external particles by coherent superpositions of states of definite
spin. The advantage of this construction is that, in the classical
limit, the expectation value of the spin operator remains finite
while its fluctuations vanish.

A normalized coherent-spin state is defined by
\begin{equation}
  \ket{\mathrm{coherent}(z)}
  =e^{-|z|^2/2}\sum_{s=0,1/2,\dots}
    \frac{z_{I_1}\cdots z_{I_{2s}}}{\sqrt{(2s)!}}\,
    \ket{s,\{I_1\ldots I_{2s}\}}\,,
  \label{eq:coherent def}
\end{equation}
where $\ket{s,\{I_1\ldots I_{2s}\}}$ denotes a state of definite
spin $s$, the $I_i$ are $\mathrm{SU}(2)$ little-group indices, and the wavefunction $z_I$ is a commuting two-component spinor that determines the direction along which the expectation value of the spin operator is maximal. Note that this wavefunction should not be confused with the spheroidicity parameter defined in \eqn{eq:spinvariables}.

The classical spin vector $S^\mu$ is obtained by taking the expectation value of the Pauli--Lubanski operator in the coherent-spin state~\cite{Aoude:2021oqj}. Measuring angular momentum in units
of $\hbar$, we define
\begin{equation}
 \widehat S^\mu
 :=\frac{1}{2m}\epsilon^{\mu\nu\rho\sigma}
 p_\nu\widehat M_{\rho\sigma}\,,
 \qquad
 S^\mu:=\bra{\mathrm{coherent}(z)}
 \widehat S^\mu\ket{\mathrm{coherent}(z)}\,,
\end{equation}
where $\widehat M_{\rho\sigma}$ are the Lorentz generators.
 
The classical spin vector is related to the Kerr ring-radius vector by $S^\mu=ma^\mu$. In the coherent-spin state formalism~\cite{Aoude:2021oqj}, the latter admits the covariant representation
\begin{equation}
 \label{eq:classical-spin-vector}
 a^\mu
 =-\frac{1}{4m^2}\left(
 \langle\bar{\ms{1}}|\sigma^\mu|\ms{1}]
 +\langle\ms{1}|\sigma^\mu|\bar{\ms{1}}]
 \right)\,,
\end{equation}
where we have defined
\begin{equation}
\begin{aligned}
 |\ms{1}\rangle &= |1^I\rangle z_I\,,
 &\qquad |\ms{1}] &= |1^I]z_I\,,
 \\
 |\bar{\ms{1}}\rangle &= |1^I\rangle\bar z_I\,,
 &\qquad |\bar{\ms{1}}] &= |1^I]\bar z_I\,.
\end{aligned}
\end{equation}
The ring-radius vector is orthogonal to the momentum of the
incoming massive particle and has magnitude\footnote{Again, note that the norm $|z|^2$ of the $z_I$ wavefunction should not be confused with the spheroidicity parameter from eq.~\eqref{eq:spinvariables}.}
\begin{equation}
 p\cdot a=0\,,
 \qquad
 |a|:=\sqrt{-a^2}=\frac{|z|^2}{2m}\,.
\end{equation}
The classical spin vector $S^\mu$ is a macroscopic quantity and therefore scales as $\hbar^{-1}$ in the classical limit. Requiring the physical angular momentum $\hbar m a^\mu$ to remain
finite and non-vanishing in the classical limit therefore fixes
the scaling 
\begin{equation}
 \label{eq:coherent-spin-scaling}
 z_I,\bar z^I\sim\hbar^{-1/2}\,,
 \qquad
 |z|^2\sim\hbar^{-1}\,,
 \qquad
 a^\mu\sim\hbar^{-1}\,.
\end{equation}

In this formalism, we can consider the Compton amplitude involving two coherent-spin states by summing over infinitely many finite-spin amplitudes as 
\begin{equation}
\begin{split}
    \mathcal{M}^{{\rm coherent}}(\ms{1},\bar{\ms{2}},3^\pm\!,4^\pm)&=e^{-(|z_1|^2+|z_2|^2)/2}\sum_{s_1,s_2} \frac{1}{\sqrt{(2s_1)!\,(2s_2)!}}\mathcal{M}(\ms{1}^{s_1},\bar{\ms{2}}^{s_2},3^\pm\!,4^\pm)\\& \qquad=e^{-|z|^2}\sum_s \frac{1}{(2s)!}\mathcal{M}(\ms{1}^s\!,\bar{\ms{2}}^s\!,3^\pm\!,4^\pm)\,,
\end{split}
\end{equation}
where in the last equality we used that in our Lagrangian we do not admit interactions between massive particles of different spin and therefore the sum over spins receives only diagonal contributions. We fixed $z_2 = \bar z_1$, which corresponds to the classical spin being preserved in the interaction.

The classical limit corresponds to the $\hbar \to 0$ limit of the above expression, namely
\begin{equation}
    \mathcal{M}^{{\rm classical}}(\ms{1},\bar{\ms{2}},3^\pm\!,4^\pm)=\lim_{\hbar \to 0} \, e^{-|z|^2}\sum_s \frac{1}{(2s)! }\mathcal{M}(\ms{1}^s\!,\bar{\ms{2}}^s\!,3^\pm\!,4^\pm)\,.
\end{equation}

\subsection{Classical limit of minus-minus helicity gravity amplitude}

In what follows we implement the above prescription to study the classical limit of the gravitational Compton amplitude in the $(--)$ helicity sector. The parity-conserving amplitude~\eqref{eq:A4ptMinusMinus} has a very simple classical limit already present in the literature~\cite{Aoude:2020onz}. Since the quartic contact terms added to the Lagrangian reproduce the parity-conserving amplitude by construction, the classical limit for our final amplitude is already known. Still, we perform the computation in this context for completeness.

More interestingly, we find it relevant to study the $\hbar \to 0$ limit of the contributions to the amplitude coming from the parity-restoring quartic contact terms. As we show below, their coherent-spin resummation contains a superclassical term that diverges in the classical $\hbar \to 0$ limit. Since the combination of the parity restoring contact terms and the amplitude computed from the original cubic Lagrangian yields the parity-conserving amplitude, this means that the superclassical term in the contact term contribution must cancel a superclassical term in the amplitude from the cubic Lagrangian. Thus, the contact terms not only restore parity but ensure that the amplitude has a well-defined classical limit.

\subsubsection{Parity-conserving amplitude}

We recall the expression for the parity-conserving amplitude:
\begin{equation}
  \mathcal{M}_{\mathcal P}^{(s)}:=\mathcal M_{\mathcal P}(\ms{1}^s,\ms 2^s,3^-\!,4^-)=  \mathcal{M}_{\mathcal P}^{(0)}
    \left(\frac{[\bf2\bf1]}{m}\right)^{2s}\,,
\end{equation}
where the spin-0 amplitude is
\begin{equation}
   \mathcal{M}_{\mathcal P}^{(0)}
  =\kappa^2\,\frac{m^4\braket{34}^4}{s_{12}t_{13}t_{14}}\,.
\end{equation}

The extremely simple spin dependence of the above expression allows us to immediately perform the sum over $s$ to obtain the amplitude for coherent-spin states:
\begin{equation}
  \frac{\mathcal{M}_{\mathcal P}^{{\rm coherent}}}
       {\mathcal{M}_{\mathcal P}^{(0)}}
  =e^{-|z|^2}
    \sum_{s=0,\frac12,1,\ldots}
    \frac{([{\bf 2}{\bf 1}]/m)^{2s}}{(2s)!}
   =\exp\!\left[\frac{[\bf2\bf1]}{m}-|z|^2\right]\,.
\label{eq:coherent}
\end{equation}

To express the amplitude in terms of the spin variables
introduced above, we follow~\rcite{Cangemi:2023ysz} and define the
Weyl spinors of particle~2 through a Lorentz boost $\Lambda$
acting on those of particle~1, such that
$\Lambda p_1=p_1+q=-p_2$:
\begin{equation}
 |\ms{2}\rangle
  =|2^I\rangle\bar z_I
 :=\frac{1}{c}\Big(
 |\bar{\ms{1}}\rangle
 +\frac{1}{2m}q|\bar{\ms{1}}]\Big)\,, \qquad \quad
 |\ms{2}]
  =|2^I]\bar z_I
 :=-\frac{1}{c}\Big(
 |\bar{\ms{1}}]
 +\frac{1}{2m}q|\bar{\ms{1}}\rangle\Big)\,,
\label{eq:classical-boost-kets}
\end{equation}
with the corresponding dual spinors given by
\begin{equation}
 \langle\ms{2}|
 =\bar z_I\langle2^I|
 =\frac{1}{c}\Big(
 \langle\bar{\ms{1}}|
 -\frac{1}{2m}[\bar{\ms{1}}|q\Big)\,, \qquad \quad
 [\ms{2}|
 =\bar z_I[2^I|
 =-\frac{1}{c}\Big(
 [\bar{\ms{1}}|
 -\frac{1}{2m}\langle\bar{\ms{1}}|q\Big)\,,
\label{eq:classical-boost-bras}
\end{equation}
and the boost-dependent coefficient $c$ is given by
\begin{equation}
 c:=\sqrt{1-\frac{q^2}{4m^2}}
 =\cosh\frac{\zeta}{2}\,,
 \label{eq:classical-boost-rapidity}
\end{equation}
where $\zeta$ is the boost's rapidity.
Therefore, we can express the square bracket as
\begin{equation}
     c\,\frac{[{\bf 2}{\bf 1}]}{m}
  =|z|^2+\frac{\langle\bar{{\bf 1}}|q|{\bf 1}]}{2m^2}\,,
\end{equation}
where we used $[\bar{{\bf 1}}{\bf 1}]=-m|z|^2$. We can write this in terms of the spin variables by noting that the expression for $a^\mu$ in \eqn{eq:classical-spin-vector} implies 
\begin{equation}
\label{eq:1sigma1bar}
\left.
\begin{aligned}
 \langle\bar{\ms{1}}|\sigma^\mu|\ms{1}]
 +\langle\ms{1}|\sigma^\mu|\bar{\ms{1}}]
 &=-4m^2a^\mu\,,
 \\[4pt]
 \langle\bar{\ms{1}}|\sigma^\mu|\ms{1}]
 -\langle\ms{1}|\sigma^\mu|\bar{\ms{1}}]
 &=|z|^2\epsilon_{ab}\langle1^a|\sigma^\mu|1^b]=2|z|^2p^\mu 
\end{aligned}
\right\}
~\Rightarrow~
\langle\bar{\ms{1}}|\sigma^\mu|\ms{1}]
=|z|^2p^\mu-2m^2a^\mu
\end{equation}
and thus $\langle\bar{\ms{1}}|q|\ms{1}]=|z|^2p\cdot q-2m^2y$. Using \(1+p\cdot q/(2m^2)=c^2\) gives
\begin{equation}
\label{eq:Mparity_coherent}
\mathcal M_{\mathcal P}^{{\rm coherent}}
       =\mathcal M_{\mathcal P}^{(0)}
\exp\!\left[(c-1)|z|^2-\frac{y}{c}\right]\,.
\end{equation}

The classical limit can be readily taken by considering the $\hbar$ scaling of the variables in \eqn{eq:Mparity_coherent}. Fixing the physical spin and graviton wavevectors, we have $|z|^2=\mathcal O(\hbar^{-1})$, $q=\mathcal O(\hbar)$, and $y=  \mathcal{O}(1)$. Hence
\begin{equation}
  c=1-\frac{q^2}{8m^2}+O(\hbar^4)\,,\qquad
  (c-1)|z|^2=O(\hbar)\,,\qquad
  \exp\!\left[(c-1)|z|^2-\frac{y}{c}\right]\quad\Rightarrow\quad e^{-y}\,.
\end{equation}

To get the classical limit for the scalar prefactor, use $s_{12}=q^2$ and
$t_{13,14}=p\cdot q\mp p\cdot q_\perp$ to find
\begin{equation}
  s_{12}t_{13}t_{14}
  =-q^2(p\cdot q_\perp)^2+\frac{(q^2)^3}{4}
  =-q^2(p\cdot q_\perp)^2+O(\hbar^6)\,.
\end{equation}
The leading denominator and $\braket{34}^4$
are both $\mathcal O(\hbar^4)$. The classical parity-conserving amplitude is therefore
\begin{equation}
  \displaystyle
  \mathcal{M}_{\mathcal P}^{{\rm classical}}
  =\lim_{\hbar \to 0}\mathcal{M}_{\mathcal P}^{{\rm coherent}}=-\kappa^2\,\frac{m^4\braket{34}^4}{q^2(p\cdot q_\perp)^2}
       e^{-y}\,.
\label{eq:ParityAmp-Classical}
\end{equation}

\subsubsection{Parity-restoring contact terms}

We now apply the same approach to obtain the classical limit of the contribution to the full amplitude generated by the parity-restoring contact terms. At arbitrary spin $s$, the gravitational parity-restoring contact term found in \sec{sec:contact-terms} is
\begin{equation}
\begin{aligned}\!\!
 C^{(s)}=\frac{\varsigma_4}{m^2}\Bigg\{&
 T_2\Big[2P_6^{(2s)}(\varsigma_4,\varsigma_1,\bar\varsigma_1,\varsigma_3,\varsigma_3,\varsigma_3)+P_6^{(2s)}(\varsigma_4,\varsigma_3,\varsigma_3,\varsigma_5,\varsigma_1,\varsigma_1)\\
 & +2P_6^{(2s)}(\varsigma_4,\varsigma_3,\varsigma_3,\varsigma_5,\varsigma_1,\bar\varsigma_1)+P_6^{(2s)}(\varsigma_4,\varsigma_3,\varsigma_3,\varsigma_5,\bar\varsigma_1,\bar\varsigma_1)\Big] \\
 &+\frac{T_{3/2}-\varsigma_3T_1}{2}
 \Big[P_5^{(2s)}(\varsigma_4,\varsigma_1,\bar\varsigma_1,\varsigma_3,\varsigma_3) +P_5^{(2s)}(\varsigma_4,\varsigma_1,\bar\varsigma_1,\varsigma_5,\varsigma_5)\\ &
       +P_5^{(2s)}(\varsigma_4,\varsigma_3,\varsigma_5,\varsigma_1,\varsigma_1)+2P_5^{(2s)}(\varsigma_4,\varsigma_3,\varsigma_5,\varsigma_1,\bar\varsigma_1)
       +P_5^{(2s)}(\varsigma_4,\varsigma_3,\varsigma_5,\bar\varsigma_1,\bar\varsigma_1)\Big]\!\!\\
       &+\left(T_1-\frac{\varsigma_3}{2}T_{1/2}+\frac{\varsigma_3^2}{2}T_0\right)
     P_4^{(2s)}(\varsigma_4,\varsigma_5,\varsigma_5,\tfrac{s_{14}}{m^2}\varsigma_4)\Bigg\}+\{1\leftrightarrow2\}\,,
\end{aligned}
\label{eq:contact-fixed-spin}
\end{equation}
where the exchange $1\leftrightarrow2$ sends $\varsigma_1,\bar\varsigma_1,\varsigma_5,s_{14},T_j$
to $\varsigma_2,\bar\varsigma_2,\tilde\varsigma_5,s_{13},(-1)^{2j}T_j$, and the polynomial degrees are $2s-5,2s-4,2s-3$.

The only explicit dependence on $s$ in the contact terms is through
the polynomials $P_k^{(2s)}$, and therefore all we need to do is to perform the coherent-spin state sum for each of them and combine them according to~\eqn{eq:contact-fixed-spin}.

For distinct arguments,
summing the defining expression for the $P_{k}^{(2s)}$ from \eqn{eq:homogeneous-symmetric-polynomials} over spins gives
\begin{equation}
 \label{eq:coherentsum_P}
 e^{-|z|^2}\sum_{2s=0}^{\infty}
 \frac{P_k^{(2s)}(\varsigma_1,\ldots,\varsigma_k)}{(2s)!}
 =\sum_{2s=0}^{\infty} \frac{e^{-|z|^2}}{(2s)!}\sum_{i}\frac{\varsigma_i^{2s}}
{\prod\nolimits_{j\neq i}
(\varsigma_i-\varsigma_j)}=\sum_i
 \frac{e^{\varsigma_i-|z|^2}}
      {\prod_{j\ne i}(\varsigma_i-\varsigma_j)}\,.
\end{equation}
The apparent poles in the above expression for coinciding arguments are spurious and cancel among the different terms, and the sum in \eqn{eq:coherentsum_P} is convergent for any finite value of its arguments. 

When arguments coincide, combine their fractions before taking the limit.
For example, the two terms for $P_2^{(2s)}(u,v)$ form a difference
quotient, both at fixed spin and after the coherent-spin summation:
\begin{equation}
\begin{aligned}
   P_2^{(2s)}(u,v) & = \frac{u^{2s}-v^{2s}}{u-v}\xrightarrow{v\to u}2s\,u^{2s-1}\,,\\
  \sum_{2s} \frac{e^{-|z|^2}}{(2s)!}P_2^{(2s)}(u,v) & = \frac{e^{u-|z|^2}-e^{v-|z|^2}}{u-v}\xrightarrow{v\to u}e^{u-|z|^2}\,.
\end{aligned}
\end{equation}
This can be generalized to any polynomial degree and number of repeated arguments by
\begin{equation}
  P_{k+1}^{(2s)}(\varsigma_1,\ldots,\varsigma_k,\varsigma_i)=\frac{\partial}{\partial\varsigma_i}
 P_k^{(2s)}(\varsigma_1,\ldots,\varsigma_k)\,,
\end{equation}
with all arguments treated as independent. Since differentiation
commutes with the coherent spin sum, this identity allows us to
obtain all the required expressions from~\eqref{eq:coherentsum_P}.

Denoting by an arrow the coherent-spin state sum, application of the above procedure to the homogeneous symmetric polynomials appearing in \eqn{eq:contact-fixed-spin} yields:
\paragraph{The $P_6$ group:}
\begingroup
\small
\begin{subequations}
\begin{align}
 P_6^{(2s)}\!\left(
 \varsigma_4,\varsigma_1,\bar\varsigma_1,
 \varsigma_3,\varsigma_3,\varsigma_3\right)
 \longmapsto &
 \frac{e^{\varsigma_4-|z|^2}}
 {(\varsigma_4{-}\varsigma_1)(\varsigma_4{-}\bar\varsigma_1)
  (\varsigma_4{-}\varsigma_3)^3}+
 \frac{e^{\varsigma_1-|z|^2}}
 {(\varsigma_1{-}\bar\varsigma_1)(\varsigma_1{-}\varsigma_4)
  (\varsigma_1{-}\varsigma_3)^3} \\
 +
 \frac{e^{\bar\varsigma_1-|z|^2}}
 {(\bar\varsigma_1{-}\varsigma_4)(\bar\varsigma_1{-}\varsigma_1)
  (\bar\varsigma_1{-}\varsigma_3)^3} &
 + \frac{e^{\varsigma_3-|z|^2}}
 {2(\varsigma_3{-}\varsigma_4)(\varsigma_3{-}\varsigma_1)
   (\varsigma_3{-}\bar\varsigma_1)}
 \left[
 \begin{aligned}
 &\left(1-\frac{1}{\varsigma_3{-}\varsigma_4}
         -\frac{1}{\varsigma_3{-}\varsigma_1}
         -\frac{1}{\varsigma_3{-}\bar\varsigma_1}\right)^2\\
 &{}+\frac{1}{(\varsigma_3{-}\varsigma_4)^2}
     +\frac{1}{(\varsigma_3{-}\varsigma_1)^2}
     +\frac{1}{(\varsigma_3{-}\bar\varsigma_1)^2}
 \end{aligned}
 \right]\,, \nn \\[10pt]
 P_6^{(2s)}\!\left(
 \varsigma_4,\varsigma_3,\varsigma_3,
 \varsigma_5,\varsigma_1,\varsigma_1\right)
 \longmapsto &
 \sum_{\mathrm{cyc}(\varsigma_4,\varsigma_5)}
 \frac{e^{\varsigma_4-|z|^2}}
 {(\varsigma_4{-}\varsigma_5)(\varsigma_4{-}\varsigma_3)^2
  (\varsigma_4{-}\varsigma_1)^2} \\
+ &
 \sum_{\mathrm{cyc}(\varsigma_3,\varsigma_1)}
 \frac{e^{\varsigma_3-|z|^2}}
 {(\varsigma_3{-}\varsigma_4)(\varsigma_3{-}\varsigma_5)
  (\varsigma_3{-}\varsigma_1)^2}
 \left(1-\frac{1}{\varsigma_3{-}\varsigma_4}
         -\frac{1}{\varsigma_3{-}\varsigma_5}
         -\frac{2}{\varsigma_3{-}\varsigma_1}\right)\,, \nn \\[10pt]
 P_6^{(2s)}\!\left(
 \varsigma_4,\varsigma_3,\varsigma_3,
 \varsigma_5,\varsigma_1,\bar\varsigma_1\right)
 \longmapsto &
 \sum_{\mathrm{cyc}(\varsigma_4,\varsigma_5,\varsigma_1,\bar\varsigma_1)}
 \frac{e^{\varsigma_4-|z|^2}}
 {(\varsigma_4{-}\varsigma_5)(\varsigma_4{-}\varsigma_1)
  (\varsigma_4{-}\bar\varsigma_1)(\varsigma_4{-}\varsigma_3)^2} \\
+ &
 \frac{e^{\varsigma_3-|z|^2}}
 {(\varsigma_3{-}\varsigma_4)(\varsigma_3{-}\varsigma_5)
  (\varsigma_3{-}\varsigma_1)(\varsigma_3{-}\bar\varsigma_1)}
 \left(1-\sum_{v\in\{\varsigma_4,\varsigma_5,\varsigma_1,\bar\varsigma_1\}}
 \frac{1}{\varsigma_3-v}\right)\,. \nn
\end{align}
\end{subequations}
\endgroup
The coherent-spin sum for $P_6^{(2s)}\!\left(\varsigma_4,\varsigma_3,\varsigma_3,\varsigma_5,\bar\varsigma_1,\bar\varsigma_1\right)$ is the second displayed \(P_6\) result with $\varsigma_1\to\bar\varsigma_1$ throughout. 

\paragraph{The $P_5$ group:}
\begingroup
\begin{equation}
\begin{aligned}
P_5^{(2s)}\!\left(\varsigma_4,\varsigma_1,\bar\varsigma_1,\varsigma_3,\varsigma_3\right) \longmapsto &
 \sum_{\mathrm{cyc}(\varsigma_4,\varsigma_1,\bar\varsigma_1)}
 \frac{e^{\varsigma_4-|z|^2}}
 {(\varsigma_4{-}\varsigma_1)(\varsigma_4{-}\bar\varsigma_1)(\varsigma_4{-}\varsigma_3)^2}\\
 & +
 \frac{e^{\varsigma_3-|z|^2}}
 {(\varsigma_3{-}\varsigma_4)(\varsigma_3{-}\varsigma_1)(\varsigma_3{-}\bar\varsigma_1)}
 \left(1-\frac{1}{\varsigma_3{-}\varsigma_4}-\frac{1}{\varsigma_3{-}\varsigma_1}
          -\frac{1}{\varsigma_3{-}\bar\varsigma_1}\right)\,.
\end{aligned}
\end{equation}
\endgroup
The sum for $P_5^{(2s)}\!\left(\varsigma_4,\varsigma_1,\bar\varsigma_1,\varsigma_5,\varsigma_5\right)$
is the preceding expression with \(\varsigma_3\to\varsigma_5\).
\begin{equation} \begin{aligned}
P_5^{(2s)}\!\left(\varsigma_4,\varsigma_3,\varsigma_5,\varsigma_1,\varsigma_1\right) \longmapsto &
 \sum_{\mathrm{cyc}(\varsigma_4,\varsigma_3,\varsigma_5)}
 \frac{e^{\varsigma_4-|z|^2}}
 {(\varsigma_4{-}\varsigma_3)(\varsigma_4{-}\varsigma_5)(\varsigma_4{-}\varsigma_1)^2}\\
 & +
 \frac{e^{\varsigma_1-|z|^2}}
 {(\varsigma_1{-}\varsigma_4)(\varsigma_1{-}\varsigma_3)(\varsigma_1{-}\varsigma_5)}
 \left(1-\frac{1}{\varsigma_1{-}\varsigma_4}-\frac{1}{\varsigma_1{-}\varsigma_3}
          -\frac{1}{\varsigma_1{-}\varsigma_5}\right)\,.
\end{aligned} \end{equation}
The sum for \(P_5^{(2s)}\!\left(\varsigma_4,\varsigma_3,\varsigma_5,\bar\varsigma_1,\bar\varsigma_1\right)\)
is the preceding expression with \(\varsigma_1\to\bar\varsigma_1\).
The remaining $P_5$ has five simple arguments:
\begin{equation}
P_5^{(2s)}\!\left(\varsigma_4,\varsigma_3,\varsigma_5,\varsigma_1,\bar\varsigma_1\right)\longmapsto
 \sum_{\mathrm{cyc}(\varsigma_4,\varsigma_3,\varsigma_5,\varsigma_1,\bar\varsigma_1)}
 \frac{e^{\varsigma_4-|z|^2}}
 {(\varsigma_4{-}\varsigma_3)(\varsigma_4{-}\varsigma_5)
  (\varsigma_4{-}\varsigma_1)(\varsigma_4{-}\bar\varsigma_1)}\,.
\end{equation}

\paragraph{The $P_4$ group:}
\begin{equation}
\begin{aligned}
 P_4^{(2s)}\!\left(\varsigma_4,\varsigma_5,\varsigma_5,\tfrac{s_{14}}{m^2}\varsigma_4\right) \longmapsto &
 \frac{e^{\varsigma_4-|z|^2}}
 {(\varsigma_4-\varsigma_5)^2(\varsigma_4-\tfrac{s_{14}}{m^2}\varsigma_4)}
 +\frac{e^{(s_{14}/m^2)\varsigma_4-|z|^2}}
 {(\tfrac{s_{14}}{m^2}\varsigma_4-\varsigma_4)
  (\tfrac{s_{14}}{m^2}\varsigma_4-\varsigma_5)^2}\\
 & +
 \frac{e^{\varsigma_5-|z|^2}}
 {(\varsigma_5-\varsigma_4)(\varsigma_5-\tfrac{s_{14}}{m^2}\varsigma_4)}
 \left(1-\frac{1}{\varsigma_5-\varsigma_4}
         -\frac{1}{\varsigma_5-\tfrac{s_{14}}{m^2}\varsigma_4}\right)\,.
\end{aligned}    
\end{equation}

Now that the homogeneous symmetric polynomials have been taken care of, we must express the $T_k$ structures appearing in the $s$-independent coefficients of \eqn{eq:contact-fixed-spin}
in terms of the variables from \eqns{eq:classical-invariants}{eq:spinvariables}.
A key simplification is that all the $T_k$ can be written in terms of two basic spinor structures:
\begin{equation}
 \langle\ms{1}3\rangle\langle4\ms{2}\rangle\,, \qquad \quad
 \langle\ms{1}4\rangle\langle3\ms{2}\rangle\,.
\end{equation}
Dividing each by $m\braket{34}$, their sum gives $T_{1/2}/T_0$ and their product gives $T_1/T_0$. The spin-3/2 definition takes the product times the sum, and the spin-2 definition squares the product.
It therefore suffices to compute the sum and the difference of these two spinor structures in terms of the desired variables.

To proceed, we need to remove the dependence on the momentum spinors associated to $p_2$ by means of the boost defined in \eqn{eq:classical-boost-kets}. Following the same strategy as for the parity-conserving amplitude, we find
\begin{equation}
 c\,\braket{\ms{1}3}\braket{4\ms{2}}
 =\braket{\ms{1}3}\braket{4\bar{\ms{1}}}
   -\frac{\braket{34}}{2m}\langle\ms{1}|p_3|\bar{\ms{1}}]\,, \qquad \quad
 c\,\braket{\ms{1}4}\braket{3\ms{2}}
 =\braket{\ms{1}4}\braket{3\bar{\ms{1}}}
   +\frac{\braket{34}}{2m}\langle\ms{1}|p_4|\bar{\ms{1}}]\,.
\end{equation}
Adding both terms above and dividing by $m\braket{34}$ yields
\begin{equation}
 c\,\frac{T_{1/2}}{T_0}=
 \frac{\braket{\ms{1}3}\braket{4\bar{\ms{1}}}
       +\braket{\ms{1}4}\braket{3\bar{\ms{1}}}}
      {m\braket{34}}
 +\frac{\langle\ms{1}|q_\perp|\bar{\ms{1}}]}{2m^2}\,.
\end{equation}
To evaluate the first numerator, contract $a^\mu$ from \eqn{eq:classical-spin-vector} with $\bar\sigma_\mu$ and use
$\sigma^\mu_{\alpha\dot\alpha} \bar\sigma_\mu^{\dot\beta\beta}
=2\delta_\alpha{}^\beta\delta_{\dot\alpha}{}^{\dot\beta}$ to
open each term into an outer product: $
 -2m^2(a\cdot\bar\sigma)
 =|\ms{1}]\langle\bar{\ms{1}}|+|\bar{\ms{1}}]\langle\ms{1}|$.

Multiplying on the left by $v\cdot\sigma$ converts each square ket
to its angle ket by the leg-1 Weyl equation
$(p\cdot\sigma)|1^I]=m|1^I\rangle$. Thus,
\begin{equation}
    -2m^2(v\cdot\sigma)(a\cdot\bar\sigma)
 =|\ms{1}\rangle\langle\bar{\ms{1}}|
  +|\bar{\ms{1}}\rangle\langle\ms{1}|\,.
\end{equation}
Contracting with $\langle3|^\alpha |4 \rangle_\beta$ yields
\begin{equation}
 -2m^2\,a\cdot\bar X
 =-2m^2\langle3|(v\cdot\sigma)(a\cdot\bar\sigma)|4\rangle=\braket{\ms{1}3}\braket{4\bar{\ms{1}}}
  +\braket{\ms{1}4}\braket{3\bar{\ms{1}}}\,.
\end{equation}

The second numerator is computed by using 
\begin{align}
 \langle\ms{1}|\sigma^\mu|\bar{\ms{1}}]=-2m^2a^\mu-|z|^2p^\mu \implies
 \frac{\langle\ms{1}|q_\perp|\bar{\ms{1}}]}{2m^2}
 =-a\cdot q_\perp-\frac{|z|^2}{2m}\,v\cdot q_\perp=-x-z\,,
\end{align}
which is obtained from \eqn{eq:1sigma1bar}. Finally, we get
\begin{equation}
 \langle\ms{1}3\rangle\langle4\ms{2}\rangle+
 \langle\ms{1}4\rangle\langle3\ms{2}\rangle 
 =-\frac{m \langle 34\rangle}{c}\left(\frac{2m\,\bar u}{v\cdot q_\perp}+x+z\right)
\end{equation}
and thus
\begin{equation}
 \frac{T_{1/2}}{T_0}
 =-\frac1c\left(\frac{2m\,\bar u}{v\cdot q_\perp}+x+z\right)\,.
 \label{eq:T1halfclassicvars}
\end{equation}

\begin{table}[t]
\centering
\medskip
\begin{tabular}{@{}c@{\qquad}l@{}}
\hline
\rule{0pt}{2.6ex}Ratio & Classical variable expression \\[4pt]
\hline
\rule{0pt}{3ex}\(T_0/T_0\) & \(1\) \\[6pt]
\(T_{1/2}/T_0\) &
\(\displaystyle -\frac{1}{c}
 \left(\frac{2m\bar u}{v\cdot q_\perp}+x+z\right)\) \\[11pt]
\(T_1/T_0\) &
\(\displaystyle \frac{1}{4c^2}
 \left[\left(\frac{2m\bar u}{v\cdot q_\perp}+x+z\right)^2
       -\left(\frac{2mc^2 z}{v\cdot q_\perp}+y\right)^2\right]\) \\[11pt]
\(T_{3/2}/T_0\) &
\(\displaystyle -\frac{1}{4c^3}
 \left(\frac{2m\bar u}{v\cdot q_\perp}+x+z\right)
 \left[\left(\frac{2m\bar u}{v\cdot q_\perp}+x+z\right)^2
       -\left(\frac{2mc^2 z}{v\cdot q_\perp}+y\right)^2\right]\) \\[11pt]
\(T_2/T_0\) &
\(\displaystyle \frac{1}{16c^4}
 \left[\left(\frac{2m\bar u}{v\cdot q_\perp}+x+z\right)^2
       -\left(\frac{2mc^2 z}{v\cdot q_\perp}+y\right)^2\right]^2\) \\
\noalign{\vskip 6pt}
\hline
\end{tabular}
\caption{Ratios $T_k/T_0$ in terms of the classical variables, with $T_0=\braket{34}^4=(v\cdot\bar X)^4$.}
\label{tab:TkRatios}
\end{table}

\begin{table}[t]
    \centering
\begin{tabular}{@{}l@{\qquad}l@{}}
\hline
\rule{0pt}{2.6ex}\(\varsigma\) 
 & Classical variable expression \\[3pt]
\hline
\rule{0pt}{2.7ex}\(\varsigma_1,\ \bar\varsigma_2\)
 & \(\frac{2mc z}{v\cdot q_\perp}
      \pm\frac{1}{c}\bigl[z+x+\frac{v\cdot q_\perp}{2m}\xi^{-1}\bar u\bigr]\) \\[3pt]
\(\bar\varsigma_1,\ \varsigma_2\)
 & \(\frac{2mc z}{v\cdot q_\perp}
      \pm\frac{1}{c}\bigl[z-(2c^2-1)x+\frac{v\cdot q_\perp}{2m}(2y+\xi^{-1}\bar u)\bigr]\) \\[3pt]
\(\varsigma_3,\ \varsigma_4\) & \(\frac{2mc z}{v\cdot q_\perp}\pm\frac{y}{c}\) \\[3pt]
\(\varsigma_5,\ \tilde\varsigma_5\)
 & \(\frac{2mc z}{v\cdot q_\perp}-\frac{y}{c}
      \pm\frac{2}{c}\bigl[z+(1-c^2)x+\frac{v\cdot q_\perp}{2m}(y+\xi^{-1}\bar u)\bigr]\) \\[3pt]
\hline
\end{tabular}
    \caption{Expression for the $\varsigma$ variables written in terms of the variables used to consider the classical process. Note that these expressions are exact and therefore all orders in $\hbar$.}
    \label{tab:classicallimit}
\end{table}

Their difference can be found simply by noting that the Schouten identity implies
\begin{equation}
 \frac{\braket{\ms{1}3}\braket{4\ms{2}}
       -\braket{\ms{1}4}\braket{3\ms{2}}}{m\braket{34}}
 =\frac{\langle\ms{2}\ms{1}\rangle}{m}=\varsigma_3\,,
 \label{eq:spinors-difference}
\end{equation}
which is expressed in terms of the classical variables as
\begin{equation}
    \varsigma_3=\frac1c\left(\frac{2mc^2 z}{v\cdot q_\perp}+y\right)\,.
\end{equation}
All other $T_k/T_0$ ($k=1/2,\cdots,2$) ratios can be expressed in terms of the sum and the difference of the basic spinor structures. Their expressions in terms of the classical variables are displayed in the 
\tab{tab:TkRatios}. 

Similarly, the $\varsigma$'s admit the following expressions in terms of the classical variables, see Table \ref{tab:classicallimit}, where the first $\varsigma$ in each row takes the upper sign. 
With these expressions we can write the coefficients multiplying the different groups of $P_k$ polynomials in \eqn{eq:contact-fixed-spin} in terms of these variables:
\begin{subequations}
\begin{align}
 \frac{\varsigma_4}{m^2}T_2
 &=\frac{\braket{34}^4
      \left[\left(2m-\frac{q^2}{2m}\right)\frac{z}{v\cdot q_\perp}-y\right]}
     {16m^2\left(1-\frac{q^2}{4m^2}\right)^{5/2}} 
\\*[-1pt]
 &
     \quad\times\left[
       \left(\left(2m-\frac{q^2}{2m}\right)\frac{z}{v\cdot q_\perp}+y\right)^2
      -\left(\frac{2m\bar u}{v\cdot q_\perp}+x+z\right)^2
                 \right]^2\,, \nn \\[6pt]
 \frac{\varsigma_4}{m^2}\,
 \frac{\pm T_{3/2}-\varsigma_3T_1}{2}
 &=\frac{\braket{34}^4
      \left[\left(2m-\frac{q^2}{2m}\right)\frac{z}{v\cdot q_\perp}-y\right]}
     {8m^2\left(1-\frac{q^2}{4m^2}\right)^2} \\*[-1pt]
 &\quad\times\left[
       \left(\left(2m-\frac{q^2}{2m}\right)\frac{z}{v\cdot q_\perp}+y\right)^2
      -\left(\frac{2m\bar u}{v\cdot q_\perp}+x+z\right)^2
                 \right] \nn \\*[-1pt]
 &\quad\times\left[\left(2m-\frac{q^2}{2m}\right)\frac{z}{v\cdot q_\perp}+y
              \ \pm\left(\frac{2m\bar u}{v\cdot q_\perp}+x+z\right)\right]\,, \nn \\[6pt]
 \frac{\varsigma_4}{m^2}\!
 \left(T_1\mp\frac{\varsigma_3}{2}T_{1/2}
              +\frac{\varsigma_3^2}{2}T_0\right)
 &=\frac{\braket{34}^4
      \left[\left(2m-\frac{q^2}{2m}\right)\frac{z}{v\cdot q_\perp}-y\right]}
     {4m^2\left(1-\frac{q^2}{4m^2}\right)^{3/2}}\\*[-1pt]
 &\quad\times\left[\left(2m-\frac{q^2}{2m}\right)\frac{z}{v\cdot q_\perp}+y
            \ \pm\left(\frac{2m\bar u}{v\cdot q_\perp}+x+z\right)\right]^2\,, \nn 
\end{align}
\end{subequations}
where the $\pm$ correspond to the two orderings in \eqn{eq:contact-fixed-spin}, and the helicity weight $\braket{34}^4=(v\cdot\bar X)^4$ is common to
all three groups.
Expanding up to order $\mathcal{O}(\hbar^0)$, they yield
\begin{align}
& \frac{\varsigma_4 T_2}{m^2}
 =m^2\!\left(\frac{v\cdot\bar X}{v\cdot q_\perp}\right)^{\!4}
 (\bar u^2-z^2)
 \biggl[\,
 \underbrace{\frac{2mz(\bar u^2-z^2)}{v\cdot q_\perp}}_{O(\hbar^{-1})}
 +\underbrace{4z\bar u(x+z)-y(\bar u^2+3z^2)}_{O(\hbar^0)}
 \biggr]+O(\hbar)\,, \nn \\[-3pt]
& \frac{\varsigma_4}{2m^2}
 \bigl(\pm T_{3/2}-\varsigma_3T_1\bigr)
 =\underbrace{-2m^2
 \left(\frac{v\cdot\bar X}{v\cdot q_\perp}\right)^{\!4}
 z(\bar u^2-z^2)(z\pm\bar u)}_{O(\hbar^0)}
 +O(\hbar)\,, \\[-7pt]
& \frac{\varsigma_4}{m^2}
 \left(T_1\mp\frac{\varsigma_3}{2}T_{1/2}
 +\frac{\varsigma_3^2}{2}T_0\right)
 =O(\hbar)\,.\nn
\end{align}
The prefactor associated to the $P_6$ polynomials has a superclassical term, divergent in the $\hbar \to 0$ limit, and a classical term, the one associated to the $P_5$ polynomials contains a classical piece, and the one associated to the $P_4$ polynomials vanishes in the classical limit. Since the coherent-spin sum of the $P_k$ polynomials does not have any superclassical contributions by construction, to obtain the superclassical contribution to the amplitude from the parity restoring contact terms we need only the $\mathcal{O}(\hbar^0)$ term coming from the $P_6$'s. Instead, the classical piece receives contributions from the $\mathcal{O}(\hbar)$ term in the expansion of the $P_6$'s combined with the superclassical term in the prefactor and from the classical terms in the $P_5$'s and $P_6$'s and their prefactor. The terms associated to $P_4$ polynomials do not contribute in the classical limit.

The presence of a divergent term in the $\hbar \to 0$ limit of the contact-term contribution to the amplitude might be surprising, but we recall that the real classical limit of the full amplitude is the one in \eqn{eq:ParityAmp-Classical}, and therefore this superclassical term precisely cancels an equivalent one arising from the contribution to the amplitude from the linear in $C_-$ Lagrangian~\eqref{eq:Kerr-Lagrangian}, shown in \app{app:ArbitrarySpinM}. The reason why we find it interesting to consider the $\hbar \to 0$ limit of this part of the amplitude is that it shows that the contact terms that we added to restore parity at the level of the four-point amplitude played another important role: they supplied a divergent contribution in the $\hbar \to 0$ limit necessary to yield a finite classical amplitude, fixing simultaneously parity and the classical limit up to quartic order. The explicit form of this divergent contribution is
\begingroup
\medmuskip=2mu
\thickmuskip=3mu
\begin{equation}
\label{eq:contactterms-superclassical}
\begin{aligned}
 &\mathcal{M}_{\text{contact}}^{\text{superclassical}}
 =\frac{2\kappa^2m^3z}{v\cdot q_\perp}
 \left(\frac{v\cdot\bar X}{v\cdot q_\perp}\right)^{\!4}
 (\bar u^2-z^2)^2
 \sum_{\theta=\pm1}\Bigg\{
 e^{-y}\biggl[
 -\frac{1}{4y^3\big[(y+\theta z)^2-x^2\big]}
 \\[4pt]
 &\qquad{}-\frac{(y+\theta z)^2}{2\theta z\,y^2\big[(y+\theta z)^2-x^2\big]^2}
 \biggr]
 +e^y\biggl[
 \frac{2y^2-2y+1}{4y^3\big[(y-\theta z)^2-x^2\big]}
 +\frac{2y-\theta z-2y(y-\theta z)}{2y^2\big[(y-\theta z)^2-x^2\big]^2}
 \biggr]
 \\[4pt]
 &\qquad{}+\frac{e^{\,2\theta z-y}}{2\theta z\,\big[(y-\theta z)^2-x^2\big]^2}
 +\sum_{\sigma=\pm1}
 \frac{e^{\,\theta z+\sigma x}\big[(y+\sigma x)^2-z^2-2(y+\sigma x)\big]}
 {(\theta z+\sigma x-y)^2\big[(y+\sigma x)^2-z^2\big]^2}
 \Bigg\}\,,
\end{aligned}
\end{equation}
\endgroup
where $\theta=\pm1$ gives both orderings in \eqn{eq:contact-fixed-spin}, and where $\mathcal{M}_\text{contact}$ denotes the contribution to the coherent-state amplitude arising from the parity-restoring contact terms.

Despite the apparent poles the above formula is local, with spurious poles having vanishing residues. This can be checked by explicitly evaluating the expression at the potential singularities, but follows more generally from the fact that the coherent sums of the homogeneous symmetric polynomials are free of divergences at any finite value of their arguments, and the fact that their prefactors in \eqn{eq:contact-fixed-spin} are local functions. Thus, all orders in the $\hbar$ expansion must be local. 

An interesting feature of the above superclassical contribution is that it only contributes non-trivially to the classical spin expansion of the amplitude starting at quintic order in $a$. More specifically, its leading contribution in the expansion in $a^\mu$ is
\begin{equation}
 \label{eq:superclassical-aexp}
 \begin{split}
\mathcal M_\text{contact}^{\rm superclassical}
 & = \frac{\kappa^2m^3z}{5\,v\cdot q_\perp}
 \left(\frac{v\cdot\bar X}{v\cdot q_\perp}\right)^4
 (\bar u^2-z^2)^2
 +\mathcal O(a^6) \\
 & = \frac{\kappa^2m^3}{5}\sqrt{-a^2}
 \left[(a\cdot\bar X)^2
       +a^2(v\cdot\bar X)^2\right]^2
 +\mathcal O(a^6)\,,
 \end{split}
\end{equation}
where in the second line we expressed $\bar u$ and $z$ explicitly in terms of the classical spin vector.

Computing the next term in the $\hbar$ expansion, we find the classical contribution to the amplitude arising from the contact terms to be
\begin{align}
 \mathcal{M}_\text{contact}^{{\rm classical}}
 ={}&\kappa^2m^2
 \bigg(\frac{v\cdot\bar X}{v\cdot q_\perp}\bigg)^{\!4}
 (\bar u^2-z^2)
 \sum_{\theta=\pm1}\frac{1}{\big[(y-\theta z)^2-x^2\big]^2}\bigg\{
 \bigg[4z\big[\bar u(x+z)-zy\big] \nn \\
 &+(\bar u^2-z^2)
 \bigg(
 \frac{4z\big[\theta(y-\theta z)(y+\xi^{-1}\bar u)-x(y+\theta\xi^{-1} z)\big]}
      {(y-\theta z)^2-x^2}
 -y-\frac{\xi^{-1} z^2}{2}
 \bigg)\bigg] N_1(\theta) \nn \\
 &\hspace{22mm}{}\qquad+z(\bar u^2-z^2)N_2(\theta)-2zN_3(\theta)
 \bigg\}\,.
\label{eq:contactterms-classical}
\end{align}
Here $N_1$ comes from the contribution from the classical piece in the $P_6$ contribution times the classical piece in its prefactor, $N_2$ from the linear in $\hbar$ term in the $P_6$ contribution times the superclassical term in its prefactor, and $N_3$ from the classical pieces coming from the $P_5$ terms and their prefactor. They are given by
\begin{multline}
\label{eq:N1}
 N_1(\theta)=
 \big[(y-\theta z)^2-x^2\big]\,
 \frac{(2y^2-2y+1)e^y-e^{-y}}{4y^3}
 +e^{-y}\frac{(y-\theta z)^2}{2\theta z\,y^2}
 \\[3pt]
 +e^y\frac{2y-\theta z-2y(y-\theta z)}{2y^2}
 +\frac{e^{\,2\theta z-y}}{2\theta z}
 +\sum_{\sigma=\pm1}
 e^{\,\theta z+\sigma x}
 \frac{(y+\sigma x)^2-z^2-2(y+\sigma x)}
      {(y+\theta z+\sigma x)^2}\,,
\end{multline}

\begin{multline}
\label{eq:N2}
 N_2(\theta)=
 -2\big[\theta(y-\theta z)(y+\xi^{-1}\bar u)-x(y+\theta\xi^{-1} z)\big]\,
 \frac{(2y^2-2y+1)e^y-e^{-y}}{4y^3}
 \\[3pt]
 -\xi^{-1} x\big[(y-\theta z)^2-x^2\big]\,
 \frac{(2y^3-4y^2+5y-3)e^y+(y+3)e^{-y}}{4y^4}
 \\[3pt]
 +e^{-y}\left[
 \xi^{-1} x\left(\frac{(y-\theta z)^2}{2\theta z\,y^2}
                  -\frac{y-\theta z}{y^3}\right)
 +\frac{\theta(y+\xi^{-1}\bar u)}{2}
      \left(\frac1{y^2}-\frac1{z^2}\right)
 \right]
 \\[3pt]
 +e^y\left[
 \xi^{-1} x\left(\frac{(1+\theta z)y-\theta z}{y^3}
             -\frac{2y-\theta z-2y(y-\theta z)}{2y^2}\right)
 +\frac{\theta(y+\xi^{-1}\bar u)(2y-1)}{2y^2}
 \right]
 +\frac{e^{\,2\theta z-y}}{2\theta z}
 \\[3pt]
 \left[2\theta(y+\xi^{-1}\bar u)+\xi^{-1} x
 -\frac{y+\xi^{-1}\bar u}{z}\right]
 +\sum_{\sigma=\pm1}\frac{e^{\,\theta z+\sigma x}}
 {(y+\theta z+\sigma x)^2}
 \Bigg\{\big[(y+\sigma x)^2-z^2-2(y+\sigma x)\big]
 \\[3pt]
 \times\left[\theta(y+\xi^{-1}\bar u)-\sigma(1+\xi^{-1})y
 -2\,\frac{-\xi^{-1} x+\theta(y+\xi^{-1}\bar u)-\sigma(1+\xi^{-1})y}
              {y+\theta z+\sigma x}\right]
 \\[3pt]
 -2(y+\sigma x-1)\big[\xi^{-1} x+\sigma(1+\xi^{-1})y\big]
 -2z(y+\xi^{-1}\bar u)
 \Bigg\}\,,
\end{multline}
and
\begin{multline}
\label{eq:N3}
 N_3(\theta)=(z-\theta\bar u)e^{-y}
 \left[
 \frac{\big[(y-\theta z)^2-x^2\big](y^2+z^2)}{4y^2z^2}
 -\frac{(y-\theta z)^2}{\theta z\,y}
 \right]
 +(z+\theta\bar u)\big[(y-\theta z)^2-x^2\big]
 \\[3pt]
 \Bigg[
 \frac{(2y-1)e^y}{4y^2}
 +\frac{(2\theta z-1)e^{\,2\theta z-y}}{4z^2}
 -\sum_{\sigma=\pm1}
 \frac{e^{\,\theta z+\sigma x}(y+\theta z+\sigma x-1)}
      {(y+\theta z+\sigma x)^2}
 \Bigg]\,.
\end{multline}
Note that, in the classical limit prescribed at the beginning
of this section, the leading $\hbar$ corrections to $x$ and $y$
must be retained, since they contribute at classical order when
multiplied by the super-classical prefactor. In the expressions
above, $x$ and $y$ denote their leading classical values.

Unlike the super-classical term, the classical contribution from the parity-restoring contact terms starts at quartic order in spin:
\begin{equation}
\begin{split}
    \mathcal M_\text{contact}^{\rm classical}
 &=\kappa^2m^2
 \left(\frac{v\cdot\bar X}{v\cdot q_\perp}\right)^4
 z^2(z^2-\bar u^2)
 +\mathcal O(a^5)\\
 &=\kappa^2m^2a^2(v\cdot\bar X)^2
 \left[(a\cdot\bar X)^2
       +a^2(v\cdot\bar X)^2\right]
 +\mathcal O(a^5)\,.
\end{split}
 \label{eq:classical-aexp}
\end{equation}

\subsection{Classical limit of opposite-helicity amplitude} \label{Sec:OH-classical-limit}

Let us finally turn to the classical limit of the gravitational
Compton amplitude in the opposite-helicity sector, studied
in~\rcite{Cangemi:2023bpe}. As already mentioned in
\sec{sec:gravity-amplitudes}, the amplitude
$\mathcal M(\ms{1}^s\!,\ms{2}^s\!,3^-\!,4^+)$ obtained from the cubic
Kerr Lagrangian~\eqref{eq:Kerr-Lagrangian} satisfies the parity
constraint and has the correct factorization properties for
arbitrary spin. Nevertheless, much like in the minus-minus
helicity sector, its classical limit is ill-defined.

Indeed, performing the coherent-spin state sum
of \eqn{eq:quantumcomptonpm}, we find that the last term,
proportional to $P_{6|\varsigma_3\varsigma_4}^{(2s-1)}$,
gives rise to the superclassical contribution of order
$\hbar^{-1}$ in~\eqn{eq:superCterm}.
There we have used the additional variables defined as
\begin{equation}
 \chi^\mu:=\langle3|\sigma^\mu|4]\sim\hbar\,, \qquad \quad
 w:=\frac{a\cdot\chi}{v\cdot\chi}\,v\cdot q_\perp\sim 1\,,
\end{equation}
in terms of which the $\hbar^{-1}$ scaling follows immediately
from the factor $(v\cdot\chi)^4/(v\cdot q_\perp)^5$.
Since the term responsible for the divergence is local, it
can be removed by introducing additional quartic interactions
without affecting the factorization properties of the amplitude.
This requirement alone, however, leaves considerable freedom
in the choice of contact terms admitting a finite classical limit.

In~\rcite{Cangemi:2023bpe}, this freedom was further constrained
by requiring parity invariance, improved high-energy behavior
and agreement with the known spin-2 amplitude at quartic
order in the classical spin. In particular, the amplitude was
required to remain finite as $m\to0$ for $s\leq2$ and to scale
as $m^{-4s+4}$ for higher spins. The contact terms were chosen
to have the same helicity-dependent spinor structure as the
last term of \eqn{eq:quantumcomptonpm}, with the remaining
spin dependence encoded in the complete homogeneous symmetric
polynomials~\eqref{eq:homogeneous-symmetric-polynomials}.

The simplest solution proposed in~\rcite{Cangemi:2023bpe}
amounts, in our notation, to adding the following contact term
\begin{equation}
\label{eq:opposite-helicity-contact}
 \Delta\mathcal M(\ms{1}^s\!,\ms{2}^s\!,3^-\!,4^+)
 = \frac{\braket{\ms{1}3}^2\braket{3\ms{2}}^2
 [\ms{1}4]^2[4\ms{2}]^2}{m^6}
 \varsigma_3\varsigma_4\bigg[
 P_{6|\varsigma_3\varsigma_4}^{(2s-1)}
 +\frac12\Big(
 P_{5|\varsigma_1}^{(2s-2)}
 +P_{5|\varsigma_2}^{(2s-2)}
 \Big)\bigg]\,.
\end{equation}
This corresponds to neglecting the contributions proportional to the parameters $\alpha$ and $\eta$ in the opposite-helicity amplitude of~\rcite{Cangemi:2023bpe}. Since the former is suspected to mix with loop corrections in the gravitational EFT and the latter describes dissipative effects that violate CPT, we restrict here to the simplifying case $\alpha=\eta=0$. Note however that since at the level of the contact interactions the terms proportional to $\eta$ in~\rcite{Cangemi:2023bpe} are made of the same polynomials as~\eqref{eq:opposite-helicity-contact}, extending the procedure below to the $\eta \neq 0$ case would be straightforward.

The first term in square brackets in~\eqref{eq:opposite-helicity-contact} precisely cancels out the last
term of \eqn{eq:quantumcomptonpm}, while the remaining two
terms give a finite contribution in the classical limit.
To see this, recall that all the $\varsigma_i$ share the same
leading behavior $\varsigma_i=|z|^2+\mathcal O(\hbar^0)$.
It then follows from~\eqref{eq:coherentsum_P} that the
coherent-spin sums of $P_n^{(2s-1)}$ and $P_n^{(2s-2)}$
scale as $\hbar$ and $\hbar^2$, respectively. Since the common
prefactor in \eqn{eq:opposite-helicity-contact} scales as
$\hbar^{-2}$, the replacement of the $P_6$ polynomial by the
two $P_5$ polynomials removes the superclassical divergence.
Notice also that \eqn{eq:opposite-helicity-contact} vanishes
identically for $s\leq5/2$.

At the Lagrangian level, these contact terms can be generated
by interactions involving two massive chiral fields, one
self-dual Weyl curvature spinor $C_+$ and one anti-self-dual
Weyl curvature spinor $C_-$, together with an appropriate
number of covariant derivatives. Since the linearized $C_+$
and $C_-$ vanish on negative- and positive-helicity gravitons,
respectively, such interactions contribute exclusively to the
opposite-helicity sector at four points, leaving both
same-helicity amplitudes unaffected.

To construct these interactions explicitly, we proceed as in
\sec{sec:gravity-contact-operators}. Introducing a dotted
auxiliary spinor $\bar y_i^{\dot\alpha}$, we define
\begin{equation}
 \mathcal C_+(x_i,\bar y_i):=
 \frac{1}{4!}\,C_{+\dot\alpha(4)}(x_i)
 \bar y_i^{\dot\alpha_1}\cdots\bar y_i^{\dot\alpha_4}\,,
 \qquad
 \bar\partial_{i\dot\alpha}:=
 \frac{\partial}{\partial\bar y_i^{\dot\alpha}}\,.
\end{equation}
In place of \eqn{eq:quartic-product} we now consider
\begin{equation}
 \mathcal G_{-+}^{(s)}:=
 \Phi_s(x_1,y_1)\,\Phi_s(x_2,y_2)\,
 \mathcal C_-(x_3,y_3)\,\mathcal C_+(x_4,\bar y_4)\,.
\end{equation}
The operators $\widehat\varsigma_i$ defined in \eqn{eq:sigmaAll} can be used unchanged, since their auxiliary spinor derivatives act only on the two matter fields and $\nabla^{(4)}$ gives $ip_4$ for either helicity.

It thus suffices to associate to the Weyl structure
\begin{equation}
 T_{-+}:=\frac{1}{m^4}
 \bigl(\braket{\ms{1}3}\braket{3\ms{2}}
       [\ms{1}4][4\ms{2}]\bigr)^2
\end{equation}
the differential operator
\begin{equation}
 \widehat T_{-+}:=\frac{(D_{13}D_{32})^2}{4m^8}
 \bigl(\nabla^{(1)}_{\alpha\dot\alpha}
       \partial_1^\alpha\bar\partial_4^{\dot\alpha}\bigr)^2
 \bigl(\nabla^{(2)}_{\beta\dot\beta}
       \partial_2^\beta\bar\partial_4^{\dot\beta}\bigr)^2\,.
\end{equation}
On shell, the massive Dirac equation reduces the last two
factors to $-m^2[\ms{1}4]^2$ and $-m^2[4\ms{2}]^2$, respectively. Writing the spinor prefactor in \eqn{eq:opposite-helicity-contact}
as $T_{-+}/m^2$, we obtain the analogue of \eqn{eq:MMLocalOperator}:
\begin{equation}
\label{eq:opposite-helicity-local-operator}
\begin{aligned}
 \widehat C_{-+}^{(s)}
 &:=\left.
 \Delta\mathcal M(\ms{1}^s\!,\ms{2}^s\!,3^-\!,4^+)
 \right|_{\substack{T_{-+}\to\widehat T_{-+}\\
                     \varsigma_i\to\widehat\varsigma_i}}\,,
 \\
 \Delta\mathcal L_{-+}^{(s)}
 &=\frac{\sqrt{-g}}{2!}\,(-1)^{2s}m^{2s}
 \left.\widehat C_{-+}^{(s)}
 \bigl[\mathcal G_{-+}^{(s)}\bigr]
 \right|_{\substack{x_i=x\\y_i=\bar y_j=0}}\,.
\end{aligned}
\end{equation}
The only symmetry factor is that of the two matter fields,
since only the assignment of $3^-$ to $C_-$ and $4^+$ to $C_+$
gives a non-vanishing contribution.

As an explicit example we show the first non-trivial Lagrangian operator added to~\eqn{eq:Kerr-Lagrangian} to yield a finite classical limit in the opposite-helicity sector, namely the one at spin $s=3$. In this case all three polynomials in \eqn{eq:opposite-helicity-contact}
reduce to unity, so that
$\widehat C_{-+}^{(3)}=2\widehat T_{-+}
\widehat\varsigma_3\widehat\varsigma_4/m^2$.
Performing the auxiliary spinor differentiations, we find that the contact term yielding a finite classical limit in this helicity sector has the following simple form:
\begin{equation}
 \Delta\mathcal L_{-+}^{(3)}
 ={}\frac{\sqrt{-g}}{4m^8}\,
 C_{-\alpha\beta\gamma\delta}
 C_{+\dot\alpha\dot\beta\dot\gamma\dot\delta}
 \bigl(\nabla_\rho{}^{\dot\alpha}
       \nabla_\sigma{}^{\dot\beta}
       \nabla_\tau{}^{\dot\lambda}
       \Phi^{\rho\sigma\tau\alpha\beta\lambda}\bigr)
 \bigl(\nabla_\mu{}^{\dot\gamma}
       \nabla_\nu{}^{\dot\delta}
       \nabla_{\xi\dot\lambda}
       \Phi^{\mu\nu\xi\gamma\delta}{}_\lambda\bigr)\,.
\end{equation}

\section{Chiral-field Lagrangian with gauge interactions}
\label{sec:LagrangianGauge}
Let us now extend the construction of \sec{sec:LagrangianGrav}
to $\sqrt{\mathrm{Kerr}}$, the gauge-theory analogue of Kerr. The interactions of massive
higher-spin fields with gauge fields relevant to the description
of $\sqrt{\mathrm{Kerr}}$ were studied in detail
in~\rcite{Cangemi:2023ysz}, both in the framework of massive
higher-spin gauge symmetry~\cite{Zinoviev:2001dt} and in the chiral-field approach~\cite{Ochirov:2022nqz}.
In the latter formulation, the Lagrangian reproducing the three-point $\sqrt{\mathrm{Kerr}}$ amplitudes reads
\begin{equation}
\label{ActionGaugeAHH}
{\cal L}_{\sqrt{\mathrm{Kerr}}}
 = \braket{D_\mu \Phi|D^\mu \Phi} - m^2 \braket{\Phi|\Phi}
 + \sum_{k=0}^{2s-1} \frac{ig}{m^{2k}} \bra{\Phi}
   \Big\{ |\overset{\leftarrow}{D}|\overset{\rightarrow}{D}|^{\odot k}
          \otimes |\Fm| \Big\} \ket{\Phi} + {\cal O}(F^2)\,.
\end{equation}
Here $F_-$ denotes the anti-self-dual field strength and the arrows
over the covariant derivatives indicate on which matter field
they act, and consequently the order of color-index
multiplication:\footnote{We follow the conventions
of~\rcite{Cangemi:2023ysz} for matter fields in a complex
representation of the gauge group, with $A_\mu=A_\mu^c T^c$,
$T^{c\dagger}=T^c$ and $\tr(T^c T^{c'})=\tfrac12\delta^{cc'}$.}
\be
\label{CovariantDerivative}
\overset{\leftarrow}{D}_{\alpha\dot\beta}
 = \overset{\leftarrow}{\partial}_{\!\alpha\dot\beta}
   + ig A_{\alpha\dot\beta}\,, \qquad
\overset{\rightarrow}{D}{}^{\dot\alpha\beta}
 = \overset{\rightarrow}{\partial}{}^{\dot\alpha\beta}
   - ig A^{\dot\alpha\beta}\,.
\ee

In close analogy with the gravitational case, the non-minimal
interactions linear in $F_-$ restore parity at the level of the
three-point amplitudes, yielding
\be
\label{AmpGaugeAHH3}
{\cal A}(\ms{1}^s\!,\bar{\ms{2}}^s\!,3^+)
 = 2g T^{c_3} (p_1\!\cdot\varepsilon_3^+)
   \frac{\braket{\ms{21}}^{2s}}{m^{2s}}\,,
\qquad
{\cal A}(\ms{1}^s\!,\bar{\ms{2}}^s\!,3^-)
 = 2g T^{c_3} (p_1\!\cdot\varepsilon_3^-)
   \frac{[\ms{21}]^{2s}}{m^{2s}}\,,
\ee
where we have suppressed the color indices of the massive
particles.

At four points, the non-minimal interactions leave the plus-plus
helicity amplitude unchanged~\cite{Cangemi:2023ysz}, so that it
is given entirely by the minimal part of \eqn{ActionGaugeAHH}
and takes the simple form~\cite{Ochirov:2022nqz}
\be
\label{AmpGaugeAHH4pp}
{\cal A}(\ms{1}^s\!,\bar{\ms{2}}^s\!,3^+\!,4^+)
 = \frac{\braket{\ms{21}}^{2s}}{m^{2s}}\,
   {\cal A}(\ms{1}^0\!,\bar{\ms{2}}^0\!,3^+\!,4^+)\,,
\ee
where the amplitude on the right-hand side is the scalar QCD Compton amplitude, given by
\be
\label{AmpGaugeScalar4pp}
{\cal A}(\ms{1}^0\!,\bar{\ms{2}}^0\!,3^+\!,4^+)
 = -2g^2 \frac{m^2[34]^2}{s_{12}}
 \bigg[ \frac{T^{c_3}T^{c_4}}{s_{14}-m^2}
       +\frac{T^{c_4}T^{c_3}}{s_{13}-m^2} \bigg]\,.
\ee

In the opposite-helicity sector, it was shown
in~\rcite{Cangemi:2023ysz} that the amplitude obtained from the
terms displayed in \eqn{ActionGaugeAHH} already satisfies the
on-shell parity constraint. There is, however, still freedom to
introduce additional quartic interactions involving one self-dual
and one anti-self-dual field strength. A particular choice of
such interactions was proposed in~\rcite{Cangemi:2023ysz}, guided
among other considerations by the requirement of a well-behaved
classical limit. The resulting Abelian and non-Abelian Compton
amplitudes were expressed for arbitrary spin in terms of the
complete homogeneous symmetric polynomials introduced
in \eqn{eq:homogeneous-symmetric-polynomials}.

We shall therefore focus on the minus-minus helicity sector.
Having fixed the plus-plus amplitude to be~\eqref{AmpGaugeAHH4pp},
parity requires its negative-helicity counterpart to be
\be
\label{AmpGaugeAHH4mm}
{\cal A}(\ms{1}^s\!,\bar{\ms{2}}^s\!,3^-\!,4^-)
 = -2g^2 \frac{[\ms{21}]^{2s}\braket{34}^2}{m^{2s-2}s_{12}}
 \bigg[ \frac{T^{c_3}T^{c_4}}{s_{14}-m^2}
       +\frac{T^{c_4}T^{c_3}}{s_{13}-m^2} \bigg]\,.
\ee
However, as already observed in~\rcite{Cangemi:2023ysz}, the
interactions displayed in \eqn{ActionGaugeAHH} reproduce this
amplitude only for $s=0,1/2$, and additional interactions
quadratic in $F_-$ are required starting at spin one. The
determination of such interactions for arbitrary spin was left
open in~\rcite{Cangemi:2023ysz} and is the subject of the present
section.

\subsection{Cubic and quartic matter-gluon vertices}
We begin by giving the off-shell Feynman rules from the displayed terms
of \eqn{ActionGaugeAHH}, up to linear terms in the anti-self-dual field strength. As in \sec{sec:matter-graviton-vertices}, we introduce commuting auxiliary spinors $\xi_1,\xi_2$ for the matter indices and unrestricted auxiliary bispinors $\epsilon_3, \epsilon_4$ for the gluons.

\subsubsection{Cubic vertex} 
\begin{figure}[t]
\centering
\begin{minipage}[c]{0.27\textwidth}
\centering
\begin{tikzpicture}
\begin{feynman}
\vertex (v) at (0,0);
\vertex (p1) at (-1.0,-0.75);
\vertex (p2) at (1.0,-0.75);
\vertex (a3) at (0,1.15);
\diagram*{
 (p1) -- [plain, very thick] (v)
      -- [plain, very thick] (p2),
 (v) -- [gluon, very thick] (a3),
};
\node[below left] at (p1) {$1:\Phi^s$};
\node[below right] at (p2) {$2:\bar\Phi^s$};
\node[above] at (a3) {$3:A^{c_3}$};
\end{feynman}
\end{tikzpicture}
\end{minipage}
\hfill
\begin{minipage}[c]{0.69\textwidth}
\begin{equation*}
\mathcal U_3
 ={}gT^{c_3}\bigl(
 \mathcal U_{3,\mathrm{min}}
 +\mathcal U_{3,\mathrm{non\text{-}min}}\bigr)\,,
\end{equation*}
\end{minipage}
\caption{Cubic interaction of two chiral matter fields and a gluon.
The two contributions arise from the minimal coupling and the
non-minimal interactions linear in $F_-$ in \eqn{ActionGaugeAHH},
respectively. The Feynman vertex factor is $i\mathcal U_3$.}
\label{fig:gauge-cubic-vertex}
\end{figure}
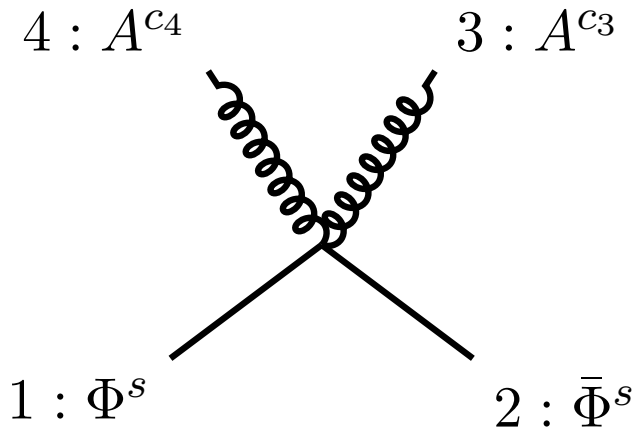

The cubic vertex, with all Lorentz indices saturated, is depicted in \fig{fig:gauge-cubic-vertex}, where the contribution from the minimal Lagrangian is
\begin{equation}
    \label{eq:U3min}
     \mathcal U_{3,\mathrm{min}}
 ={}(p_1-p_2)\!\cdot\epsilon_3\,
 \langle\xi_2\xi_1\rangle^{2s}\,,
\end{equation}
and the contribution from the non-minimal (linear in $F_-$) terms is
\begin{equation}
    \label{eq:U4nonmin}
    \mathcal U_{3,\mathrm{non\text{-}min}}
 ={}\frac12\langle\xi_2|[p_3,\epsilon_3]|\xi_1\rangle
  \sum_{k=0}^{2s-1}
 \langle\xi_2\xi_1\rangle^{2s-k-1}
 \left(-\frac{\langle\xi_2|p_2p_1|\xi_1\rangle}{m^2}\right)^k\,.
\end{equation}

\subsubsection{Quartic vertex}

We split the quartic vertex into three contributions: the one arising from minimal interactions, the one arising from considering the commutator part of $F_-$ in the non-minimal part of the Lagrangian, and the one arising from a gluon contained in the covariant derivatives in the non-minimal Lagrangian, see Figure \ref{fig:gauge-quartic-vertex}. 
\begin{figure}[t]
\centering
\begin{minipage}[c]{0.25\textwidth}
\centering
\begin{tikzpicture}
\begin{feynman}
\vertex (v) at (0,0);
\vertex (p1) at (-1.0,-0.75);
\vertex (p2) at (1.0,-0.75);
\vertex (a3) at (0.75,1.15);
\vertex (a4) at (-0.75,1.15);
\diagram*{
 (p1) -- [plain, very thick] (v)
      -- [plain, very thick] (p2),
 (v) -- [gluon, very thick] (a3),
 (v) -- [gluon, very thick] (a4),
};
\node[below left] at (p1) {$1:\Phi^s$};
\node[below right] at (p2) {$2:\bar\Phi^s$};
\node[above right] at (a3) {$3:A^{c_3}$};
\node[above left] at (a4) {$4:A^{c_4}$};
\end{feynman}
\end{tikzpicture}
\end{minipage}
\hfill
\begin{minipage}[c]{0.65\textwidth}
\begin{equation*}
 \mathcal U_4=g^2\bigl(
 \mathcal U_{4,\mathrm{min}}+
 \mathcal U_{4,\mathrm{comm}}+
 \mathcal U_{4,\mathrm{der}}\bigr)\,.
\end{equation*}
\end{minipage}
\caption{Quartic interaction of two gluons with two chiral fields. The three contributions below come from the minimal coupling term, the non-Abelian part of $F_-$ and the nested covariant derivatives acting on the matter fields in \eqn{ActionGaugeAHH}.
The Feynman vertex factor is $i\mathcal U_4$.}
\label{fig:gauge-quartic-vertex}
\end{figure}
The minimal-coupling contribution is
\begin{equation}
 \mathcal U_{4,\mathrm{min}}
 =\{T^{c_3},T^{c_4}\}
       (\epsilon_3\!\cdot\epsilon_4)
                         \langle\xi_2\xi_1\rangle^{2s}\,.
 \label{eq:gauge-quartic-kinetic}
\end{equation}
The non-Abelian part of the single explicit field strength has the
two-gluon coefficient
\begin{equation}
 \left.F_-\right|_{A_3A_4}
 =-\frac{ig}{2}[\epsilon_3,\epsilon_4]
                         [T^{c_3},T^{c_4}]
\end{equation}
and therefore gives
\begin{equation}
 \mathcal U_{4,\mathrm{comm}}
 =\frac12[T^{c_3},T^{c_4}]
 \langle\xi_2|[\epsilon_3,\epsilon_4]|\xi_1\rangle
 \sum_{k=0}^{2s-1}
 \langle\xi_2\xi_1\rangle^{2s-k-1}
 \left(-\frac{\langle\xi_2|p_2p_1|\xi_1\rangle}{m^2}\right)^k\,.
 \label{eq:gauge-quartic-commutator}
\end{equation}
Finally, the term arising from considering a gluon arising from the nested covariant derivatives and one from the linear part of $F_-$ is
\begin{align}
\label{eq:gauge-quartic-nested-derivatives}
 \mathcal U_{4,\mathrm{der}} &
 = \frac12\sum_{(i,j)}\sum_{k=1}^{2s-1}
 \frac{(-1)^k}{m^{2k}}
 \langle\xi_2\xi_1\rangle^{2s-k-1}
 \langle\xi_2|[p_i,\epsilon_i]|\xi_1\rangle
 \sum_{\ell=0}^{k-1}
 \langle\xi_2|p_2p_1|\xi_1\rangle^{k-\ell-1} \\* & \times
 \Big[
 T^{c_i}T^{c_j}\langle\xi_2|p_2\epsilon_j|\xi_1\rangle
 \langle\xi_2|p_2(p_1+p_j)|\xi_1\rangle^\ell
 -T^{c_j}T^{c_i}\langle\xi_2|\epsilon_jp_1|\xi_1\rangle
 \langle\xi_2|(p_2+p_j)p_1|\xi_1\rangle^\ell
 \Big]\,, \nn
\end{align}
with $(i,j)$ summed over $(3,4),(4,3)$.

\subsection{$\sqrt{\text{Kerr}}$ minus-minus amplitude}

We now compute the minus-minus Compton amplitude generated
by the terms displayed in \eqn{ActionGaugeAHH}. Since the
computation is considerably simpler than its gravitational
counterpart, we shall discuss the contributions from the different
Feynman diagrams in some detail. It suffices to consider the
color ordering $(\ms{1},\bar{\ms{2}},4,3)$, as the other ordering
can be obtained by exchanging the two gluons.

Suppressing an overall factor of $g^2$ in the following
diagrammatic contributions, we find that the minimal interactions
in \eqn{ActionGaugeAHH} give the following contribution to the
color-ordered amplitude
$i\mathcal A(\ms{1}^s\!,\bar{\ms{2}}^s\!,4^-\!,3^-)$:
\be
\frac{2i\braket{\ms{21}}^{2s} \braket{34}}{m^{2s-2} (s_{13}-m^2) [34]}\,,
\ee
which is again just the scalar QCD amplitude $i \mathcal A(\ms{1}^0\!,\bar{\ms{2}}^0\!,4^-\!,3^-)$ dressed with the same chiral-spinor factor $\braket{\ms{21}}^{2s}/m^{2s}$ as the all-helicity-plus amplitude~\eqref{AmpGaugeAHH4pp}.

Let us now turn to the non-minimal interactions linear in $F_-$
in \eqn{ActionGaugeAHH}.
We first consider the contribution from
$\mathcal U_{4,\mathrm{der}}$ in \eqn{eq:gauge-quartic-nested-derivatives}.
Keeping the coefficient of $T^{c_4}T^{c_3}$ and contracting with
the external wavefunctions, we obtain
\beal
(-1)^{2s} i\sqrt{2} \sum_{k=1}^{2s-1} \sum_{j=0}^{k-1}
\frac{C_{j+1}^k}{m^{2s+j+1}}
\braket{\ms{12}}^{2s-k-1} [\ms{12}]^{k-j-1}
\bigg( \braket{\ms{1}3} \braket{3\ms{2}}
       [\ms{1}|4\ket{\ms{2}}^j
       [\ms{1}|\varepsilon_4^-\ket{\ms{2}} & \\
     + \braket{\ms{1}4} \braket{4\ms{2}}
       (-\bra{\ms{1}}3|\ms{2}])^j
       \bra{\ms{1}}\varepsilon_3^-|\ms{2}] &
\bigg)\,.
\eeal
The two terms in parentheses correspond to $(a,b)=(3,4)$ and
$(4,3)$ in \eqn{eq:gauge-quartic-nested-derivatives}, respectively,
with gluon~$a$ coming from the linearized field strength and
gluon~$b$ from the nested covariant derivatives. The binomial
coefficient $C_{j+1}^k=\binom{k}{j+1}$ arises upon expanding the
powers of the shifted momenta and performing the sum over $\ell$.

The remaining contribution to the quartic vertex, coming from
the non-Abelian part of the field strength, is obtained
from $\mathcal U_{4,\mathrm{comm}}$ in \eqn{eq:gauge-quartic-commutator} and reads
\be
-\frac{i}{2m^{2s}}
\bra{\ms{2}}[\varepsilon_3^-\!,\varepsilon_4^-]\ket{\ms{1}}
\sum_{k=0}^{2s-1}
\braket{\ms{21}}^{2s-k-1}[\ms{21}]^k\,.
\ee

To these two contact contributions, we must add the exchange
diagrams involving one ${\cal O}(F)$ vertex.
In the massive-particle exchange diagram, we take the non-minimal term
of \fig{fig:gauge-cubic-vertex} at either end of the propagator
carrying momentum $p_1+p_3$ and the minimal term at the other.
In the gluon exchange diagram we join the non-minimal term
of \fig{fig:gauge-cubic-vertex} to the Yang--Mills three-gluon
vertex. Combining these exchange diagrams with both contact
contributions, we can resum the result into the following
gauge-invariant expression
\beal
\frac{(-1)^{2s+1}2i}{m^{2s} (s_{13}-m^2)} \sum_{k=0}^{2s-1}
\braket{\ms{12}}^{2s-k-1} [\ms{12}]^k
\Bigg\{ & m^2 (\braket{\ms{12}}-[\ms{12}]) \frac{\braket{34}}{[34]} \\
      - \braket{\ms{1}3} \braket{4\ms{2}}
        \Bigg[ \braket{34} &
+ \bigg[ \bigg(1+\frac{[\ms{1}|4\ket{\ms{2}}}{m [\ms{12}]}\bigg)^{\!k} - 1 \bigg]
  \frac{[\ms{1}|2\ket{4}}{[\ms{1}|4\ket{\ms{2}}} \braket{3\ms{2}}
        \\ &
+ \bigg[ \bigg(1-\frac{\bra{\ms{1}}3|\ms{2}]}{m [\ms{12}]}\bigg)^{\!k} - 1 \bigg]
  \braket{\ms{1}4} \frac{\bra{3}1|\ms{2}]}{\bra{\ms{1}}3|\ms{2}]}
        \Bigg]
\Bigg\}\,.
\eeal

It remains to add the massive-particle exchange diagram involving
two ${\cal O}(F)$ vertices. Taking the second term
in \fig{fig:gauge-cubic-vertex} at both ends of the massive
propagator and contracting the $2s$ symmetrized spinor indices,
we obtain
\beal &
\frac{(-1)^{2s+1} 2i}{m^{2s}(s_{13}-m^2)}
\sum_{k=0}^{2s-1} \sum_{l=0}^{2s-1}
\frac{k! l! (2s{-}1{-}k)! (2s{-}1{-}l)!}{m^{k+l} (2s)!}
\braket{\ms{1}3} \braket{4\ms{2}} \\ & \times
\Bigg\{
   \braket{34}\!\!\!
   \sum_{j=\max(0,k+l-2s+1)}^{\min(k,l)}\!\!\!
   \frac{ s_{13}^j [\ms{12}]^j \braket{\ms{12}}^{2s-1-k-l+j}
          \bra{\ms{1}}2\!+\!4|\ms{2}]^{l-j}\,
          [\ms{1}|2\!+\!4\ket{\ms{2}}^{k-j}}
        { j! (k{-}j)! (l{-}j)! (2s{-}1{-}k{-}l{+}j)! } \\ &~
 - [\ms{1}|2\ket{4} \bra{3}1|\ms{2}]\!\!\!
   \sum_{j=\max(0,k+l-2s)}^{\min(k-1,l-1)}\!\!\!
   \frac{ s_{13}^j [\ms{12}]^j \braket{\ms{12}}^{2s-k-l+j}
          \bra{\ms{1}}2\!+\!4|\ms{2}]^{l-1-j}\,
          [\ms{1}|2\!+\!4\ket{\ms{2}}^{k-1-j}}
        { j! (k{-}1{-}j)! (l{-}1{-}j)! (2s{-}k{-}l{+}j)! } \\ &~
 + \braket{\ms{1}4} \braket{3\ms{2}}\!\!\!
   \sum_{j=\max(0,k+l-2s+2)}^{\min(k,l)}\!\!\!
   \frac{ s_{13}^j [\ms{12}]^j \braket{\ms{12}}^{2s-2-k-l+j}
          \bra{\ms{1}}2\!+\!4|\ms{2}]^{l-j}\,
          [\ms{1}|2\!+\!4\ket{\ms{2}}^{k-j}}
        { j! (k{-}j)! (l{-}j)! (2s{-}2{-}k{-}l{+}j)! } \\ &~
 + [\ms{1}|2\ket{4} \braket{3\ms{2}}\!\!\!
   \sum_{j=\max(0,k+l-2s+1)}^{\min(k-1,l)}\!\!\!
   \frac{ s_{13}^j [\ms{12}]^j \braket{\ms{12}}^{2s-1-k-l+j}
          \bra{\ms{1}}2\!+\!4|\ms{2}]^{l-j}\,
          [\ms{1}|2\!+\!4\ket{\ms{2}}^{k-1-j}}
        { j! (k{-}1{-}j)! (l{-}j)! (2s{-}1{-}k{-}l{+}j)! } \\ &~
 - \braket{\ms{1}4} \bra{3}1|\ms{2}]\!\!\!
   \sum_{j=\max(0,k+l-2s+1)}^{\min(k,l-1)}\!\!\!
   \frac{ s_{13}^j [\ms{12}]^j \braket{\ms{12}}^{2s-1-k-l+j}
          \bra{\ms{1}}2\!+\!4|\ms{2}]^{l-1-j}\,
          [\ms{1}|2\!+\!4\ket{\ms{2}}^{k-j}}
        { j! (k{-}j)! (l{-}1{-}j)! (2s{-}1{-}k{-}l{+}j)! }
\Bigg\}\,.
\eeal
Here the sums over $k$ and $l$ come from the vertices involving
gluons~$3$ and~$4$, respectively, and the five terms in braces arise
from the different contractions of the spinors supplied by the
two linearized field strengths.

\subsection{Finding parity-restoring contact terms: gauge-theory case}

As in the gravitational case, the above Feynman-diagram calculation should be contrasted with the following parity-conserving color-ordered amplitude:
\be
i \mathcal A(\ms{1}^s\!,\bar{\ms{2}}^s\!,4^-\!,3^-)
\overset{\text{want!}}{=} i \frac{2g^2 [\ms{21}]^{2s} \braket{34}}{m^{2s-2} (s_{13}-m^2) [34]}\,.
\label{AmpGauge1342AHHmm}
\ee

The difference between the above all-minus amplitude coming from the cubic Lagrangian~\eqref{ActionGaugeAHH} and the desired one~\eqref{AmpGauge1342AHHmm} starts to show up at spin one.
As discussed in \rcite{Cangemi:2023ysz,Chalmers:2001cy}, in the spin-1 case parity is restored by introducing a tower of interaction vertices, the relevant four-point vertex being
\be
-\frac{g^2}{m^4} \bra{\Phi} \Big\{
   |\overset{\leftarrow}{D}|\overset{\rightarrow}{D}| \otimes |\Fm|\Fm|
   \Big\} \ket{\Phi}\,.
\ee
It results in the additional all-minus four-point, color-ordered contact term
\be
\frac{2i}{m^4} [\ms{12}] \braket{\ms{1}3} \braket{34} \braket{4\ms{2}}\,,
\ee
which should be added to the above Feynman-diagrammatic computation.

To obtain the required parity-restoring contact terms we use the same strategy as in the gravity case discussed above. We use the $\varsigma$ kinematical variables defined in \eqn{eq:varsigmasDef} together with the Mandelstam variables to write a polynomial ansatz that we fix by enforcing parity conservation on a sufficient number of independent kinematic configurations, spin by spin.

As for gravity, it is useful to define a basis of independent structures arising from different contractions of two anti-self-dual field strengths. 
The gauge-theory counterpart of \eqn{eq:weyl-contraction-patterns}
contains three contraction patterns at fixed color ordering. Write $(F_{-,i}^{c})_{\alpha\beta}:=(F_-^{c})_{\alpha\beta}(x_i)$ for the distinguished field-strength insertions, and use the same massive wavefunctions $\lambda_1,\lambda_2$ and index-block notation as in the gravitational case. With $c=c_3$ and $d=c_4$, their normalized
on-shell spinor-bracket structures are denoted by $U_k$, for
$k=0,1/2,1$, defined to have mass dimension two:
\begin{equation}
\left\{
\begin{alignedat}{2}
 &(F_{-,3}^{c})^{\gamma\delta}(F_{-,4}^{d})_{\gamma\delta}
 &\,&\xrightarrow{3^-\!,4^-}U_0:=\braket{34}^2\,,
 \\[3pt]
 &\frac{\lambda_1^\alpha\lambda_{2\beta}\!}{m}
 \Bigl[(F_{-,3}^{c})_\alpha{}^\gamma
       (F_{-,4}^{d})_\gamma{}^\beta
      -(F_{-,4}^{d})_\alpha{}^\gamma
       (F_{-,3}^{c})_\gamma{}^\beta\Bigr]
 &\,&\xrightarrow{3^-\!,4^-}U_{1/2}:=
 \frac{\!\braket{34}\!}{m}
 \bigl(\langle\bm1 3\rangle\langle4\bm2\rangle
      +\langle\bm1 4\rangle\langle3\bm2\rangle\bigr)\,,
 \\
 &\frac{\lambda_1^{\alpha(2)}\lambda_{2\beta(2)}}{m^2}
 (F_{-,3}^{c})_{\alpha_1}{}^{\beta_1}
 (F_{-,4}^{d})_{\alpha_2}{}^{\beta_2}
 &\,&\xrightarrow{3^-\!,4^-}U_1:=
 \frac{\langle\bm1 3\rangle\langle\bm1 4\rangle
       \langle3\bm2\rangle\langle4\bm2\rangle}{m^2}\,.
\end{alignedat}
\right.
\label{eq:gauge-F-structures}
\end{equation}

We will focus on finding the parity-restoring contact terms for the $3-4$ color-ordered amplitude, as the other ordering can be obtained by permuting the external gluons.
Carrying out the procedure described in \sec{sec:contact-terms}, we find that the gauge-theory parity-restoring color-ordered contact terms $\tilde c_{34}^{(s)}$ can be resummed into the following generating formula:
\beal
\sum_{2s=0}^\infty \tilde c_{34}^{(s)}
= \frac{2\varsigma_4
\langle4\bm1\rangle\langle\bm2 3\rangle}{m^2}
\Bigg\{
\frac{\langle3\bm1\rangle\langle\bm2 4\rangle}{m^2}
\frac{2-\varsigma_1-\bar\varsigma_1}
{(1-\varsigma_1)(1-\bar\varsigma_1)
 (1-\varsigma_3)(1-\varsigma_4)(1-\varsigma_5)} &
\\
+ \frac{\braket{34}}
{m(1-\varsigma_4)(1-\varsigma_5)(1-\varsigma_4 s_{14}/m^2)} &
\Bigg\}\,.
\eeal
This can be expressed in terms of the $U$ structures as 
\begin{equation}\!\!
\sum_{2s=0}^\infty\!\tilde c_{34}^{(s)}\!= \frac{2\varsigma_4}{m^2}\,U_1
   \frac{2-(\varsigma_1+\bar\varsigma_1)}
        {(1{-}\varsigma_1)(1{-}\bar\varsigma_1)(1{-}\varsigma_3)
   (1{-}\varsigma_4)(1{-}\varsigma_5)}
 + \frac{\varsigma_4}{m^2}
   \frac{U_{1/2} - \varsigma_3 U_0}
        {(1{-}\varsigma_4)(1{-}\varsigma_5)(1{-}\varsigma_4 s_{14}/m^2)} .\!
\label{eq:gauge-contact-generating}
\end{equation}

The expression for the spin-$s$ contact term can be written in terms of the homogeneous symmetric polynomials defined in \eqn{eq:homogeneous-symmetric-polynomials} by
\begin{equation}\label{contactgauge}
    \begin{aligned}
\tilde c_{34}^{(s)}
={}&\frac{2\varsigma_4
\langle4\bm1\rangle\langle\bm2 3\rangle}{m^2}
\bigg\{
\frac{\langle3\bm1\rangle\langle\bm2 4\rangle}{m^2}
\Big[
P_4^{(2s)}(\varsigma_1,\varsigma_3,\varsigma_4,\varsigma_5)
\\
&\hspace{35mm}
+P_4^{(2s)}(\bar\varsigma_1,\varsigma_3,\varsigma_4,\varsigma_5)
\Big]
+\frac{\braket{34}}{m}\,
P_3^{(2s)}\Big(\varsigma_4,\varsigma_5,\frac{s_{14}}{m^2}\varsigma_4\Big)
\bigg\}\,.
\end{aligned}
\end{equation}

\subsection{From on-shell contact terms to Lagrangian operators}
\label{sec:gauge-contact-operators}

We can apply the construction of \sec{sec:gravity-contact-operators} to obtain Lagrangian operators associated to the gauge-theory contact terms, with each anti-self-dual Weyl curvature spinor replaced by an anti-self-dual field strength. In this case, the matter fields are distinct as they transform in different representations of the gauge group.  

In addition to the matter generating functions~\eqref{eq:matter-generators}
and their duals, we introduce generating functions for the anti-self-dual field strengths:
\begin{equation}
 \mathcal F_-^c(x_i,y_i)
 :=\frac1{2!}(F_-^c)_{\alpha\beta}(x_i)y_i^\alpha y_i^\beta\,.
 \label{eq:gauge-field-strength-generator}
\end{equation}
The basic product of generating functions is
\begin{equation}
 \mathcal G_s(x_i,y_i):=
 \bar\Phi_{s,i_2}(x_2,y_2)
 (T^cT^d)^{i_2}{}_{i_1}\Phi_s^{i_1}(x_1,y_1)
 \mathcal F_-^c(x_3,y_3)\mathcal F_-^d(x_4,y_4)\,.
 \label{eq:gauge-quartic-product}
\end{equation}
As before, the labels belong to the arguments and
only specify over which field a differential operator acts.  After all derivatives are evaluated, we set $x_i=x$, $y_i=0$ to obtain a local operator.

We associate to all kinematical variables the differential operators defined from \eqn{eq:varsigma1DIFF} to \eqn{eq:mandelstam-operators}, with the covariant derivatives understood as corresponding to the gauge theory rather than gravity. 
The differential operators associated to the basis of structures quadratic in $F_-$ are given by
\beal
 \widehat{U}_0 &:=-\frac12D_{34}^2\,, \\
 \widehat{U}_{1/2} &:=-\frac1{2m}D_{34}(D_{13}D_{42}+D_{14}D_{32})\,, \\
 \widehat{U}_1 &:=-\frac1{2m^2}D_{13}D_{42}D_{14}D_{32}\,,
\label{eq:gauge-field-strength-operators}
\eeal
with $D_{ij}$ defined in \eqn{eq:Dij}. 

We obtain the differential operator associated to the gauge theory contact terms by replacing the kinematical variables in
\eqref{contactgauge} by their associated operator:
\begin{equation}
 \widehat{\tilde c}_{34}^{(s)}:=
 \left.\tilde c_{34}^{(s)}\right|_{\substack{
       \varsigma_i\to\widehat\varsigma_i,\;
        U_k\to\widehat{ U}_k\\
       s_{14}\to\widehat s_{14}}}\,.
\label{eq:gauge-contact-differential-polynomial}
\end{equation}
Crucially, while we derived the contact terms for a specific color ordering, their associated local operator will produce both color orderings when put on shell, as one must sum over all external leg orderings. Therefore, the following local Lagrangian term yields the required contact term to restore parity at the level of the full amplitude, including both color orderings:
\begin{equation}
 \displaystyle
 \Delta\mathcal L_{--}^{(s)}(x)
 =g^2m^{2s}
 \left.\widehat{\tilde c}_{34}^{(s)}\,\mathcal G_s(x_i,y_i)
 \right|_{x_i=x,\;y_i=0}\,.
 \label{eq:gauge-local-term}
\end{equation}

\subsubsection{Examples: spin-1 and spin-3/2}

We can readily apply the formula~\eqref{eq:gauge-local-term} to generate local operators producing the parity-restoring contact terms. 
Consider the $s=1$ case. The contact-term differential operator is
\begin{equation}
 \widehat{\tilde c}_{34}^{(1)}
 =\frac{\widehat\varsigma_4}{m^2}
  \left(\widehat{U}_{1/2}
        -\widehat\varsigma_3\widehat{U}_0\right)\,.
 \label{eq:gauge-spin-one-contact-operator}
\end{equation}
Applying~\eqn{eq:gauge-local-term} gives the local interaction
directly:
\begin{equation}
 \Delta\mathcal L_{--}^{(1)}(x)
 =g^2\left[
 \widehat\varsigma_4
 \left(\widehat{U}_{1/2}
       -\widehat\varsigma_3\widehat{U}_0\right)
 \mathcal G_1(x_i,y_i)
 \right]_{x_i=x,\;y_i=0}\,.
 \label{eq:gauge-spin-one-point-split}
\end{equation}
Taking the auxiliary derivatives and the diagonal limit explicitly gives
\begin{equation}
 \Delta\mathcal L_{--}^{(1)}(x) = -\frac{g^2}{m^4}
 (D_{\beta}{}^{\dot\eta}\bar\Phi^{\beta\rho})_{i_2}
 (T^cT^d)^{i_2}{}_{i_1}
 (F_-^c)_{\rho\kappa} (F_-^d)^\kappa{}_\sigma
 (D_{\alpha\dot\eta}\Phi^{\alpha\sigma})^{i_1}\,,
 \label{eq:gauge-spin-one-component}
\end{equation}
which matches the expected result from \rcites{Cangemi:2023ysz,Chalmers:2001cy}.

We can proceed in the same way for spin-$3/2$. The contact-term differential operator is 
\begin{equation}
 \widehat{\tilde c}_{34}^{(3/2)}
 =\frac{\widehat\varsigma_4}{m^2}\Bigg[
 4\widehat{U}_1+
 \left(\widehat{U}_{1/2}
       -\widehat\varsigma_3\widehat{U}_0\right)
 \left(\widehat\varsigma_5+
       \left(1+\frac{\widehat s_{14}}{m^2}\right)
                    \widehat\varsigma_4\right)\Bigg]\,.
\label{eq:gauge-spin-three-halves-contact-operator}
\end{equation}
Its local Lagrangian operator is then
\begin{equation}
 \Delta\mathcal L_{--}^{(3/2)}(x)
 =g^2m\bigg\{
 \widehat\varsigma_4\bigg[
 4\widehat{U}_1+
 \big(\widehat{U}_{1/2}
       -\widehat\varsigma_3\widehat{U}_0\big) \bigg(\widehat\varsigma_5+
       \bigg(1+\frac{\widehat s_{14}}{m^2}\bigg)
                    \widehat\varsigma_4\bigg)\bigg]
 \mathcal G_{3/2}(x_i,y_i)
 \bigg\}_{x_i=x,\;y_i=0}\,.
\label{eq:gauge-spin-three-halves-point-split}
\end{equation}

Upon evaluating the auxiliary derivatives and taking the diagonal $x_i=x$ limits, we obtain a local Lagrangian operator producing the spin-$3/2$ contact term:
\begin{equation}
\begin{aligned}
 \Delta\mathcal L_{--}^{(3/2)}(x)
 ={}&-g^2(T^cT^d)^{i_2}{}_{i_1}\bigg\{
 \frac{2}{m^4}
 (D_\beta{}^{\dot\eta}\bar\Phi^{\beta\rho\sigma})_{i_2}
 (F_-^c)_{\mu\rho}(F_-^d)_{\nu\sigma}
 (D_{\alpha\dot\eta}\Phi^{\alpha\mu\nu})^{i_1}
 \\[-1pt]
 &+\frac{1}{m^6}\Big[
 3(D_\beta{}^{\dot\eta}D_\delta{}^{\dot\zeta}
                        \bar\Phi^{\beta\delta\rho})_{i_2}
 (F_-^c)_{\rho\kappa}(F_-^d)^\kappa{}_\sigma
 (D_{\alpha\dot\eta}D_{\gamma\dot\zeta}
                        \Phi^{\alpha\gamma\sigma})^{i_1}
 \\[-1pt]
 &\quad+
 (D_\beta{}^{\dot\eta}\bar\Phi^{\beta\delta\rho})_{i_2}
 (F_-^c)_{\rho\kappa}(F_-^d)^\kappa{}_\sigma
 (D_{\alpha\dot\eta}D_{\gamma\dot\zeta}D_\delta{}^{\dot\zeta}
                        \Phi^{\alpha\gamma\sigma})^{i_1}
 \\[-1pt]
 &\quad+
 (D_\beta{}^{\dot\eta}D_\delta{}^{\dot\zeta}
                        \bar\Phi^{\beta\delta\rho})_{i_2}
 (F_-^c)_{\rho\kappa}(D_{\gamma\dot\zeta}F_-^d)^\kappa{}_\sigma
 (D_{\alpha\dot\eta}\Phi^{\alpha\gamma\sigma})^{i_1}
 \\[-1pt]
 &\quad+
 (D_\beta{}^{\dot\eta}\bar\Phi^{\beta\delta\rho})_{i_2}
 (D_\delta{}^{\dot\zeta}F_-^c)_{\rho\kappa}(F_-^d)^\kappa{}_\sigma
 (D_{\alpha\dot\eta}D_{\gamma\dot\zeta}
                        \Phi^{\alpha\gamma\sigma})^{i_1}\Big]
 \\[-1pt]
 &-\frac{1}{2m^8}
 (D_\beta{}^{\dot\eta}D_\delta{}^{\dot\zeta}
                        \bar\Phi^{\beta\delta\rho})_{i_2}
 (F_-^c)_{\rho\kappa}D_{\xi\dot\xi}D^{\xi\dot\xi}
 \Big[(F_-^d)^\kappa{}_\sigma
 (D_{\alpha\dot\eta}D_{\gamma\dot\zeta}
                        \Phi^{\alpha\gamma\sigma})^{i_1}\Big]
 \bigg\}\,.
\end{aligned}
\label{eq:gauge-spin-three-halves-local}
\end{equation}

\section{Discussion}
\label{sec:outro}
A central advantage of the chiral-field approach to massive higher spins is that naively ``anything'' is a consistent interaction, in the sense of not leading to propagation of unphysical degrees of freedom. However, it comes at the price that not every such interaction preserves parity, or even CPT, or has a well-defined classical limit.

In this paper, we have constructed a quantum field theory of a massive spin-$s$ field interacting with gravity up to the quartic order in the number of fields, which is suitable for computing (spurious-pole-free) Compton processes with a generic number of gravitons. 
When only the minimal interaction is present in the chiral-field approach, the all-helicity-plus amplitudes $\mathcal M(\ms{1}^s\!,\ms{2}^s\!,3^+\!,\dots,n^+)$ automatically match the expected higher-point extension of the Kerr three-point amplitudes~\cite{Johansson:2019dnu,Aoude:2020onz,Lazopoulos:2021mna}.
Yet, other helicity sectors call for non-minimal terms in the action to restore parity, CPT, and classical limit.
Such terms that yield the correct $\mathcal M(\ms{1}^s\!,\ms{2}^s\!, 3^-)$ amplitudes were found in \rcite{Cangemi:2023bpe}, as was the opposite-helicity amplitude $\mathcal M(\ms{1}^s\!,\ms{2}^s\!,3^+\!,4^-)$ that matches Teukolsky-equation calculations~\cite{Bautista:2022wjf,Bautista:2023sdf} for certain natural parameter choices. In this paper, we have fixed the non-minimal interactions that restore the correct $\mathcal M(\ms{1}^s\!,\ms{2}^s\!, 3^-\!,4^-)$ and, at the same time, found explicitly the contact term fixing the classical limit for $\mathcal M(\ms{1}^s\!,\ms{2}^s\!, 3^+\!,4^-)$. Therefore, we have a chiral-field Lagrangian that gives a parity- and CPT-invariant theory up to the quartic order for any spin $s$ and produces the expected Kerr three-point amplitudes and  their local four-point extensions, with a finite classical limit in all helicity sectors.

Since the action~\eqref{eq:Kerr-Lagrangian} truncated at linear order in the Weyl curvature
already yields amplitudes with the correct factorization
properties at four points, the remaining freedom lies entirely
in local contact terms. In the $(--)$ helicity
sector, the cancellation of the super-classical divergences
follows directly from imposing parity invariance, which
uniquely fixes these contact terms. In the opposite-helicity
sector, however, the amplitude obtained from the truncated
action already satisfies parity, so that the requirement of
a finite classical limit provides an independent constraint
on the allowed contact interactions.

A useful outcome of this work is the explicit Feynman rules for the chiral-field Lagrangian, including both the minimal and the non-minimal interactions linear in curvature $C_-$, or $F_-$ for the gauge-theory case.
Supplemented by the quartic interactions found in this paper, these can be used to carry the program further and systematically compute  higher-multiplicity amplitudes, restoring parity and ensuring a finite classical limit at higher orders.
A nice feature of this formalism, shown in \app{app:5pts}, is that one can avoid using the parity-restoring contact terms quadratic in curvature $C_-$ for the computation of the five-point amplitude $\mathcal{M}(\ms{1}^s\!,\ms{2}^s\!,3^\pm\!,4^\pm\!,5^\pm)$. This is because their contribution vanishes for the $(+++)$ and $(++-)$ cases, and all other components of the amplitude can be obtained from these two by parity.
This brings within reach a computation of the generic-spin five-point amplitude, which would give access to 3rd-post-Minkowskian (3PM) binary dynamics at any spin order, as well as to the Kerr nonlinear tidal response.

Another future direction is the possible inclusion of the dissipative $\eta$-dependent contributions present in the general form of the contact terms in the opposite-helicity Compton amplitude of \rcite{Cangemi:2023bpe}.
These terms are CPT-odd and therefore require special care and understanding to be considered valid in the chiral-field Lagrangian framework, where CPT invariance is used as the main guiding principle to construct interactions. It could also be that they correspond to loop corrections, see~\rcites{Bautista:2023sdf, Ben-Shahar:2025tiz}, and thus should not be included in a tree-level action. 

Lastly, in the conservative sector, the spin can precess, but the spin magnitude and the mass of each black hole remain constant, and it was shown in~\rcite{Aoude:2021oqj} that off-diagonal interactions between fields of different spins are typically suppressed in the classical limit.
However, both the mass and spin magnitude may change as a result of gravitational-wave absorption and emission.
To describe these non-conservative processes, one can introduce off-diagonal interactions that couple fields of different spins and masses~\cite{Aoude:2023fdm,Jones:2023ugm,Chen:2023qzo,Gatica:2025uhx,Aoude:2026zrt,Aoki:2026nva}.
Such interactions are readily accommodated within the chiral-field formalism and have recently been classified at the cubic level~\cite{Delplanque:2026nor}.

\acknowledgments
We would like to especially thank Lucile Cangemi for enjoyable collaboration on this project for an extended period. 
We also thank Paolo Pichini for useful discussions and for sharing some detailed material from previous projects. Similarly, we thank Marco Chiodaroli for previous collaboration on the closely related projects. Finally, HJ thanks Mao Zeng for interesting discussions on five-point Compton amplitudes.
The work of FF and ES is partially supported by the European Research Council (ERC) under the European Union’s Horizon 2020 research and innovation programme (grant agreement No 101002551).
AO is partly supported by the Science and Technology Commission of the Shanghai Municipality via STCSM grant No. 24ZR1450600.

\appendix

\section{Analytic expression for $\mathcal{M}_{\mathcal L_3}(\mathbf1^s\!,\mathbf2^s\!,3^-\!,4^-)$ at arbitrary spin}
\label{app:ArbitrarySpinM}

Below we show the result for $\mathcal{M}_{\mathcal L_3}(\ms{1}^s\!,\ms{2}^s\!,3^-\!,4^-)$ obtained by direct application of the Feynman rules provided in \sec{sec:matter-graviton-vertices}. To arrive at this expression, we used no additional technology apart from the usual on-shell identities: momentum conservation, the Dirac equation and transversality of the graviton polarizations. Note that the piece containing the poles is precisely the parity-conserving amplitude, while the rest consists of a manifestly local contribution, which can be described more compactly in terms of the $\varsigma$ variables, as discussed in \sec{sec:contact-terms}.

\vspace{-10pt}
\begingroup
\fontsize{6.5pt}{7.8pt}\selectfont
\setlength{\jot}{1pt}
\begin{flalign}
&i\mathcal M_{\mathcal L_3}^{(s),--} = \frac{(-1)^{2s}i\,[\ms{12}]^{2s}\braket{34}^4} {m^{2s-4} s_{12}t_{13}t_{14}} +im[\ms{12}]\Bigg\{ \, \frac{\braket{34}^4}{m^4} \sum_{h=0}^{\min(2,2s-3)} \binom{2}{h} \, \left(-\frac{\langle\ms{12}\rangle}{m}\right)^{2-h} \left[ \frac{m\langle\ms{12}\rangle +\langle\ms{2}3\rangle[\ms{1}3]}{m^2} \frac{\langle\ms{1}4\rangle[\ms{2}4] -m\langle\ms{12}\rangle}{m^2} \right]^h &&\notag\\[0.8mm]
&\quad\times (-1)^{2s-1-h} \sum_{j=0}^{2s-3-h} \sum_{k=0}^{2s-3-h-j} \binom{j+3}{3} \left[ \frac{m\langle\ms{12}\rangle +\langle\ms{2}3\rangle[\ms{1}3] -\langle\ms{1}4\rangle[\ms{2}4]}{m^2} \right]^j \left[\frac{[\ms{12}](t_{13}+m^2)}{m^3}\right]^k \left(\frac{[\ms{12}]}{m}\right)^{2s-3-h-j-k} &&\notag\\[0.8mm]
&- \frac{\braket{34}^3 \langle\ms{1}4\rangle\langle\ms{2}3\rangle}{m^5} \sum_{h=0}^{\min(1,2s-3)} \left(-\frac{\langle\ms{12}\rangle}{m}\right)^{1-h} \left[ \frac{m\langle\ms{12}\rangle +\langle\ms{2}3\rangle[\ms{1}3]}{m^2} \frac{\langle\ms{1}4\rangle[\ms{2}4] -m\langle\ms{12}\rangle}{m^2} \right]^h (-1)^{2s-1-h} &&\notag\\[0.8mm]
&\quad\times \sum_{j=0}^{2s-3-h} \binom{j+3}{3} \left(\frac{[\ms{12}]}{m}\right)^{2s-3-h-j} \left[ \frac{m\langle\ms{12}\rangle +\langle\ms{2}3\rangle[\ms{1}3] -\langle\ms{1}4\rangle[\ms{2}4]}{m^2} \right]^j \quad+\quad \frac{\braket{34}^2 \langle\ms{1}3\rangle\langle\ms{1}4\rangle \langle\ms{2}3\rangle\langle\ms{2}4\rangle}{m^6} (-1)^{2s-1} \sum_{j=0}^{2s-3} \binom{j+2}{2} &&\notag\\[0.8mm]
&\quad\times \left[ \frac{m\langle\ms{12}\rangle +\langle\ms{2}3\rangle[\ms{1}3] -\langle\ms{1}4\rangle[\ms{2}4]}{m^2} \right]^j \left(\frac{[\ms{12}]}{m}\right)^{2s-3-j} \quad+\quad \frac{2\langle\ms{1}3\rangle^2 \langle\ms{1}4\rangle\langle\ms{2}3\rangle \langle\ms{2}4\rangle^2}{m^7} \sum_{h=0}^{\min(1,2s-4)} \braket{34}^{1-h} \left( \frac{\langle\ms{1}3\rangle \langle\ms{2}4\rangle}{m} \right)^h (-1)^{2s-h} &&\notag\\[0.8mm]
&\quad\times \sum_{i=0}^{2s-4-h} \sum_{j=0}^{2s-4-h-i} \sum_{k=0}^{2s-4-h-i-j} \binom{k+2}{2}\, \left[ \frac{m\langle\ms{12}\rangle +\langle\ms{2}3\rangle[\ms{1}3]}{m^2} \right]^i \left[ \frac{m\langle\ms{12}\rangle -\langle\ms{1}4\rangle[\ms{2}4]}{m^2} \right]^j \left(\frac{\langle\ms{12}\rangle}{m}\right)^k \left(\frac{[\ms{12}]}{m}\right)^{2s-4-h-i-j-k} &&\notag\\[0.8mm]
& + \frac{\langle\ms{1}3\rangle^2 \langle\ms{1}4\rangle\langle\ms{2}3\rangle \langle\ms{2}4\rangle^2}{m^7} \sum_{h=0}^{\min(1,2s-4)} \sum_{\ell=0}^{\min(2,2s-4-h)} \braket{34}^{1-h} \left( \frac{\langle\ms{1}3\rangle \langle\ms{2}4\rangle}{m} \right)^h \binom{2}{\ell}2^{2-\ell} \left[ \frac{2m\langle\ms{12}\rangle +\langle\ms{2}3\rangle[\ms{1}3] -\langle\ms{1}4\rangle[\ms{2}4]}{m^2} \right]^{\ell} &&\notag\\[0.8mm]
&\quad\times (-1)^{2s-h-\ell} \sum_{i=0}^{2s-4-h-\ell} \sum_{j=0}^{2s-4-h-\ell-i} \sum_{k=0}^{2s-4-h-\ell-i-j} \sum_{r=0}^{2s-4-h-\ell-i-j-k} (i+1)(j+1)(k+1) \left[ \frac{m\langle\ms{12}\rangle +\langle\ms{2}3\rangle[\ms{1}3]}{m^2} \right]^i &&\notag\\[0.8mm]
&\quad\times \left[ \frac{m\langle\ms{12}\rangle -\langle\ms{1}4\rangle[\ms{2}4]}{m^2} \right]^j \left(\frac{\langle\ms{12}\rangle}{m}\right)^k \left[ \frac{m\langle\ms{12}\rangle +\langle\ms{2}3\rangle[\ms{1}3] -\langle\ms{1}4\rangle[\ms{2}4]}{m^2} \right]^r \left(\frac{[\ms{12}]}{m}\right)^{2s-4-h-\ell-i-j-k-r} &&\notag\\[0.8mm]
&- \frac{\braket{34} \langle\ms{1}3\rangle^2 \langle\ms{1}4\rangle\langle\ms{2}3\rangle \langle\ms{2}4\rangle^2}{m^7} (-1)^{2s} \sum_{i=0}^{2s-4} \sum_{j=0}^{2s-4-i} \sum_{k=0}^{2s-4-i-j} (k+1) \left[ \frac{m\langle\ms{12}\rangle +\langle\ms{2}3\rangle[\ms{1}3]}{m^2} \right]^i &&\notag\\[0.8mm]
&\quad\times \left[ \frac{m\langle\ms{12}\rangle -\langle\ms{1}4\rangle[\ms{2}4]}{m^2} \right]^j \left(\frac{\langle\ms{12}\rangle}{m}\right)^k \left(\frac{[\ms{12}]}{m}\right)^{2s-4-i-j-k} \quad+\quad \frac{\braket{34} \langle\ms{1}3\rangle^2 \langle\ms{1}4\rangle\langle\ms{2}3\rangle \langle\ms{2}4\rangle^2}{m^7} (-1)^{2s} \sum_{i=0}^{2s-4} \sum_{j=0}^{2s-4-i} \sum_{r=0}^{2s-4-i-j} (r+1) &&\notag\\[0.8mm]
&\quad\times \left[ \frac{m\langle\ms{12}\rangle +\langle\ms{2}3\rangle[\ms{1}3]}{m^2} \right]^i \left[ \frac{m\langle\ms{12}\rangle -\langle\ms{1}4\rangle[\ms{2}4]}{m^2} \right]^j \left[ \frac{m\langle\ms{12}\rangle +\langle\ms{2}3\rangle[\ms{1}3] -\langle\ms{1}4\rangle[\ms{2}4]}{m^2} \right]^r \left(\frac{[\ms{12}]}{m}\right)^{2s-4-i-j-r} &&\notag\\[0.8mm]
& + \frac{\braket{34}^4}{m^4} \sum_{h=0}^{\min(2,2s-3)} \binom{2}{h} \left(-\frac{\langle\ms{12}\rangle}{m}\right)^{2-h} \left[ \frac{m[\ms{12}] +\langle\ms{1}4\rangle[\ms{2}4]}{m^2} \frac{\langle\ms{2}3\rangle[\ms{1}3] -m[\ms{12}]}{m^2} \right]^h (-1)^{2s-1-h} &&\notag\\[0.8mm]
&\quad\times \sum_{j=0}^{2s-3-h} \sum_{k=0}^{2s-3-h-j} \binom{j+3}{3} \left[ \frac{2m[\ms{12}]-m\langle\ms{12}\rangle +\langle\ms{1}4\rangle[\ms{2}4] -\langle\ms{2}3\rangle[\ms{1}3]}{m^2} \right]^j \left[\frac{[\ms{12}](t_{14}+m^2)}{m^3}\right]^k \left(\frac{[\ms{12}]}{m}\right)^{2s-3-h-j-k}  &&\notag\\[0.8mm]
& + \frac{\braket{34}^3 \langle\ms{1}3\rangle\langle\ms{2}4\rangle}{m^5} \sum_{h=0}^{\min(1,2s-3)} \left(-\frac{\langle\ms{12}\rangle}{m}\right)^{1-h} \left[ \frac{m[\ms{12}] +\langle\ms{1}4\rangle[\ms{2}4]}{m^2} \frac{\langle\ms{2}3\rangle[\ms{1}3] -m[\ms{12}]}{m^2} \right]^h (-1)^{2s-1-h} &&\notag\\[0.8mm]
&\quad\times \sum_{j=0}^{2s-3-h} \binom{j+3}{3} \left[ \frac{2m[\ms{12}]-m\langle\ms{12}\rangle +\langle\ms{1}4\rangle[\ms{2}4] -\langle\ms{2}3\rangle[\ms{1}3]}{m^2} \right]^j \left(\frac{[\ms{12}]}{m}\right)^{2s-3-h-j}  &&\notag\\[0.8mm]
& + \frac{\braket{34}^2 \langle\ms{1}3\rangle\langle\ms{1}4\rangle \langle\ms{2}3\rangle\langle\ms{2}4\rangle}{m^6} (-1)^{2s-1} \sum_{j=0}^{2s-3} \binom{j+2}{2} \left[ \frac{2m[\ms{12}]-m\langle\ms{12}\rangle +\langle\ms{1}4\rangle[\ms{2}4] -\langle\ms{2}3\rangle[\ms{1}3]}{m^2} \right]^j \left(\frac{[\ms{12}]}{m}\right)^{2s-3-j} &&\notag\\[0.8mm]
& + \frac{2\langle\ms{1}3\rangle \langle\ms{1}4\rangle^2\langle\ms{2}3\rangle^2 \langle\ms{2}4\rangle}{m^7} \sum_{h=0}^{\min(1,2s-4)} (-\braket{34})^{1-h} \left( \frac{\langle\ms{1}4\rangle \langle\ms{2}3\rangle}{m} \right)^h (-1)^{2s-h} &&\notag\\[0.8mm]
&\quad\times \sum_{i=0}^{2s-4-h} ~ \sum_{j=0}^{2s-4-h-i} ~ \sum_{k=0}^{2s-4-h-i-j} \binom{k+2}{2} \left[ \frac{m[\ms{12}] +\langle\ms{1}4\rangle[\ms{2}4]}{m^2} \right]^i  \left[ \frac{m[\ms{12}] -\langle\ms{2}3\rangle[\ms{1}3]}{m^2} \right]^j \left(\frac{\langle\ms{12}\rangle}{m}\right)^k \left(\frac{[\ms{12}]}{m}\right)^{2s-4-h-i-j-k} &&\notag\\[0.8mm]
& + \frac{\langle\ms{1}3\rangle \langle\ms{1}4\rangle^2\langle\ms{2}3\rangle^2 \langle\ms{2}4\rangle}{m^7} \sum_{h=0}^{\min(1,2s-4)} \sum_{\ell=0}^{\min(2,2s-4-h)} (-\braket{34})^{1-h} \left( \frac{\langle\ms{1}4\rangle \langle\ms{2}3\rangle}{m} \right)^h \binom{2}{\ell}2^{2-\ell} \quad\times \left[ \frac{2m[\ms{12}] +\langle\ms{1}4\rangle[\ms{2}4] -\langle\ms{2}3\rangle[\ms{1}3]}{m^2} \right]^{\ell} &&\notag\\[0.8mm]
&\quad\times (-1)^{2s-h-\ell} \sum_{i=0}^{2s-4-h-\ell} ~ \sum_{j=0}^{2s-4-h-\ell-i} ~ \sum_{k=0}^{2s-4-h-\ell-i-j} ~ \sum_{r=0}^{2s-4-h-\ell-i-j-k} (i+1)(j+1)(k+1) \left[ \frac{m[\ms{12}] +\langle\ms{1}4\rangle[\ms{2}4]}{m^2} \right]^i &&\notag\\[0.8mm]
&\quad\times \left[ \frac{m[\ms{12}] -\langle\ms{2}3\rangle[\ms{1}3]}{m^2} \right]^j \left(\frac{\langle\ms{12}\rangle}{m}\right)^k \left[ \frac{2m[\ms{12}]-m\langle\ms{12}\rangle +\langle\ms{1}4\rangle[\ms{2}4] -\langle\ms{2}3\rangle[\ms{1}3]}{m^2} \right]^r \left(\frac{[\ms{12}]}{m}\right)^{2s-4-h-\ell-i-j-k-r} &&\notag\\[0.8mm]
& + \frac{\braket{34} \langle\ms{1}3\rangle \langle\ms{1}4\rangle^2\langle\ms{2}3\rangle^2 \langle\ms{2}4\rangle}{m^7} (-1)^{2s} \sum_{i=0}^{2s-4} \sum_{j=0}^{2s-4-i} \sum_{k=0}^{2s-4-i-j} (k+1) \left[ \frac{m[\ms{12}] +\langle\ms{1}4\rangle[\ms{2}4]}{m^2} \right]^i &&\notag\\[0.8mm]
&\quad\times \left[ \frac{m[\ms{12}] -\langle\ms{2}3\rangle[\ms{1}3]}{m^2} \right]^j \left(\frac{\langle\ms{12}\rangle}{m}\right)^k \left(\frac{[\ms{12}]}{m}\right)^{2s-4-i-j-k} \quad-\quad \frac{\braket{34} \langle\ms{1}3\rangle \langle\ms{1}4\rangle^2\langle\ms{2}3\rangle^2 \langle\ms{2}4\rangle}{m^7} (-1)^{2s} \sum_{i=0}^{2s-4} \sum_{j=0}^{2s-4-i} \sum_{r=0}^{2s-4-i-j} (r+1) &&\notag\\[0.8mm]
&\quad\times \left[ \frac{m[\ms{12}] +\langle\ms{1}4\rangle[\ms{2}4]}{m^2} \right]^i \left[ \frac{m[\ms{12}] -\langle\ms{2}3\rangle[\ms{1}3]}{m^2} \right]^j \left[ \frac{2m[\ms{12}]-m\langle\ms{12}\rangle +\langle\ms{1}4\rangle[\ms{2}4] -\langle\ms{2}3\rangle[\ms{1}3]}{m^2} \right]^r \left(\frac{[\ms{12}]}{m}\right)^{2s-4-i-j-r} \Bigg\}\,. &&
\label{eq:arbitrary-spin-amplitude}
\end{flalign}
\endgroup

We can split the contributions to the amplitude arising purely from minimal interactions from those containing contributions from the non-minimal, linear in the Weyl curvature spinor term in the Lagrangian:

\vspace{-10pt}
\begingroup
\small
\begin{equation}
\mathcal M_{\mathrm{min}}^{(s)}
=-\frac{\braket{34}^2\langle\mathbf{21}\rangle^{2s-2}\!}
{m^{2s-2}s_{34}t_{13}t_{14}}
\Bigl\{m^2\braket{34}^2\langle\ms{12}\rangle
\bigl[(2s-1)\langle\ms{12}\rangle-2s[\ms{12}]\bigr]
-2s(2s-1)s_{34}
\langle\ms{1}3\rangle\langle\ms{1}4\rangle
\langle\ms{2}3\rangle\langle\ms{2}4\rangle\Bigr\}\,.
\label{eq:simplified-minimal-sector}
\end{equation}
\endgroup

\vspace{-10pt}
\begingroup
\fontsize{6.5pt}{7.8pt}\selectfont
\setlength{\jot}{1pt}
\begin{flalign}
&i\mathcal M_{\mathrm{nm}}^{(s)}
={}-\frac{i(-1)^{2s}\braket{34}^4}
 {m^{2s-4}s_{34}t_{13}t_{14}}\Bigl(
 2s\langle\ms{12}\rangle^{2s-1}[\ms{12}]
 -(2s-1)\langle\ms{12}\rangle^{2s}
 -[\ms{12}]^{2s}
 \Bigr) \quad-\quad
\frac{i(-1)^{2s}2s(2s-1)\braket{34}^2
 \langle\ms{12}\rangle^{2s-2}
 \langle\ms{1}3\rangle
 \langle\ms{1}4\rangle
 \langle\ms{2}3\rangle
 \langle\ms{2}4\rangle}
 {m^{2s-2}t_{13}t_{14}}
&&\notag\\[0.8mm]
&+im[\ms{12}]\Bigg\{ \, \frac{\braket{34}^4}{m^4} \sum_{h=0}^{\min(2,2s-3)} \binom{2}{h} \left(-\frac{\langle\ms{12}\rangle}{m}\right)^{2-h} \left[ \frac{m\langle\ms{12}\rangle +\langle\ms{2}3\rangle[\ms{1}3]}{m^2} \frac{\langle\ms{1}4\rangle[\ms{2}4] -m\langle\ms{12}\rangle}{m^2} \right]^h (-1)^{2s-1-h} &&\notag\\[0.8mm]
&\quad\times \sum_{j=0}^{2s-3-h}\;\sum_{k=0}^{2s-3-h-j} \binom{j+3}{3} \left[ \frac{m\langle\ms{12}\rangle +\langle\ms{2}3\rangle[\ms{1}3] -\langle\ms{1}4\rangle[\ms{2}4]}{m^2} \right]^j \left[\frac{[\ms{12}](t_{13}+m^2)}{m^3}\right]^k \left(\frac{[\ms{12}]}{m}\right)^{2s-3-h-j-k} &&\notag\\[0.8mm]
& - \frac{\braket{34}^3 \langle\ms{1}4\rangle\langle\ms{2}3\rangle}{m^5} \sum_{h=0}^{\min(1,2s-3)} \left(-\frac{\langle\ms{12}\rangle}{m}\right)^{1-h} \left[ \frac{m\langle\ms{12}\rangle +\langle\ms{2}3\rangle[\ms{1}3]}{m^2} \frac{\langle\ms{1}4\rangle[\ms{2}4] -m\langle\ms{12}\rangle}{m^2} \right]^h (-1)^{2s-1-h} &&\notag\\[0.8mm]
&\quad\times \sum_{j=0}^{2s-3-h} \binom{j+3}{3} \left[ \frac{m\langle\ms{12}\rangle +\langle\ms{2}3\rangle[\ms{1}3] -\langle\ms{1}4\rangle[\ms{2}4]}{m^2} \right]^j \left(\frac{[\ms{12}]}{m}\right)^{2s-3-h-j} \quad+\quad \frac{\braket{34}^2 \langle\ms{1}3\rangle\langle\ms{1}4\rangle \langle\ms{2}3\rangle\langle\ms{2}4\rangle}{m^6} (-1)^{2s-1} \sum_{j=0}^{2s-3} \binom{j+2}{2} &&\notag\\[0.8mm]
&\quad\times \left[ \frac{m\langle\ms{12}\rangle +\langle\ms{2}3\rangle[\ms{1}3] -\langle\ms{1}4\rangle[\ms{2}4]}{m^2} \right]^j \left(\frac{[\ms{12}]}{m}\right)^{2s-3-j} \quad+\quad \frac{2\langle\ms{1}3\rangle^2 \langle\ms{1}4\rangle\langle\ms{2}3\rangle \langle\ms{2}4\rangle^2}{m^7} \sum_{h=0}^{\min(1,2s-4)} \braket{34}^{1-h} \left( \frac{\langle\ms{1}3\rangle \langle\ms{2}4\rangle}{m} \right)^h (-1)^{2s-h} &&\notag\\[0.8mm]
&\quad\times \sum_{i=0}^{2s-4-h}\;\sum_{j=0}^{2s-4-h-i}\;\sum_{k=0}^{2s-4-h-i-j} \binom{k+2}{2} \left[ \frac{m\langle\ms{12}\rangle +\langle\ms{2}3\rangle[\ms{1}3]}{m^2} \right]^i \left[ \frac{m\langle\ms{12}\rangle -\langle\ms{1}4\rangle[\ms{2}4]}{m^2} \right]^j \left(\frac{\langle\ms{12}\rangle}{m}\right)^k \left(\frac{[\ms{12}]}{m}\right)^{2s-4-h-i-j-k} &&\notag\\[0.8mm]
& + \frac{\langle\ms{1}3\rangle^2 \langle\ms{1}4\rangle\langle\ms{2}3\rangle \langle\ms{2}4\rangle^2}{m^7} \sum_{h=0}^{\min(1,2s-4)}\;\sum_{\ell=0}^{\min(2,2s-4-h)} \braket{34}^{1-h} \left( \frac{\langle\ms{1}3\rangle \langle\ms{2}4\rangle}{m} \right)^h \binom{2}{\ell}2^{2-\ell} \left[ \frac{2m\langle\ms{12}\rangle +\langle\ms{2}3\rangle[\ms{1}3] -\langle\ms{1}4\rangle[\ms{2}4]}{m^2} \right]^{\ell} &&\notag\\[0.8mm]
&\quad\times (-1)^{2s-h-\ell} \sum_{i=0}^{2s-4-h-\ell}\;\sum_{j=0}^{2s-4-h-\ell-i}\;\sum_{k=0}^{2s-4-h-\ell-i-j}\;\sum_{r=0}^{2s-4-h-\ell-i-j-k} (i+1)(j+1)(k+1) \left[ \frac{m\langle\ms{12}\rangle +\langle\ms{2}3\rangle[\ms{1}3]}{m^2} \right]^i &&\notag\\[0.8mm]
&\quad\times \left[ \frac{m\langle\ms{12}\rangle -\langle\ms{1}4\rangle[\ms{2}4]}{m^2} \right]^j \left(\frac{\langle\ms{12}\rangle}{m}\right)^k \left[ \frac{m\langle\ms{12}\rangle +\langle\ms{2}3\rangle[\ms{1}3] -\langle\ms{1}4\rangle[\ms{2}4]}{m^2} \right]^r \left(\frac{[\ms{12}]}{m}\right)^{2s-4-h-\ell-i-j-k-r} &&\notag\\[0.8mm]
& - \frac{\braket{34} \langle\ms{1}3\rangle^2 \langle\ms{1}4\rangle\langle\ms{2}3\rangle \langle\ms{2}4\rangle^2}{m^7} (-1)^{2s} \sum_{i=0}^{2s-4}\;\sum_{j=0}^{2s-4-i}\;\sum_{k=0}^{2s-4-i-j} (k+1) \left[ \frac{m\langle\ms{12}\rangle +\langle\ms{2}3\rangle[\ms{1}3]}{m^2} \right]^i &&\notag\\[0.8mm]
&\quad\times \left[ \frac{m\langle\ms{12}\rangle -\langle\ms{1}4\rangle[\ms{2}4]}{m^2} \right]^j \left(\frac{\langle\ms{12}\rangle}{m}\right)^k \left(\frac{[\ms{12}]}{m}\right)^{2s-4-i-j-k} \quad+\quad \frac{\braket{34} \langle\ms{1}3\rangle^2 \langle\ms{1}4\rangle\langle\ms{2}3\rangle \langle\ms{2}4\rangle^2}{m^7} (-1)^{2s} \sum_{i=0}^{2s-4}\;\sum_{j=0}^{2s-4-i}\;\sum_{r=0}^{2s-4-i-j} (r+1) &&\notag\\[0.8mm]
&\quad\times \left[ \frac{m\langle\ms{12}\rangle +\langle\ms{2}3\rangle[\ms{1}3]}{m^2} \right]^i \left[ \frac{m\langle\ms{12}\rangle -\langle\ms{1}4\rangle[\ms{2}4]}{m^2} \right]^j \left[ \frac{m\langle\ms{12}\rangle +\langle\ms{2}3\rangle[\ms{1}3] -\langle\ms{1}4\rangle[\ms{2}4]}{m^2} \right]^r \left(\frac{[\ms{12}]}{m}\right)^{2s-4-i-j-r} &&\notag\\[0.8mm]
& + \frac{\braket{34}^4}{m^4} \sum_{h=0}^{\min(2,2s-3)} \binom{2}{h} \left(-\frac{\langle\ms{12}\rangle}{m}\right)^{2-h} \left[ \frac{m[\ms{12}] +\langle\ms{1}4\rangle[\ms{2}4]}{m^2} \frac{\langle\ms{2}3\rangle[\ms{1}3] -m[\ms{12}]}{m^2} \right]^h (-1)^{2s-1-h} &&\notag\\[0.8mm]
&\quad\times \sum_{j=0}^{2s-3-h}\;\sum_{k=0}^{2s-3-h-j} \binom{j+3}{3} \left[ \frac{2m[\ms{12}]-m\langle\ms{12}\rangle +\langle\ms{1}4\rangle[\ms{2}4] -\langle\ms{2}3\rangle[\ms{1}3]}{m^2} \right]^j \left[\frac{[\ms{12}](t_{14}+m^2)}{m^3}\right]^k \left(\frac{[\ms{12}]}{m}\right)^{2s-3-h-j-k} &&\notag\\[0.8mm]
& + \frac{\braket{34}^3 \langle\ms{1}3\rangle\langle\ms{2}4\rangle}{m^5} \sum_{h=0}^{\min(1,2s-3)} \left(-\frac{\langle\ms{12}\rangle}{m}\right)^{1-h} \left[ \frac{m[\ms{12}] +\langle\ms{1}4\rangle[\ms{2}4]}{m^2} \frac{\langle\ms{2}3\rangle[\ms{1}3] -m[\ms{12}]}{m^2} \right]^h (-1)^{2s-1-h} &&\notag\\[0.8mm]
&\quad\times \sum_{j=0}^{2s-3-h} \binom{j+3}{3} \left[ \frac{2m[\ms{12}]-m\langle\ms{12}\rangle +\langle\ms{1}4\rangle[\ms{2}4] -\langle\ms{2}3\rangle[\ms{1}3]}{m^2} \right]^j \left(\frac{[\ms{12}]}{m}\right)^{2s-3-h-j} &&\notag\\[0.8mm]
& + \frac{\braket{34}^2 \langle\ms{1}3\rangle\langle\ms{1}4\rangle \langle\ms{2}3\rangle\langle\ms{2}4\rangle}{m^6} (-1)^{2s-1} \sum_{j=0}^{2s-3} \binom{j+2}{2} \left[ \frac{2m[\ms{12}]-m\langle\ms{12}\rangle +\langle\ms{1}4\rangle[\ms{2}4] -\langle\ms{2}3\rangle[\ms{1}3]}{m^2} \right]^j \left(\frac{[\ms{12}]}{m}\right)^{2s-3-j} &&\notag\\[0.8mm]
& + \frac{2\langle\ms{1}3\rangle \langle\ms{1}4\rangle^2\langle\ms{2}3\rangle^2 \langle\ms{2}4\rangle}{m^7} \sum_{h=0}^{\min(1,2s-4)} (-\braket{34})^{1-h} \left( \frac{\langle\ms{1}4\rangle \langle\ms{2}3\rangle}{m} \right)^h (-1)^{2s-h} \sum_{i=0}^{2s-4-h}\;\sum_{j=0}^{2s-4-h-i}\;\sum_{k=0}^{2s-4-h-i-j} \binom{k+2}{2} &&\notag\\[0.8mm]
&\quad\times \left[ \frac{m[\ms{12}] +\langle\ms{1}4\rangle[\ms{2}4]}{m^2} \right]^i \left[ \frac{m[\ms{12}] -\langle\ms{2}3\rangle[\ms{1}3]}{m^2} \right]^j \left(\frac{\langle\ms{12}\rangle}{m}\right)^k \left(\frac{[\ms{12}]}{m}\right)^{2s-4-h-i-j-k} &&\notag\\[0.8mm]
& + \frac{\langle\ms{1}3\rangle \langle\ms{1}4\rangle^2\langle\ms{2}3\rangle^2 \langle\ms{2}4\rangle}{m^7} \sum_{h=0}^{\min(1,2s-4)}\;\sum_{\ell=0}^{\min(2,2s-4-h)} (-\braket{34})^{1-h} \left( \frac{\langle\ms{1}4\rangle \langle\ms{2}3\rangle}{m} \right)^h \binom{2}{\ell}2^{2-\ell} \left[ \frac{2m[\ms{12}] +\langle\ms{1}4\rangle[\ms{2}4] -\langle\ms{2}3\rangle[\ms{1}3]}{m^2} \right]^{\ell} &&\notag\\[0.8mm]
&\quad\times (-1)^{2s-h-\ell} \sum_{i=0}^{2s-4-h-\ell}\;\sum_{j=0}^{2s-4-h-\ell-i}\;\sum_{k=0}^{2s-4-h-\ell-i-j}\;\sum_{r=0}^{2s-4-h-\ell-i-j-k} (i+1)(j+1)(k+1) \left[ \frac{m[\ms{12}] +\langle\ms{1}4\rangle[\ms{2}4]}{m^2} \right]^i &&\notag\\[0.8mm]
&\quad\times \left[ \frac{m[\ms{12}] -\langle\ms{2}3\rangle[\ms{1}3]}{m^2} \right]^j \left(\frac{\langle\ms{12}\rangle}{m}\right)^k \left[ \frac{2m[\ms{12}]-m\langle\ms{12}\rangle +\langle\ms{1}4\rangle[\ms{2}4] -\langle\ms{2}3\rangle[\ms{1}3]}{m^2} \right]^r \left(\frac{[\ms{12}]}{m}\right)^{2s-4-h-\ell-i-j-k-r} &&\notag\\[0.8mm]
& + \frac{\braket{34} \langle\ms{1}3\rangle \langle\ms{1}4\rangle^2\langle\ms{2}3\rangle^2 \langle\ms{2}4\rangle}{m^7} (-1)^{2s} \sum_{i=0}^{2s-4}\;\sum_{j=0}^{2s-4-i}\;\sum_{k=0}^{2s-4-i-j} (k+1) \left[ \frac{m[\ms{12}] +\langle\ms{1}4\rangle[\ms{2}4]}{m^2} \right]^i &&\notag\\[0.8mm]
&\quad\times \left[ \frac{m[\ms{12}] -\langle\ms{2}3\rangle[\ms{1}3]}{m^2} \right]^j \left(\frac{\langle\ms{12}\rangle}{m}\right)^k \left(\frac{[\ms{12}]}{m}\right)^{2s-4-i-j-k} \quad-\quad \frac{\braket{34} \langle\ms{1}3\rangle \langle\ms{1}4\rangle^2\langle\ms{2}3\rangle^2 \langle\ms{2}4\rangle}{m^7} (-1)^{2s} \sum_{i=0}^{2s-4}\;\sum_{j=0}^{2s-4-i}\;\sum_{r=0}^{2s-4-i-j} (r+1) &&\notag\\[0.8mm]
&\quad\times \left[ \frac{m[\ms{12}] +\langle\ms{1}4\rangle[\ms{2}4]}{m^2} \right]^i \left[ \frac{m[\ms{12}] -\langle\ms{2}3\rangle[\ms{1}3]}{m^2} \right]^j \left[ \frac{2m[\ms{12}]-m\langle\ms{12}\rangle +\langle\ms{1}4\rangle[\ms{2}4] -\langle\ms{2}3\rangle[\ms{1}3]}{m^2} \right]^r \left(\frac{[\ms{12}]}{m}\right)^{2s-4-i-j-r} \Bigg\}\,. &&
\label{eq:simplified-non-minimal-sector}
\end{flalign}
\endgroup

\section{Rational spinor parametrization}
\label{sec:rationalspinors}

For numerical evaluations we use a rational parametrization of the
four-dimensional massive and massless spinor-helicity variables. We
write the momentum bispinor as
\begin{equation}
p_{\alpha\dot\alpha}
=
\begin{pmatrix}
a & b\\
c & d
\end{pmatrix}\,,
\qquad
\det p = ad-bc=m^2\,.
\end{equation}
For a massive momentum, on the patch \(a\neq0\), we choose
\begin{equation}
\lambda_\alpha{}^1
=
\begin{pmatrix}
a\\ c
\end{pmatrix}\,,
\qquad
\lambda_\alpha{}^2
=
\begin{pmatrix}
0\\ m/a
\end{pmatrix}\,,
\qquad
\widetilde\lambda_{\dot\alpha 1}
=
\begin{pmatrix}
1\\ b/a
\end{pmatrix}\,,
\qquad
\widetilde\lambda_{\dot\alpha 2}
=
\begin{pmatrix}
0\\ m
\end{pmatrix}\,.
\end{equation}
On the complementary patch \(d\neq0\), which can in particular be used
when \(a=0\), an equivalent rational choice is
\begin{equation}
\lambda_\alpha{}^1
=
\begin{pmatrix}
b\\ d
\end{pmatrix}\,,
\qquad
\lambda_\alpha{}^2
=
\begin{pmatrix}
m/d\\ 0
\end{pmatrix}\,,
\qquad
\widetilde\lambda_{\dot\alpha 1}
=
\begin{pmatrix}
c/d\\ 1
\end{pmatrix}\,,
\qquad
\widetilde\lambda_{\dot\alpha 2}
=
\begin{pmatrix}
m\\ 0
\end{pmatrix}\,.
\end{equation}
In either patch the momentum factorizes as
\begin{equation}
p_{\alpha\dot\alpha}
=
\lambda_\alpha{}^I
\widetilde\lambda_{\dot\alpha I}\,,
\label{eq:rational-momentum-factorization}
\end{equation}
and the on-shell condition is
\begin{equation}
p^2=\det p=m^2\,.
\end{equation}
The usual massive Weyl equations are also
satisfied:
\begin{equation}
p_{\alpha\dot\alpha}
\widetilde\lambda^{\dot\alpha I}
=
m\,\lambda_\alpha{}^I\,,
\qquad
p^{\dot\alpha\alpha}
\lambda_\alpha{}^I
=
m\,\widetilde\lambda^{\dot\alpha I}\,.
\end{equation}

For a massless momentum, \(ad-bc=0\), the corresponding rational
parametrization on the patch \(a\neq0\) is
\begin{equation}
\lambda_\alpha
=
\begin{pmatrix}
a\\ c
\end{pmatrix}\,,
\qquad
\widetilde\lambda_{\dot\alpha}
=
\begin{pmatrix}
1\\ b/a
\end{pmatrix}\,.
\end{equation}
On the patch \(d\neq0\), one may instead use
\begin{equation}
\lambda_\alpha
=
\begin{pmatrix}
b\\ d
\end{pmatrix}\,,
\qquad
\widetilde\lambda_{\dot\alpha}
=
\begin{pmatrix}
c/d\\ 1
\end{pmatrix}\,.
\end{equation}
These obey
\begin{equation}
p_{\alpha\dot\alpha}
=
\lambda_\alpha\widetilde\lambda_{\dot\alpha}\,,
\qquad
p^2=\det p=0\,.
\end{equation}

The advantage of these choices is that all spinor components are
rational functions of the momentum components and of \(m\), so that no
square roots are introduced. The price is that the individual massive
spinors do not carry the conventional homogeneous mass dimension
\(1/2\). 

Note that for real Lorentzian momenta, these rational representatives do not in
general satisfy the usual reality condition relating dotted and
undotted spinors by complex conjugation. This does not affect the algebraic spinor-helicity identities used in amplitude computations, although operations that explicitly rely on hermitian conjugation or on an orthonormal physical spin basis might require additional care.

\section{$\mathcal{O}(C_-^2)$ contributions to 5-point $(++-)$-helicity amplitude vanish}
\label{app:5pts}

\begin{figure}[htbp]
\centering
\begin{minipage}[t]{0.48\textwidth}
\centering
\begin{tikzpicture}
\begin{feynman}
\vertex (v)  at (0,1.25);
\vertex (p1) at (-1.5,1.25);
\vertex (p2) at ( 1.5,1.25);
\vertex (h3) at (-0.825,-0.2875);
\vertex (h4) at (0,-0.85);
\vertex (h5) at (0.825,-0.2875);
\diagram*{
 (p1) -- [plain, very thick] (v)
      -- [plain, very thick] (p2),
 (v) -- [photon, very thick] (h3),
 (v) -- [photon, very thick] (h4),
 (v) -- [photon, very thick] (h5),
};
\node[above]       at (p1) {$1:\Phi^s(p_1)$};
\node[above]       at (p2) {$2:\Phi^s(p_2)$};
\node[below left]  at (h3) {$3:h^+(p_3)$};
\node[below]       at (h4) {$4:h^+(p_4)$};
\node[below right] at (h5) {$5:h^-(p_5)$};
\node at (0,-2.10) {(a) Contact};
\end{feynman}
\end{tikzpicture}
\end{minipage}\hfill
\begin{minipage}[t]{0.48\textwidth}
\centering
\begin{tikzpicture}
\begin{feynman}
\vertex (v4) at (0,1.25);
\vertex (v3) at (0,-0.15);
\vertex (p1) at (-1.5,1.25);
\vertex (p2) at ( 1.5,1.25);
\vertex (h3) at (-0.825,-1.20);
\vertex (h4) at ( 0.825,-1.20);
\vertex (h5) at (1.05,0.425);
\diagram*{
 (p1) -- [plain, very thick] (v4)
      -- [plain, very thick] (p2),
 (v4) -- [photon, very thick] (h5),
 (v4) -- [photon, very thick] (v3),
 (v3) -- [photon, very thick] (h3),
 (v3) -- [photon, very thick] (h4),
};
\draw[->,thin] (-0.35,0.05) -- (-0.35,1.05);
\node[left] at (-0.35,0.55) {$p_3+p_4$};
\node[above]       at (p1) {$1:\Phi^s(p_1)$};
\node[above]       at (p2) {$2:\Phi^s(p_2)$};
\node[below left]  at (h3) {$3:h^+(p_3)$};
\node[below right] at (h4) {$4:h^+(p_4)$};
\node[right]       at (h5) {$5:h^-(p_5)$};
\node at (0,-2.10) {(b) Graviton exchange};
\end{feynman}
\end{tikzpicture}
\end{minipage}
\caption{Five-point diagrams arising from the quartic $\mathcal{O}(C_-^2)$ operators contributing to $\mathcal{M}(\ms{1}^s\!,\ms{2}^s\!,3^+\!,4^+\!,5^-)$. }
\label{fig:five-points}
\end{figure}
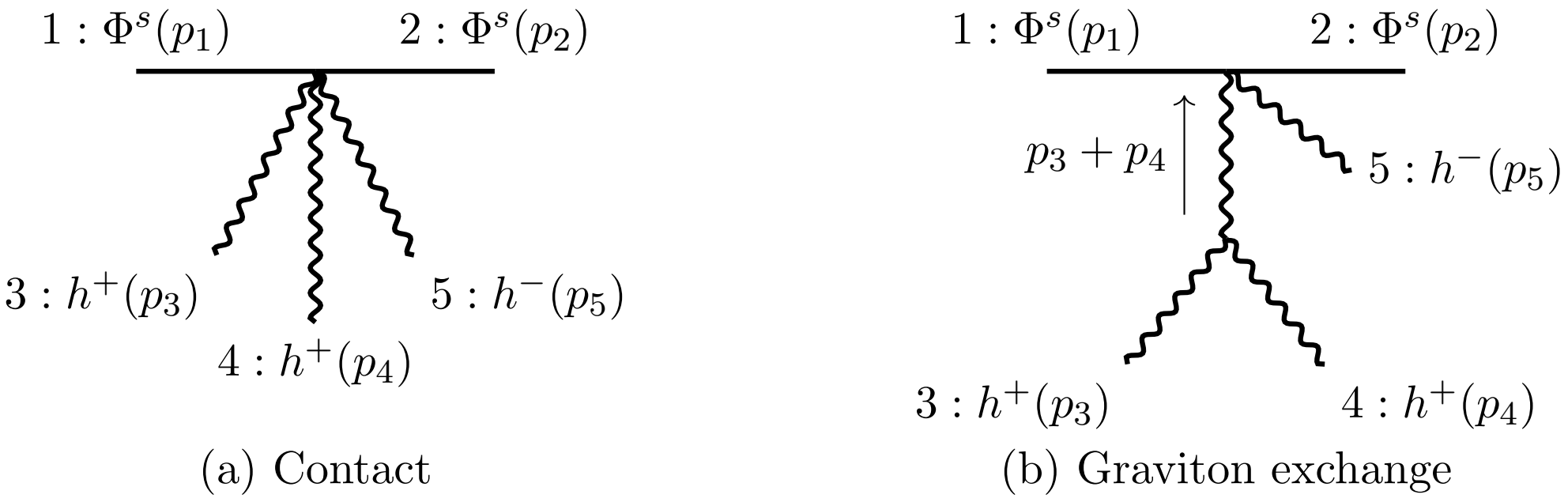

Consider the five-point amplitude $\mathcal{M}(\ms{1}^s\!,\ms{2}^s\!,3^+\!,4^+\!,5^-)$. Since the on-shell linearized anti-self-dual Weyl curvature $C_-$ vanishes when assigned to a positive-helicity external graviton, the only contributions from quartic contact terms quadratic in $C_-$ in this helicity configuration come from the graviton exchange and quintic contact term diagrams shown in \fig{fig:five-points}.

We will show that for any interaction term in the Lagrangian made of two chiral fields and two anti-self-dual Weyl curvatures, the contributions from the quintic contact and exchange diagrams in \fig{fig:five-points} cancel exactly, independently of the details of the interaction (namely derivatives acting on the fields or different index-contraction patterns).
This stems from a tensorial identity relating the on-shell quadratic Weyl spinor $C^{(2)}_-(3^+\!,4^+)$ that contributes to the contact term and the off-shell linearized Weyl spinor $C_-^{(1)}$ joined by a propagator to a three-graviton vertex with two on-shell external positive-helicity gravitons contributing to the exchange diagram.

Let us start with the exchange diagram. The explicit form of the off-shell linearized Weyl curvature in terms of the graviton field in momentum space is 
\begin{equation}
C^{(1)}_{-\alpha\beta\gamma\delta}[h](Q)
 =Q_{(\alpha}{}^{\dot\rho}Q_\beta{}^{\dot\sigma}
 h_{\gamma\delta)\dot\rho\dot\sigma}(Q)\,,
\end{equation}
where $Q$ is the off-shell graviton momentum. 

To simplify the tensorial algebra, we saturate its indices with an auxiliary spinor $\zeta$ and express the off-shell graviton as the product of two unconstrained bispinors $\epsilon$:
\begin{equation}
C^{(1)}_-(\zeta;Q,\epsilon)
 =Q_{\alpha}{}^{\dot\rho}Q_\beta{}^{\dot\sigma}
\epsilon_{\gamma \dot \rho} \epsilon_{\delta \dot \sigma} \zeta^{\alpha}\zeta^\beta \zeta^\gamma \zeta^\delta\,.
\end{equation}

The relevant object appearing in the exchange diagram in \fig{fig:five-points} is the contraction of $C^{(1)}_-(\zeta;Q,\epsilon)$ with the graviton vertex $\mathcal{V}_{hhh}(-Q,3^+\!,4^+)$ via a propagator. The contractions can be implemented as differential operators acting on the auxiliary spinors saturating the indices of the objects involved. More precisely, denoting $\mathcal D_h(Q;\epsilon_L,\epsilon_R)$ the graviton propagator $\mathcal{D}_h^{\alpha \dot\alpha \beta \dot \beta;\,\gamma \dot \gamma \delta \dot \delta }$ with each set of indices saturated with auxiliary bispinors $\epsilon_L$, $\epsilon_R$, the contribution from the gravitons to the exchange diagram is
\begin{equation}
    \left.\frac1{(2!)^2}
 C_-^{(1)}(\zeta;Q,\partial_{\epsilon_L})
 \mathcal{V}_{hhh}(\partial_{\epsilon_R};3^+\!,4^+)
 \mathcal D_h(Q;\epsilon_L,\epsilon_R)
 \right|_{\epsilon_L=\epsilon_R=0}\,.
\end{equation}
Direct computation with $Q=p_3+p_4$ yields
\begin{equation}
\begin{aligned}
 &\left.\frac1{(2!)^2}
 C_-^{(1)}(\zeta;Q,\partial_{\epsilon_L})
 \mathcal{V}_{hhh}(\partial_{\epsilon_R};3^+\!,4^+)
 \mathcal D_h(Q;\epsilon_L,\epsilon_R)
 \right|_{\epsilon_L=\epsilon_R=0}\\
 &\qquad=-\frac{2[34]^3}
 {\langle r_3 3\rangle^2\langle r_4 4\rangle^2}
 \Bigl[\braket{34}
       \langle\zeta r_3\rangle^2\langle\zeta r_4\rangle^2
       -\langle r_3r_4\rangle\langle\zeta3\rangle\langle\zeta4\rangle
        \langle\zeta r_3\rangle\langle\zeta r_4\rangle\Bigr]\,.
\end{aligned}
\label{eq:5ptexchange}
\end{equation}

Let us now compute the contact-term contribution consisting of the quadratic Weyl spinor put on shell with two positive-helicity gravitons.
Direct substitution of the physical polarizations on $C_-^{(2)}$ yields
\begin{equation}
\begin{aligned}
 C_-^{(2)}(\zeta;3^+\!,4^+)
 ={}&\frac{2[34]^3}
 {\langle r_3 3\rangle^2\langle r_4 4\rangle^2}
 \Bigl\{2\langle\zeta r_3\rangle\langle\zeta r_4\rangle
 \Bigl(\langle r_3 4\rangle\langle\zeta3\rangle\langle\zeta r_4\rangle
       -\langle r_4 3\rangle\langle\zeta4\rangle\langle\zeta r_3\rangle\Bigr)\\
 &\hspace{6mm}
       -3\langle r_3r_4\rangle\langle\zeta3\rangle\langle\zeta4\rangle
         \langle\zeta r_3\rangle\langle\zeta r_4\rangle
       -\braket{34}
         \langle\zeta r_3\rangle^2\langle\zeta r_4\rangle^2\Bigr\}\,.
\end{aligned}
\label{eq:pre5pContact}
\end{equation}
The Schouten identity implies
\begin{equation}
 \langle r_3 4\rangle\langle\zeta3\rangle\langle\zeta r_4\rangle
 -\langle r_4 3\rangle\langle\zeta4\rangle\langle\zeta r_3\rangle
-\langle r_3r_4\rangle\langle\zeta3\rangle\langle\zeta4\rangle
 =\braket{34}\langle\zeta r_3\rangle\langle\zeta r_4\rangle\,.
\end{equation}
Using this in \eqn{eq:pre5pContact}, we obtain
\begin{equation}
 C_-^{(2)}(\zeta;3^+\!,4^+)
 =\frac{2[34]^3}
 {\langle r_3 3\rangle^2\langle r_4 4\rangle^2}
 \Bigl[\braket{34}
 \langle\zeta r_3\rangle^2\langle\zeta r_4\rangle^2-\langle r_3r_4\rangle\langle\zeta3\rangle\langle\zeta4\rangle
 \langle\zeta r_3\rangle\langle\zeta r_4\rangle\Bigr]\,,
\label{eq:5ptContact}
\end{equation}
which cancels precisely the contribution from the exchange diagram. We arrive thus at the following result:
\begin{equation}
 0=C_-^{(2)}(\zeta;3^+\!,4^+)+\frac1{(2!)^2}
 C_-^{(1)}(\zeta;Q,\partial_{\epsilon_L})
 \mathcal{V}_{hhh}(\partial_{\epsilon_R};3^+\!,4^+)
 \mathcal D_h(Q;\epsilon_L,\epsilon_R)
 \bigg|_{\epsilon_L=\epsilon_R=0}\,,
\label{eq:weyl-cancellation}
\end{equation}
and therefore the interactions in the Lagrangian coming from terms quadratic in $C_-$ do not contribute to this amplitude.
Note that this is a tensorial identity, as can be made explicit by taking derivatives with respect to the auxiliary spinor $\zeta$ in \eqn{eq:weyl-cancellation}. This shows that even if we dress the Weyl tensors appearing in the Lagrangian with derivative operators or modify the contraction patterns between them, the contribution to this amplitude coming from the quintic contact term will always cancel the one from the graviton exchange exactly.

\section{Discrete symmetry transformations}
\label{app:CPT}

The on-shell $C$, $P$ and $T$ transformations are summarized in \tab{tab:CPT}.
They extend those of \rcite{Kakkad:2026ynv} to include the massive case.
Note that our conventions are different from \rcite{Herderschee:2019ofc}.
\begin{table}[h]
\centering
\begin{tabular}{c||c|c|c|c}
    &~$C$ {\scriptsize (unitary)}~&~$P$ {\scriptsize (unitary)}~&~$T$ {\scriptsize (antiunitary)}~&~$CPT$ \\ \hline \hline
$t^a_{i\bar\jmath}$ & $t^a_{j\bar\imath}$~~& {\scriptsize inv.} & {\scriptsize inv.} & $t^a_{j\bar\imath}$ \\
$\ket{k}_\alpha$ & {\scriptsize inv.} & $|k]^{\dot\alpha}$ & $\bra{k}^\alpha$ & $-[k|_{\dot\alpha}$ \\
$\bra{k}^\alpha$ & {\scriptsize inv.} & $-[k|_{\dot\alpha}$ & $-\ket{k}_\alpha$ & $-|k]^{\dot\alpha}$ \\
$|k]^{\dot\alpha}$ & {\scriptsize inv.} & $-\ket{k}_\alpha$ & $-[k|_{\dot\alpha}$ & $-\bra{k}^\alpha$ \\
$[k|_{\dot\alpha}$ & {\scriptsize inv.} & $\bra{k}^\alpha$ & $|k]^{\dot\alpha}$ & $-\ket{k}_\alpha$ \\
$\ket{p^a}_\alpha$ & {\scriptsize inv.} & $|p_a]^{\dot\alpha}$ & $\bra{p^a}^\alpha$ & $-[p_a|_{\dot\alpha}$ \\
$\bra{p^a}^\alpha$ & {\scriptsize inv.} & $-[p_a|_{\dot\alpha}$ & $-\ket{p^a}_\alpha$ & $-|p_a]^{\dot\alpha}$ \\
$|p^a]^{\dot\alpha}$ & {\scriptsize inv.} & $\ket{p_a}_\alpha$ & $-[p^a|_{\dot\alpha}$ & $\bra{p_a}^\alpha$ \\
$[p^a|_{\dot\alpha}$ & {\scriptsize inv.} & $-\bra{p_a}^\alpha$ & $|p^a]^{\dot\alpha}$ & $\ket{p_a}_\alpha$ \\
$p^\mu$ & {\scriptsize inv.} & $p_\mu$ & $p_\mu$ & {\scriptsize inv.} \\
$\varepsilon_{k,\pm}^\mu$ & {\scriptsize inv.} & $\varepsilon^\mp_{k\mu}$ & $\varepsilon^\pm_{k\mu}$ & $\varepsilon_{k,\mp}^\mu$ \\
$\varepsilon_p^{\mu(ab)}$ & {\scriptsize inv.} & $-\varepsilon_{p\mu(ab)}$ & $-\varepsilon_{p\mu}^{(ab)}$ & $\varepsilon_{p(ab)}^\mu$ \\
$i$ & {\scriptsize inv.} & {\scriptsize inv.} & $-i$ & $-i$ \\
\end{tabular}
\caption{Action of $C$, $P$, and $T$ on massless and massive on-shell building blocks.
For completeness, we give the transformations both for bra- and ket-spinors, since the signs are subtly different: for instance, $P \bra{k}^\alpha := \epsilon^{\alpha\beta} P \ket{k}_\beta = \epsilon^{\alpha\beta} |k]^{\dot\beta=\beta} = -\epsilon_{\dot\alpha\dot\beta} |k]^{\dot\beta} = -[k|_{\dot\alpha}$.
Note that we have $P^2 = T^2 = -1$, $PT = TP$ and $(PT)^2=1$ when acting on momentum spinors. See~\rcite{Janssens:2017fgb} for discussion on choices of these.
}
\label{tab:CPT}
\end{table}%

\bibliographystyle{JHEP}
\bibliography{references}
\end{document}